\AddToHook{cmd/maketitle/before}{\csappto{@title}{\par{\large\itshape (Extended version with complete proofs)\par}\vspace{-14pt}}}
\def\EXTENDEDBUILD{}
\documentclass[letterpaper, 10 pt, conference]{ieeeconf}
\IEEEoverridecommandlockouts
\usepackage{cite}
\usepackage[dvipsnames]{xcolor}
\usepackage{graphicx}
\usepackage[cmex10]{amsmath}
\usepackage{array}
\usepackage{color}
\usepackage{amssymb}

\usepackage{amsthm}
\usepackage{etoolbox}
\usepackage{balance}
\usepackage{siunitx}
\usepackage{multicol}
\usepackage{caption}
\usepackage{subcaption}
\usepackage{flushend}
\usepackage{pgfplots}
\pgfplotsset{compat=1.18}
\definecolor{mblue}{rgb}{0,0.4470,0.7410}
\definecolor{mred}{rgb}{0.8500,0.3250,0.0980}
\definecolor{myellow}{rgb}{0.9290,0.6940,0.1250}
\definecolor{mpurple}{rgb}{0.4940,0.1840,0.5560}
\definecolor{mgreen}{rgb}{0.4660,0.6740,0.1880}
\definecolor{mgray}{rgb}{0.6,0.6,0.6}
\pgfplotsset{rfcaxis/.style={
    width=0.82\columnwidth, height=0.30\columnwidth,
    xlabel={time [s]}, ylabel={$y$ [V]},
    grid=major, grid style={gray!30},
    tick label style={font=\footnotesize}, label style={font=\footnotesize},
    legend style={font=\footnotesize, draw=gray!60, fill=white,
                  cells={anchor=west}, inner sep=1.5pt,
                  at={(0.5,1.02)}, anchor=south, legend columns=-1,
                  /tikz/every even column/.append style={column sep=6pt}},
    every axis plot/.append style={line width=0.7pt}}}
\usepackage{url}
\usepackage{mathtools}
\usepackage{algorithm}
\usepackage{algpseudocode}
\makeatletter
\AtBeginDocument{\providecommand{\theHALG@line}{}\renewcommand{\theHALG@line}{\thealgorithm.\arabic{ALG@line}}}
\makeatother
\usepackage{verbatim}
\usepackage{tikz}
\usepackage{tkz-euclide}
\usepackage{hyperref}
\usepackage[english]{babel}
\usepackage{indentfirst}
\usepackage{placeins}
\usepackage[capitalise]{cleveref}
\usepackage{mathrsfs}
\usepackage{circuitikz}
\usepackage{hhline}
\usepackage{enumerate}

\usetikzlibrary{positioning}
\usetikzlibrary{decorations.markings}
\usetikzlibrary{external}
\usetikzlibrary{calc}
\usetikzlibrary{shapes,arrows}
\usetikzlibrary{matrix,positioning,arrows.meta,arrows}

\theoremstyle{plain}
\newtheorem{definition}{Definition}[section]
\theoremstyle{plain}
\newtheorem{theorem}{Theorem}[section]
\newtheorem{corollary}{Corollary}[theorem]
\newtheorem{lemma}{Lemma}[section]
\newtheorem{proposition}{Proposition}[section]
\theoremstyle{remark}
\newtheorem{example}{Example}[section]
\newtheorem{remark}{Remark}[section]

\tikzstyle{block_circuit} = [draw, rectangle, 
    minimum height=2em, minimum width=3em]
\tikzstyle{block} = [draw, rectangle, 
    minimum height=4em, minimum width=6em]
\tikzstyle{sum} = [draw, circle, scale=0.3]
\tikzstyle{input} = [coordinate]
\tikzstyle{output} = [coordinate]
\tikzstyle{pinstyle} = [pin edge={to-,thin,black}]
\tikzstyle{gain} = [draw, isosceles triangle, minimum height = 2em,
        isosceles triangle apex angle=60]      

\tikzset{
mymat/.style={
  matrix of math nodes,
  text height=1.5ex,
  text depth=0.5ex,
  text width=1.5ex,
  align=center,
  column sep=-0.5\pgflinewidth
  },
mymats/.style={
  mymat,
  nodes={draw,fill=#1}
  }  
}
\AtBeginEnvironment{appendices}{\crefalias{section}{appendix}}

\newif\ifarxiv
\ifdefined\EXTENDEDBUILD\arxivtrue\else\arxivfalse\fi
\newcommand{\apx}[2]{\cite[App.~#2]{extendedversion}}
\makeatletter
\g@addto@macro\normalsize{%
  \setlength\abovedisplayskip{3pt plus 3pt minus 2pt}%
  \setlength\belowdisplayskip{3pt plus 3pt minus 2pt}%
  \setlength\abovedisplayshortskip{0pt plus 2pt}%
  \setlength\belowdisplayshortskip{3pt plus 2pt minus 2pt}%
}
\makeatother

\begin{document}
\title{Mixed-Monotone Clocks and Switches for Self-Oscillating Relay Feedback Circuits}
\author{Amritam Das$^1$, Joost van de Beek$^2$, Julius P.~J. Krebbekx$^1$
\thanks{$^1$Control Systems group, Department of Electrical Engineering,  Eindhoven University of Technology, The Netherlands.}
\thanks{$^2$Witteveen+Bos, Deventer, The Netherlands.}
\thanks{E-mails: {\tt\small \{am.das, j.p.j.krebbekx\}@tue.nl, joostv.vandebeek@gmail.com}}
}

\maketitle
\begin{abstract}
This paper presents an algorithm for synthesizing relay feedback circuits, and networks of them, that produce symmetric periodic waveforms with specific period, amplitude, and shape, together with an algorithm that computes the periodic output of such a circuit. These circuits are analog in design and consist of resistive, inductive, and capacitive components, and operational amplifiers. The linear components are represented as the difference between two relaxation devices, whose Hankel operators are cyclically monotone, capturing the balance between energy dissipation and energy production via mixed feedback. The same mixed-monotone split renders the periodic output of the oscillating circuit computable by operator splitting algorithms adopted from the field of optimization. The proposed approach is applied to synthesize waveform generators, in both the voltage-controlled and the current-controlled configuration.    
\end{abstract}

\section{Introduction}

Today, oscillators are indispensable in radio-frequency systems, timing circuits, and neuromorphic architectures, where nonlinear oscillators emulate neural spiking behavior \cite{Nishio2016OscillatorApplications, Ribar2019NeuromodulationCircuits, Torrejon2017NeuromorphicOscillators, Csaba2020CoupledPerspective}.
Relay Feedback Circuits (RFCs) form a well‑established class of oscillators whose dynamics are governed by switching actions. Under suitable conditions, an RFC exhibits self‑sustained oscillations, making it also a candidate architecture for oscillator design for various purposes. The theoretical foundations of periodic behavior in RFCs were laid by Tsypkin’s frequency‑domain locus method \cite{Tsypkin1959}, followed by related analyses by Turnbull, Atherton and Townsend \cite{Turnbull1965, Townsend1968}. Later, state‑space approaches provided analytical descriptions of periodic solutions and their stability using Poincaré maps \cite{Astrom1995}. Additional advances include the study of chattering phenomena \cite{Johansson1997}, Lyapunov‑based global stability conditions \cite{Goncalves1998, Goncalves2001}, and step‑response‑based criteria for existence and stability of oscillations \cite{Megretksi1996, Varigonda2000}, including recent studies of RFCs in discrete time \cite{11312346, 2026arXiv260315393T}.
Since relay feedback systems form a subclass of switched affine systems, their stabilization and limit-cycle characterization have been studied in both continuous and discrete time \cite{Deaecto2017, Serieye2023, Khodja2024}. 

While these results significantly advance the theoretical understanding of RFC dynamics, they rarely address how to systematically synthesize practical circuits that exhibit a desired oscillatory behavior. From an electrical engineering perspective, how RFCs can be constructed from realizable components such as resistors, capacitors, inductors and switches is a fundamental synthesis question. For a lossless one-port, this question is settled by Foster's reactance theorem, which expands a prescribed driving-point impedance in partial fractions and reads the element values off its poles and residues \cite{Foster1924}. The RC and RL counterparts, in which every pole lies on the nonpositive real axis, on the other hand, are due to Cauer \cite{Cauer1926}. However, in the case of RFC synthesis, passive components alone cannot sustain an oscillation of prescribed amplitude against dissipation; thus, RFC synthesis procedure must be able to integrate passive elements with active components such as negative‑resistance stages.

The central research question of this paper is, therefore,
how can one design a relay feedback circuit, or a network of such circuits, that generates a periodic signal with a specified period, amplitude and shape?
Three contributions address this question.
First, a new architectural description of RFCs is presented, consisting of positive and negative linear dynamic devices (clocks) and switches. Second, the new RFC architecture, on the one hand, characterizes how electrical energy flows through the circuit and, on the other hand, enables an algorithmic framework to compute its periodic output. Third, a synthesis procedure is proposed for constructing RFC‑based waveform generators, including an efficient computation of Fourier coefficients that only needs to be performed once per design. 

The paper is structured as follows. \Cref{sec: prelim} provides the preliminaries and \cref{sec: background} formulates the problem addressed in this paper. \Cref{sec: methods} provides a new architecture of the relay feedback circuits and \cref{sec: Algo} provides the implications of such an architecture. \Cref{sec: synth} describes the algorithm to synthesize waveform generators by combining multiple relay feedback circuits. Finally, \Cref{sec: con} provides the conclusions.
\section{Preliminaries}
\label{sec: prelim}

\subsection{Signal Spaces}
The space of infinitely differentiable functions $u : (0,\infty) \rightarrow \mathbb{R}$ that vanish outside a compact subset of $(0,\infty)$ is denoted by $C_c^{\infty}\big((0,\infty)\big)$, its elements being read on $\mathbb{R}_{\geq 0}$ by setting $u(0) = 0$. The space of square-integrable signals is represented by $\mathbb{L}_2$. The spaces $\mathbb{L}_2(\mathbb{R}_{\geq 0})$ and $\mathbb{L}_2(\mathbb{R}_{\leq 0})$, with the time axes $[0, \infty)$ and $(-\infty, 0]$ respectively, are used as well. 
Write $\mathsf{P}_T$ for truncation to $[0,T]$, so that $(\mathsf{P}_Tu)(t) = u(t)$ for $t \leq T$ and $0$ for $t > T$. The extension of $\mathbb{L}_2$ is defined as

\begin{equation}
    \mathbb{L}_2^e(\mathbb{R}_{\geq 0}) \coloneq \{ u : \mathbb{R}_{\geq 0} \rightarrow \mathbb{R} \mid \lVert \mathsf{P}_Tu\rVert_2 < \infty\ \forall T \in \mathbb{R}_{\geq 0}\}.
\end{equation}
 Note that the extension is particularly useful since it includes periodic signals, which are otherwise excluded from $\mathbb{L}_2$. The space $\mathbb{L}_2^e(\mathbb{R}_{\geq 0})$, denoted $\mathbb{L}_2^e$, carries the circuit signals of this paper.

\subsection{Hankel Operator}
    The Hankel operator $\Gamma$ maps a past input on $(-\infty, 0]$ to the future output on $[0,\infty)$. With $u(t) = \hat{u}(-t)$, where $\hat{u}$ is the past input, it is given by

    \begin{align}
        \Gamma : u \rightarrow y(t) = \int_{0}^{\infty} \rho(t+\theta)u(\theta) \, d\theta,
    \end{align}
    which defines an operator on $\mathbb{L}_2(\mathbb{R}_{\geq 0})$ whenever $\rho$ decays exponentially. A kernel that carries a constant component does not decay, and the integral then converges only for those $u$ for which $\lim_{T\rightarrow\infty}\int_{0}^{T}u\,d\theta$ exists; which then defines $\Gamma$ that is equipped with such a kernel.

\subsection{Relations and Monotonicity} 
Let $\mathbb{U}$ and $\mathbb{Y}$ be real Hilbert spaces. An operator is a set-valued mapping $\mathsf{T} :\mathbb{U} \rightrightarrows\mathbb{Y}$. It induces a graph or relation, $\mathsf{T} \subseteq \mathbb{U} \times \mathbb{Y}$. Here, the notations of an operator and a relation are used interchangeably, and $y \in \mathsf{T}(u)$ denotes $(u, y) \in \mathsf{T}$. \emph{The inverse $(\cdot)^{-1}$, in this paper, is always associated with the relational inverse, unless stated otherwise. The relational inverse always exists, and in general $\mathsf{T}^{-1}\mathsf{T} \neq \mathsf{I}$.}

\begin{definition}
An operator $\mathsf{T}: \mathbb{U} \rightrightarrows\mathbb{U}$ is \textit{monotone} if, for all $u_1, u_2 \in \mathbb{U}$ and all $y_1 \in \mathsf{T}(u_1), y_2 \in \mathsf{T}(u_2)$
\begin{equation}
    \langle u_2-u_1, y_2-y_1 \rangle \geq 0
\end{equation}
\end{definition}
A monotone relation $\mathsf{T}: \mathbb{U} \rightrightarrows\mathbb{U}$ is called \textit{maximal} if its graph is not properly contained in the graph of any other monotone relation. 

\begin{definition}
An operator $\mathsf{T}: \mathbb{U} \rightrightarrows\mathbb{U}$ is \textit{cyclically monotone} if, for every $q \in \mathbb{Z}_{\geq 1}$, all $u_0, \ldots, u_q \in \mathbb{U}$ and all $y_m \in \mathsf{T}(u_m)$, $m = 0, \ldots, q$,
\begin{equation}
    \sum_{m = 0}^{q}\langle y_m, u_m-u_{m+1}\rangle \geq 0, \quad u_{q+1} \coloneq u_0.
\end{equation}
\end{definition}

An operator is said to be \textit{mixed monotone} when it admits a decomposition into the difference of two monotone operators.

\section{Problem Formulation}
\label{sec: background}

\subsection{Relay Feedback Circuits}
\begin{definition}
  Consider two Linear Time Invariant (LTI) devices that are either voltage- or current-controlled and defined as $\mathscr{D}\coloneq\{(v, i) \in \mathbb{L}_2^e\times\mathbb{L}_2^e\mid i\in \mathsf{R}^{-1}(v)\}$ and $\bar{\bar{\mathscr{D}}}\coloneq\{(i, v) \in \mathbb{L}_2^e\times\mathbb{L}_2^e\mid v \in \bar{\bar{\mathsf{R}}}(i)\}$. Consider an ideal relay switch $\mathscr{S} \coloneq \{(z_1,z_2) \mid z_2 \in \mathsf{S}(z_1)\}$, where
    \begin{equation}
   \mathsf{S}(z) = 
    \begin{cases}
        1 & \text{ if } z > 0,\\ 
        [-1,1] & \text{ if } z = 0,\\
        -1 & \text{ if } z < 0.
    \end{cases}
\end{equation}
    Then, a Relay Feedback Circuit (RFC) is defined by one of the two following ways: 
    \begin{enumerate}[i]
        \item The RFC is the series interconnection between $\mathscr{S}$ and the voltage-controlled $\mathscr{D}$ with impedance $\mathsf{R}$. 
         \item The RFC is the parallel interconnection between $\mathscr{S}$ and the current-controlled $\bar{\bar{\mathscr{D}}}$ with impedance $\bar{\bar{\mathsf{R}}}$. 
    \end{enumerate}
    \label{def:relay}
\end{definition}
\begin{figure}[!tb]
    \vspace*{3pt}
    \centering
    \begin{subfigure}[b]{0.49\columnwidth}
        \centering
        \begin{circuitikz}[american voltages, scale=0.85, transform shape]
            \ctikzset{european resistors}
            \draw[teal] (0,2) to [short, i_=$i$] (2.5,2);
            \draw (2.5,2) to [short, -] (2.5,2.6);
            \draw (2.5,2) to [short, -] (2.5,1.4);
            \draw (2.5,2.6) to [/tikz/circuitikz/bipoles/length= 0.75cm, R, l^=$\mathsf{R}_p$, v_=$v$] (3.5, 2.6);
            \draw (2.5,1.4) to [/tikz/circuitikz/bipoles/length= 0.75cm, R, l^=$\mathsf{R}_n$] (3.5, 1.4);
            \draw (3.5,2) to [short, -] (3.5,2.6);
            \draw (3.5,2) to [short, -] (3.5,1.4);
            \draw (3.5,2) to [short, -] (4, 2);
            \draw (4, 2) to [R, l^=$\mathsf{S}$] (4, 0);
            \draw (0,0) to [short, -] (4,0);
            \draw (0,2) to [short, -] (0,0);
            \draw[dashed] (2.4, 1.15) -- (2.4, 3.2) -- (3.6, 3.2) node[below right] {$\mathsf{R}$}-- (3.6, 1.15) -- cycle;
        \end{circuitikz}
        \caption{}
        \label{fig: ioutvin2}
    \end{subfigure}\hfill
        \begin{subfigure}[b]{0.49\columnwidth}
        \centering
        \begin{circuitikz}[american voltages, scale=0.85, transform shape]
            \ctikzset{european resistors}
            \draw (0,2) to [short, *-] (2.5,2);
            \draw (2.5,2) to [short, -] (4,2);
            \draw (2,2) to [/tikz/circuitikz/bipoles/length= 0.75cm, R, l^=$\bar{\bar{\mathsf{R}}}_p$, i_=$i$] (2, 1);
            \draw (2,1) to [/tikz/circuitikz/bipoles/length= 0.75cm, R, l^=$\bar{\bar{\mathsf{R}}}_n$] (2, 0);
            \draw (4, 2) to [R, l^=$\mathsf{S}$] (4, 0);
            \draw (0,0) to [short, *-] (4,0);
            \draw[teal] (0,2) to [open, v^= $v$] (0,0);
            \draw[dashed] (1.8, 0.15) -- (1.8, 1.85)  -- (2.8, 1.85) node[below right] {$\bar{\bar{\mathsf{R}}}$} -- (2.8, 0.15) -- cycle;
        \end{circuitikz}
        \caption{}
        \label{fig: voutiin2}
    \end{subfigure}
    \caption{Circuit diagrams of a relay feedback oscillator circuit for two different configurations. (a) Series interconnection of a voltage-controlled device with a relay. (b) Parallel interconnection of a current-controlled device with a relay. In both, $v$ and $i$ are the pair of the linear device of \cref{def:relay}; the port is shorted in (a) and left open in (b).}
    \label{fig: relay}
\end{figure}
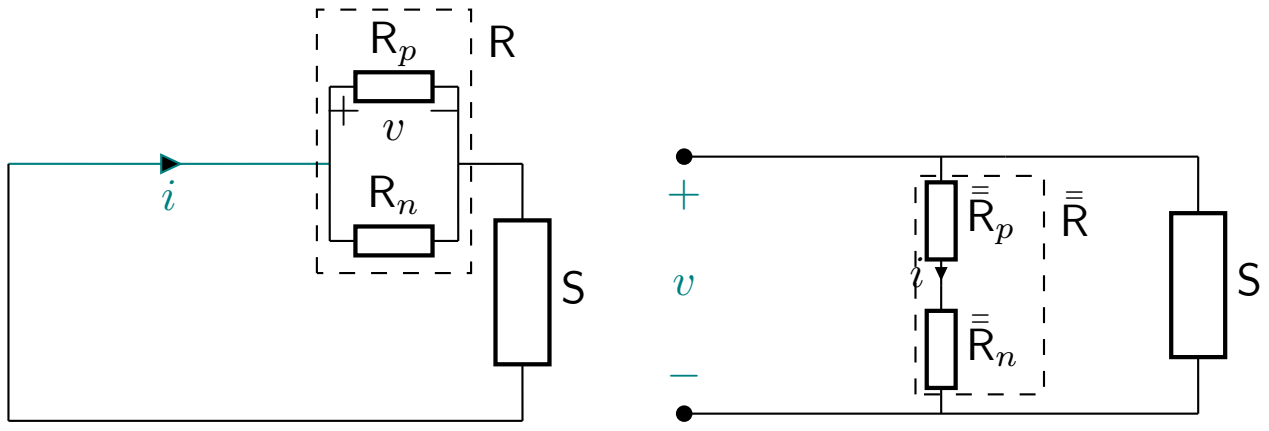

\subsection{Problem Addressed in This Paper}
Consider a user-defined signal $y_{\mathrm{des}}(t;t_d, a_{\mathrm{des}})$ of desired shape, amplitude $a_{\mathrm{des}}$ and period $t_d$. The problem of synthesizing a self-oscillating RFC that generates $y_{\mathrm{des}}(t;t_d, a_{\mathrm{des}})$ amounts to determining a set of constant valued resistors $\{R_1,\ldots, R_{n_r}\}$ together with a set of constant valued inductors $\{L_1,\ldots, L_{n_l}\}$, which construct the voltage-controlled device $\mathscr{D}$, or a set of constant valued resistors together with a set of constant valued capacitors $\{C_1,\ldots, C_{n_c}\}$, which construct the current-controlled device $\bar{\bar{\mathscr{D}}}$, such that the device, in interconnection with $\mathscr{S}$, will generate $y_{\mathrm{des}}(t;t_d, a_{\mathrm{des}})$. Since a single such circuit fixes only the period and the amplitude but not the shape; a network configuration of RFCs is essential, and the design variables are then those of every circuit in the network together with the gain and the delay applied to its output. Throughout, an output $y$ is called a \emph{symmetric periodic output with half period} $h^* > 0$ when it is continuous, $2h^*$-periodic, satisfies $y(t+h^*) = -y(t)$, and vanishes exactly once in $[0, h^*)$, so that the relay switches exactly once per half period. The existence of such an output is assumed throughout.

\par

\section{A Novel Architecture of RFCs}
\label{sec: methods}

\begin{proposition}
Consider the following sets of LTI transfer functions:
\begin{align}
\label{tf_set}
    \mathbb{S}_{p,N}\coloneq&  \left\{\begin{array}{c}
            \Big(H_{0,p} + \frac{H_{1,p}}{s} + \sum\limits_{\mu = 2}^{N} \frac{H_{\mu,p}}{s + \lambda_{\mu,p}}\Big)\mid\\ 
            H_{\mu,p} \geq 0,\ \mu \in \{0, 1, \ldots, N\},\\
            \lambda_{1,p} = 0,\ 0<\lambda_{2,p}<\ldots<\lambda_{N,p},\\
            \text{ for a given } N \in \mathbb{Z}_{\geq 1}
             \end{array}\right\},\notag \\
            \mathbb{S}_{n,M}\coloneq&  \left\{\begin{array}{c}
            -\Big(H_{0,n} + \frac{H_{1,n}}{s} + \sum\limits_{\mu = 2}^{M} \frac{H_{\mu,n}}{s + \lambda_{\mu,n}}\Big)\mid\\ 
            H_{\mu,n} \geq 0,\ \mu \in \{0, 1, \ldots, M\},\\
            \lambda_{1,n} = 0,\ 0<\lambda_{2,n}<\ldots<\lambda_{M,n},\\
            \text{ for a given } M \in \mathbb{Z}_{\geq 1}
             \end{array}\right\}.
\end{align}
 An RFC can be designed by following one of the two architectures below. 
\begin{enumerate}
    \item The RFC is a series interconnection between $\mathscr{S}$ and voltage-controlled $\mathscr{D}$ with impedance $\mathsf{R}$ defined as follows 
         \begin{equation}
      \mathsf{R}^{-1} =\mathsf{R}_p^{-1}+\mathsf{R}_n^{-1}.
  \end{equation}
Here $\mathscr{D}$
    is a parallel interconnection between two LTI devices $\mathscr{D}_p = \{(v, i) \in \mathbb{L}_2^e\times\mathbb{L}_2^e\mid i \in \mathsf{R}_p^{-1}(v), \tilde{i}(s) = \mathcal{H}_{p,N}(s) \tilde{v}(s), \mathcal{H}_{p,N}(s)\in \mathbb{S}_{p,N}\}$ with impedance $\mathsf{R}_p$ and $\mathscr{D}_n = \{(v, i) \in \mathbb{L}_2^e\times\mathbb{L}_2^e\mid i \in \mathsf{R}_n^{-1}(v), \tilde{i}(s) = \mathcal{H}_{n,M}(s) \tilde{v}(s), \mathcal{H}_{n,M}(s)\in \mathbb{S}_{n,M}\}$ with impedance $\mathsf{R}_n$. 

\item The RFC is a parallel interconnection between $\mathscr{S}$ and current-controlled $\bar{\bar{\mathscr{D}}}$ with impedance $\bar{\bar{\mathsf{R}}}$ defined as follows 
  \begin{equation}
     \bar{\bar{\mathsf{R}}} =\bar{\bar{\mathsf{R}}}_p+\bar{\bar{\mathsf{R}}}_n.
  \end{equation}
Here, $\bar{\bar{\mathscr{D}}}$ is a series interconnection between two LTI devices $\bar{\bar{\mathscr{D}}}_p = \{(i, v) \in \mathbb{L}_2^e\times\mathbb{L}_2^e\mid v \in \bar{\bar{\mathsf{R}}}_p(i), \tilde{v}(s) = \bar{\bar{\mathcal{H}}}_{p,N}(s)\tilde{i}(s), \bar{\bar{\mathcal{H}}}_{p,N}(s) \in \mathbb{S}_{p,N}\}$ with impedance $\bar{\bar{\mathsf{R}}}_p$ and $\bar{\bar{\mathscr{D}}}_n = \{(i, v) \in \mathbb{L}_2^e\times\mathbb{L}_2^e\mid v \in \bar{\bar{\mathsf{R}}}_n(i), \tilde{v}(s) = \bar{\bar{\mathcal{H}}}_{n,M}(s)\tilde{i}(s), \bar{\bar{\mathcal{H}}}_{n,M}(s) \in \mathbb{S}_{n,M}\}$ with impedance $\bar{\bar{\mathsf{R}}}_n$.

\end{enumerate}
\label{prop: split}
\end{proposition}
\begin{proof}
Both constructions satisfy \cref{def:relay}. In 1), Kirchhoff's current law gives a voltage-controlled LTI device with admittance $\mathsf{R}^{-1} = \mathsf{R}_p^{-1}+\mathsf{R}_n^{-1}$; in 2), Kirchhoff's voltage law gives a current-controlled LTI device with impedance $\bar{\bar{\mathsf{R}}} = \bar{\bar{\mathsf{R}}}_p+\bar{\bar{\mathsf{R}}}_n$. Interconnecting either with $\mathscr{S}$ yields an RFC.
\end{proof}
In either architecture the input-output operators of the two linear devices are denoted by $\mathsf{G}_p$ and $\mathsf{G}_n$, which are $\mathsf{R}_p^{-1}$ and $\mathsf{R}_n^{-1}$ in 1) and $\bar{\bar{\mathsf{R}}}_p$ and $\bar{\bar{\mathsf{R}}}_n$ in 2). Their transfer functions are denoted by $\mathcal{G}_p \in \mathbb{S}_{p,N}$ and $\mathcal{G}_n \in \mathbb{S}_{n,M}$. Moreover, $\mathsf{G} \coloneq \mathsf{G}_p+\mathsf{G}_n$, so that $y \in \mathsf{G}(u)$ with $u$ and $y$ as in \cref{sec: background}.
\begin{remark}
    Constructing an RFC according to \cref{prop: split} does not by itself guarantee the existence of a periodic output. There exist configurations of this structure for which no periodic behavior occurs. For instance, $\mathcal{G}_p(s) = 2/(s+1)$ and $\mathcal{G}_n(s) = -1/(s+2)$ both belong to \eqref{tf_set}, the linear device is $(s+3)/\big((s+1)(s+2)\big)$, whose real part on the imaginary axis is $6/\lvert(j\omega+1)(j\omega+2)\rvert^{2} > 0$ at every $\omega$, so the dissipative device dominates the active one and the interconnection with $\mathscr{S}$ dissipates yielding no periodic solution. A symmetric periodic output, in turn, constrains the device, specifically on the relay output as it jumps $+1$ to $-1$, or the reverse every switching instant.
\end{remark}

The choice of architecture is inspired by the mixed-feedback mechanism that is central to self-sustaining oscillation \cite{Das2022}, drawing on the biological switches and clocks in mixed-feedback \cite{annurev} and on the electrical negative resistance circuits \cite{Chua1987LinearCircuits}. Specific parameterizations of the impedance (admittance) of linear devices are grounded in their system-theoretic properties and ease of implementation, as revealed in \cref{sec: Algo}.

\section{Implications of the Proposed RFC Architecture}
\label{sec: Algo}

\subsection{Algorithmic Synthesis of RFCs}
Picking the impedance (admittance) of the RFC's linear components from the sets in \eqref{tf_set} gives the corresponding resistance, capacitance and inductance values directly. The following result about the realization of these components as one-port networks is adapted from the Foster synthesis of \cite[pp.~259--260]{Foster1924}, in the resistive form due to \cite{Cauer1926}. In particular, every element of $\mathbb{S}_{n,M}$ has nonpositive residues, so the resistances, inductances and capacitances obtained for $\mathscr{D}_n$ and $\bar{\bar{\mathscr{D}}}_n$ are negative. Note that the Foster forms of \cite{Foster1924, Cauer1926} are, on the other hand, restricted to passive components.

\begin{lemma}
\label{circuits}
Let the sets $\mathbb{S}_{p,N}$ and 
$\mathbb{S}_{n,M}$ be defined according to \eqref{tf_set}. Then, the following statements are true.

    \begin{enumerate}[i)]
        \item  When LTI devices $\mathscr{D}_p = \{(v, i) \in \mathbb{L}_2^e\times\mathbb{L}_2^e\mid i \in \mathsf{R}_p^{-1}(v), \tilde{i}(s) = \mathcal{H}_{p,N}(s) \tilde{v}(s), \mathcal{H}_{p,N}(s)\in \mathbb{S}_{p,N}\}$ and $\mathscr{D}_n = \{(v, i) \in \mathbb{L}_2^e\times\mathbb{L}_2^e\mid i \in \mathsf{R}_n^{-1}(v), \tilde{i}(s) = \mathcal{H}_{n,M}(s) \tilde{v}(s), \mathcal{H}_{n,M}(s)\in \mathbb{S}_{n,M}\}$ are voltage-controlled, for a given $\mathcal{H}_{p,N}(s)\in \mathbb{S}_{p,N}, \mathcal{H}_{n,M}(s)\in \mathbb{S}_{n,M}$, devices $\mathscr{D}_p, \mathscr{D}_n$ are parallel interconnections of series RL branches, with constant resistances $\{R_{0,p}, R_{2,p}, \ldots,  R_{N,p}\}$, $\{R_{0,n}, R_{2,n}, \ldots,  R_{M,n}\}$ and constant inductances $\{L_{1,p}, \ldots,  L_{N,p}\}$, $\{L_{1,n}, \ldots,  L_{M,n}\}$ as follows:
          \begin{align*}
           R_{0,p} &= \frac{1}{H_{0,p}}, \quad R_{0,n} = -\frac{1}{H_{0,n}},\\
           L_{1,p} &= \frac{1}{H_{1,p}}, \quad L_{1,n} = -\frac{1}{H_{1,n}},\\
           L_{\mu,p} &= \frac{1}{H_{\mu,p}}, \; R_{\mu,p} = \lambda_{\mu,p} L_{\mu,p}, \ \forall \mu \in \{2, \ldots N\},\\
           L_{\mu,n} &= -\frac{1}{H_{\mu,n}}, \; R_{\mu,n} = \lambda_{\mu,n} L_{\mu,n}, \ \forall \mu \in \{2, \ldots M\}.
        \end{align*}

         \item  When LTI devices  $\bar{\bar{\mathscr{D}}}_p = \{(i, v) \in \mathbb{L}_2^e\times\mathbb{L}_2^e\mid v \in \bar{\bar{\mathsf{R}}}_p(i), \tilde{v}(s) = \bar{\bar{\mathcal{H}}}_{p,N}(s)\tilde{i}(s), \bar{\bar{\mathcal{H}}}_{p,N}(s) \in \mathbb{S}_{p,N}\}$ and $\bar{\bar{\mathscr{D}}}_n = \{(i, v) \in \mathbb{L}_2^e\times\mathbb{L}_2^e\mid v \in \bar{\bar{\mathsf{R}}}_n(i), \tilde{v}(s) = \bar{\bar{\mathcal{H}}}_{n,M}(s)\tilde{i}(s), \bar{\bar{\mathcal{H}}}_{n,M}(s) \in \mathbb{S}_{n,M}\}$ are current-controlled, for a given $\bar{\bar{\mathcal{H}}}_{p,N}(s)\in \mathbb{S}_{p,N}, \bar{\bar{\mathcal{H}}}_{n,M}(s)\in \mathbb{S}_{n,M}$, devices $\bar{\bar{\mathscr{D}}}_p, \bar{\bar{\mathscr{D}}}_n$ are series interconnections of parallel RC branches, with constant resistances $\{\bar{\bar{R}}_{0,p}, \bar{\bar{R}}_{2,p}, \ldots,  \bar{\bar{R}}_{N,p}\}$, $\{\bar{\bar{R}}_{0,n}, \bar{\bar{R}}_{2,n}, \ldots,  \bar{\bar{R}}_{M,n}\}$ and constant capacitances $\{\bar{\bar{C}}_{1,p}, \ldots,  \bar{\bar{C}}_{N,p}\}$, $\{\bar{\bar{C}}_{1,n}, \ldots,  \bar{\bar{C}}_{M,n}\}$ as follows:
          \begin{align*}
           \bar{\bar{R}}_{0,p} &= H_{0,p}, \quad \bar{\bar{R}}_{0,n} = -H_{0,n},\\
           \bar{\bar{C}}_{1,p} &= \frac{1}{H_{1,p}}, \quad \bar{\bar{C}}_{1,n} = -\frac{1}{H_{1,n}},\\
           \bar{\bar{C}}_{\mu,p} &= \frac{1}{H_{\mu,p}},\; \bar{\bar{R}}_{\mu,p} = \frac{1}{\lambda_{\mu,p}\bar{\bar{C}}_{\mu,p}},\ \forall \mu \in \{2, \ldots N\},\\
          \bar{\bar{C}}_{\mu,n} &= -\frac{1}{H_{\mu,n}},\; \bar{\bar{R}}_{\mu,n} = \frac{1}{\lambda_{\mu,n}\bar{\bar{C}}_{\mu,n}},\ \forall \mu \in \{2, \ldots M\}.
        \end{align*}
    \end{enumerate}
\end{lemma}
\begin{proof}
    Each of the four devices carries the one parameterization $\mathcal{H}(s) = \sigma\big(H_0+\sum_{\mu}H_\mu/(s+\lambda_\mu)\big)$ of \eqref{tf_set}. In i) the admittances of parallel branches add, and
$
        \frac{1}{R_0}+\frac{1}{L_1s}+\sum_{\mu = 2}^{K}\frac{1}{R_\mu+L_\mu s} = \mathcal{H}(s)$
    holds at $1/R_0 = \sigma H_0$, $1/L_\mu = \sigma H_\mu$ and $R_\mu/L_\mu = \lambda_\mu$; in ii) the impedances of series branches add, and the same reading of $\bar{\bar{R}}_\mu/(1+\bar{\bar{R}}_\mu\bar{\bar{C}}_\mu s)$ gives $\bar{\bar{R}}_0 = \sigma H_0$, $1/\bar{\bar{C}}_\mu = \sigma H_\mu$ and $1/(\bar{\bar{R}}_\mu\bar{\bar{C}}_\mu) = \lambda_\mu$. The complete proof is given in \apx{app: lemproof}{I}.
\end{proof}

\begin{remark}
 In case of a parallel interconnection between the linear device and the relay, the relay is an inverting operational amplifier acting as a comparator. It gives the output voltage $v_c = -1\,$V when the output voltage is positive, and $v_c = 1\,$V when it is negative. That voltage is converted back to current by a transconductance amplifier of gain $g_{\mathrm{m}} = 1\,$S \cite{Geiger1985ActiveTutorial}.

 In case of a series interconnection, the relay is a current comparator \cite{Palmisano1996HighDesign,Yu2019AComparator} giving $v_c = -1\,$V when the current $i_{\mathrm{out}}$ is positive, and $v_c = 1\,$V when it is negative.
\end{remark}

\subsection{Energetic Characteristics of RFCs}
For $\mathcal{H}_{p,N}(s) \in \mathbb{S}_{p,N}$ and $\mathcal{H}_{n,M}(s) \in \mathbb{S}_{n,M}$, the transfer functions $\mathcal{H}_{p,N}(s)$ and $-\mathcal{H}_{n,M}(s)$ are relaxation systems. 

For a device carrying $\sigma\big(H_0+\sum_{\mu = 1}^{K}H_\mu/(s+\lambda_\mu)\big)$ with $\lambda_1 = 0 < \lambda_2 < \ldots < \lambda_K$, put $e_\mu(t) \coloneq \mathrm{e}^{-\lambda_\mu t}$ for $t \geq 0$, so that $e_1 \equiv 1$, and
\begin{align}
    \ell_\mu(u) &\coloneq \lim_{T\rightarrow\infty}\int_{0}^{T}\!e_\mu(\theta)u(\theta)\,d\theta,\notag\\
    \mathbb{D} &\coloneq \big\{u \in \mathbb{L}_2(\mathbb{R}_{\geq 0})\bigm\vert \ell_\mu(u) \text{ exists}\notag\\
    &\qquad\qquad\quad \text{for every } \mu \text{ with } H_\mu > 0\big\}.
    \label{eq: dom}
\end{align}
For $\mu \geq 2$ the limit converges absolutely, since $e_\mu \in \mathbb{L}_2(\mathbb{R}_{\geq 0})$ with $\lVert e_\mu\rVert^2 = 1/(2\lambda_\mu)$. Each device carries its own such set, through its own residues; that of the positive device of a configuration is written $\mathbb{D}_p$ and that of the negative device $\mathbb{D}_n$. Throughout, $\langle w_1, w_2\rangle \coloneq \lim_{T\rightarrow\infty}\int_{0}^{T}\!w_1w_2\,d\theta$, the inner product of $\mathbb{L}_2(\mathbb{R}_{\geq 0})$. By \eqref{eq: dom} the limit converges also when $w_1 \in \mathbb{D}$ and $w_2$ is a finite linear combination of those $e_\mu$ for which $H_\mu > 0$. \begin{theorem}
    Suppose an RFC configuration is defined according to \cref{prop: split}. Realize the device carrying $\sigma\big(H_0+\sum_{\mu = 1}^{K}H_\mu/(s+\lambda_\mu)\big)$, with $\sigma = 1$ for $\mathscr{D}_p, \bar{\bar{\mathscr{D}}}_p$ and $\sigma = -1$ for $\mathscr{D}_n, \bar{\bar{\mathscr{D}}}_n$, according to
    \begin{equation}
        \dot{x}_\mu = -\lambda_\mu x_\mu+u, \quad y = \sigma\Big(H_0u+\sum_{\mu = 1}^{K}H_\mu x_\mu\Big).
        \label{eq: devstate}
    \end{equation}
    Then the following statements hold true:
    \begin{enumerate}[i)]
        \item 
       Let the Hankel operators associated with the LTI devices $\mathscr{D}_p$ and $\bar{\bar{\mathscr{D}}}_p$ be denoted by $\Gamma_p$ and $\bar{\bar{\Gamma}}_p$. Then, for all $u, w \in \mathbb{D}_p$,
    \begin{align}
        \langle w, \Sigma_p u \rangle = \langle \Sigma_p w, u \rangle, \quad \langle u, \Sigma_p u \rangle \geq 0,
        \label{cym1}
    \end{align}
    where $\Sigma_p\in \{\Gamma_p, \bar{\bar{\Gamma}}_p\}$. Furthermore, the function $W_p\coloneq \tfrac{1}{2}\sum_{\mu = 1}^{K}H_\mu x_\mu^2$ satisfies, along every solution of \eqref{eq: devstate} with locally integrable $u$ and for almost every $t$,
      \begin{equation}
        \frac{dW_p}{dt} \leq v(t)i(t).
    \end{equation}

     \item 
       Let the Hankel operators associated with the LTI devices $\mathscr{D}_n$ and $\bar{\bar{\mathscr{D}}}_n$ be denoted by $\Gamma_n$ and $\bar{\bar{\Gamma}}_n$. Then, for all $u, w \in \mathbb{D}_n$,
    \begin{align}
        \langle w, \Sigma_n u \rangle = \langle \Sigma_n w, u \rangle, \quad \langle u, \Sigma_n u \rangle \leq 0,
        \label{cym2}
    \end{align}
    where $\Sigma_n\in \{\Gamma_n, \bar{\bar{\Gamma}}_n\}$. Furthermore, the function $W_n\coloneq -\tfrac{1}{2}\sum_{\mu = 1}^{K}H_\mu x_\mu^2$ satisfies, along every solution of \eqref{eq: devstate} with locally integrable $u$ and for almost every $t$,
     \begin{equation}
        \frac{dW_n}{dt} \geq v(t)i(t).
    \end{equation}
    \end{enumerate}
Here $K = N$ for $\mathscr{D}_p, \bar{\bar{\mathscr{D}}}_p$ and $K = M$ for $\mathscr{D}_n, \bar{\bar{\mathscr{D}}}_n$, and $u(t)$ is $v(t)$ for a voltage-controlled device and $i(t)$ for a current-controlled one.
    \label{thm: tfandhankel}
\end{theorem}
\begin{proof}
    The impulse response is $\sigma H_0\delta(t)+\sigma\sum_{\mu}H_\mu e_\mu(t)$, and $\delta(t+\theta) = 0$ for $t > 0$ and $\theta \geq 0$, so the kernel of $\Sigma$ is $\sigma\sum_{\mu}H_\mu e_\mu(t)e_\mu(\theta)$ and $\Sigma u = \sigma\sum_{\mu}H_\mu\ell_\mu(u)e_\mu$. Hence $
        \langle w, \Sigma u\rangle = \sigma\!\!\sum_{\mu\,:\,H_\mu > 0}\!\!H_\mu\ell_\mu(w)\ell_\mu(u)$,
    symmetric in $w$ and $u$, and of the sign of $\sigma$ at $w = u$. Differentiating $W_p$, respectively $W_n$, along \eqref{eq: devstate} and eliminating $\sum_{\mu}H_\mu x_\mu$ with the output equation gives $dW/dt = u(t)y(t)-\sigma\big(H_0u(t)^2+\sum_{\mu = 2}^{K}\lambda_\mu H_\mu x_\mu^2\big)$, in which $H_0u(t)^2+\sum_{\mu = 2}^{K}\lambda_\mu H_\mu x_\mu^2$ are nonnegative. The complete proof is given in \apx{app: thmproof}{II}.
\end{proof}

\subsection{Computation of the Periodic Output by Operator Splitting}
\begin{corollary}

    Consider an RFC configuration according to \cref{prop: split}. Then
    \begin{enumerate}[i)]
        \item The Hankel operators $\Sigma_p\in \{\Gamma_p, \bar{\bar{\Gamma}}_p\}$ satisfy the following inequality for all sets of input-output pairs $\{(u_m,y_m) \mid u_m \in \mathbb{D}_p, y_m = \Sigma_p (u_m), m = 0, \ldots ,q\}$ and for every $q \in \mathbb{Z}_{\geq 1}$:
        \begin{equation}
        \langle y_0, u_0 -u_1 \rangle + \langle y_1, u_1-u_2 \rangle + \ldots + \langle y_q, u_q-u_0 \rangle \geq 0.
        \label{eq: cyclmon1}
        \end{equation}
        
        \item The Hankel operators $\Sigma_n\in \{\Gamma_n, \bar{\bar{\Gamma}}_n\}$ satisfy the following inequality for all sets of input-output pairs $\{(u_m,y_m) \mid u_m \in \mathbb{D}_n, y_m = \Sigma_n (u_m), m = 0, \ldots ,q\}$ and for every $q \in \mathbb{Z}_{\geq 1}$:
        \begin{equation}
        \langle y_0, u_0 -u_1 \rangle + \langle y_1, u_1-u_2 \rangle + \ldots + \langle y_q, u_q-u_0 \rangle \leq 0.
        \label{eq: acyclmon2}
        \end{equation}
        
    \end{enumerate}
    \label{cor: cyclmon}
\end{corollary}
\begin{proof}
    Symmetry of the Hankel operator on $\mathbb{D}$, together with $u_{q+1} \coloneq u_0$, gives
        $\sum_{m = 0}^{q}\langle y_m, u_m-u_{m+1}\rangle = \frac{\sigma}{2}\sum_{m = 0}^{q}\sum_{\mu\,:\,H_\mu > 0}\!H_\mu\ell_\mu(u_m-u_{m+1})^2$,
    whose right-hand side is nonnegative at $\sigma = 1$ and nonpositive at $\sigma = -1$. The complete proof is given in \apx{app: corproof}{III}.
\end{proof}

\begin{proposition}
Let a device of the class \eqref{tf_set} carry $\sigma\big(H_0+\sum_{\mu = 1}^{K}H_\mu/(s+\lambda_\mu)\big)$ with $\lambda_1 = 0$, let $\Sigma$ be its Hankel operator, and let $e_\mu$, $\ell_\mu$ and $\mathbb{D}$ be as in \eqref{eq: dom}. Put
\begin{equation}
    f(u) \coloneq \frac{\sigma}{2}\sum_{\mu\,:\,H_\mu > 0}H_\mu\ell_\mu(u)^2, \quad u \in \mathbb{D}.
    \label{eq: pot}
\end{equation}
Then $f$ is convex on $\mathbb{D}$ for $\sigma = 1$ and concave for $\sigma = -1$, it satisfies $f(u) = \tfrac{1}{2}\langle u, \Sigma u\rangle$, and
\begin{equation}
    \lim_{\varepsilon\rightarrow 0}\frac{f(u+\varepsilon w)-f(u)}{\varepsilon} = \langle \Sigma u, w\rangle, \quad u, w \in \mathbb{D},
    \label{eq: grad}
\end{equation}
with the right-hand side linear in $w$, so that $f$ is G\^{a}teaux differentiable on $\mathbb{D}$. 

\label{prop: potential}
\end{proposition}
\begin{proof}
    $f$ is a finite sum of squares of the linear functionals $\ell_\mu$ of \eqref{eq: dom}, hence convex at $\sigma = 1$ and concave at $\sigma = -1$, and $f(u) = \tfrac{1}{2}\langle u, \Sigma u\rangle$ by $\langle u, \Sigma u\rangle = \sigma\sum_{\mu}H_\mu\ell_\mu(u)^2$. Expanding the squares in \eqref{eq: pot},
$  \frac{f(u+\varepsilon w)-f(u)}{\varepsilon} = \langle \Sigma u, w\rangle + \frac{\varepsilon\sigma}{2}\!\!\sum_{\mu\,:\,H_\mu > 0}\!\!H_\mu\ell_\mu(w)^2$,
    a finite sum, so that $\varepsilon \rightarrow 0$ gives \eqref{eq: grad}. The complete proof is given in \apx{app: potproof}{IV}.
\end{proof}

\begin{lemma}
Let
\begin{equation*}
\begin{aligned}
    \mathcal{G}(s) &= G_0+\sum_{\mu = 1}^{K}\frac{G_\mu}{s+\lambda_\mu}, \quad G_0, G_\mu \in \mathbb{R},\\
    &\quad \lambda_1 = 0 < \lambda_2 < \ldots < \lambda_K,\\
    \mathbb{D}_{\mathcal{G}} &\coloneq \big\{u \in \mathbb{L}_2(\mathbb{R}_{\geq 0}) \mid \ell_\mu(u) \text{ exists}\\
    &\qquad\quad\ \text{for every } \mu \text{ with } G_\mu \neq 0\big\},
\end{aligned}
\end{equation*}
let $\Gamma_{\mathcal{G}}$ be the Hankel operator of $\mathcal{G}$ and $\ell_\mu$ as in \eqref{eq: dom}. Then the following statements hold true.
\begin{enumerate}[i)]
    \item $\langle u, \Gamma_{\mathcal{G}}u\rangle \geq 0$ for every $u \in \mathbb{D}_{\mathcal{G}}$ if and only if $G_\mu \geq 0$ for every $\mu \in \{1, \ldots, K\}$.
    \item Let $G_\mu \geq 0$ for every $\mu \in \{1, \ldots, K\}$. Then $\operatorname{Re}\mathcal{G}(j\omega) \geq 0$ for every $\omega \neq 0$ if and only if $G_0 \geq 0$.
\end{enumerate}
\label{lem: hankelsign}
\end{lemma}
\begin{proof}
    The identity $\langle u, \Gamma_{\mathcal{G}}u\rangle = \sum_{\mu}G_\mu\ell_\mu(u)^2$ holds on $\mathbb{D}_{\mathcal{G}}$. The exponents $\lambda_\mu$ are distinct, so $\ell_1, \ldots, \ell_K$ are linearly independent on $C_c^{\infty}\big((0,\infty)\big) \subset \mathbb{D}_{\mathcal{G}}$, where $u \mapsto \big(\ell_1(u), \ldots, \ell_K(u)\big)$ has image all of $\mathbb{R}^K$. Item i) is therefore $\sum_{\mu}G_\mu z_\mu^2 \geq 0$ for every $z \in \mathbb{R}^K$. For ii), note
        $\operatorname{Re}\mathcal{G}(j\omega) = G_0+\sum_{\mu = 2}^{K}\frac{G_\mu\lambda_\mu}{\lambda_\mu^2+\omega^2}, \quad \omega \neq 0$,
        $\lim_{\lvert\omega\rvert\rightarrow\infty}\operatorname{Re}\mathcal{G}(j\omega) = G_0,$
    the first giving sufficiency and the second necessity. The complete proof is given in \apx{app: hankelsign}{V}.
\end{proof}

To compute the periodic output of an RFC first restrict the signals to one period of the sought output, that is, to
\begin{equation}
    \mathbb{X}_s \coloneq \{z \in \mathbb{L}_2([0,t^*);\mathbb{R}) \mid z(t+h^*) = -z(t)\}, \quad t^* = 2h^*,
    \label{eq: symsub}
\end{equation} %
the subspace in which a symmetric periodic output lies, whose elements are real valued. In fact, $\mathbb{X}_s$ is a closed subspace and hence a real Hilbert space. On $\mathbb{X}_s$ every signal is understood through its $t^*$-periodic extension. 

By Lemma \ref{lem: hankelsign}, the operators $\mathsf{G}_p$ and $-\mathsf{G}_n$ are monotone on $\mathbb{X}_s$, and bounded on $\mathbb{X}_s$. Being linear with a nonnegative quadratic form, they are also maximal monotone. Hence
\begin{align}
          y \in (\mathsf{G}_p+\mathsf{G}_n)u,\quad u \in -\mathsf{S}(y),  
\end{align}
and, since $\mathsf{S}^{-1}$ is odd,
\begin{align}
\label{inclusion}
     (\mathsf{G}_p + \mathsf{G}_n)u + \mathsf{S}^{-1}(u) \ni 0, 
\end{align}
where
\begin{equation}
   \mathsf{S}^{-1}(z) = \begin{cases}
        -\mathbb{R}_{\geq0}, & \text{ if } z=-1,\\
        \mathbb{R}_{\geq0}, & \text{ if } z=1, \\
        \{0\}, &\text{ if } z\in (-1, 1),\\
        \emptyset, &\text{ if } \lvert z \rvert>1.
    \end{cases}
\end{equation}
Therefore, finding an output $y_{\mathrm{out}}(t)$ of an RFC amounts to computing $\mathsf{G}u_{\mathrm{out}}(t)$ where $u_{\mathrm{out}}$ is a solution of the inclusion problem \eqref{inclusion} which involves a difference-of-monotone operator. A mixed-monotone zero-finding algorithm, that is locally convergent, is presented in \cite{Das2022} and improved in \cite{2022arXiv220804765C} for such an inclusion problem. Its basic version is the following.
\begin{algorithm}[H]
    \caption{Mixed-Monotone Zero Finding}
    \begin{algorithmic}
    \State \textbf{Given:} $\mathsf{A}(u) = \mathsf{G}_p u + \mathsf{S}^{-1}(u)$, $\mathsf{B}(u) = \mathsf{G}_n u$, an initial guess $u_1 \in \mathbb{X}_s$ and a tolerance $\varepsilon_{\mathrm{tol}} > 0$
    \For{$r = 1, 2, 3, \ldots$}
    \State solve $0 \in \mathsf{A}(u_{r+1}) + \mathsf{B}(u_r)$ for $u_{r+1}$
    \State \textbf{stop} if $\max \lvert u_{r+1}-u_r\rvert / \max \lvert u_r \rvert < \varepsilon_{\mathrm{tol}}$
    \EndFor
    \State \textbf{return} $u^* = u_{r+1}$
    \end{algorithmic}
    \label{alg: algo2}
\end{algorithm}
Fixing the non-monotone part at the outer iterate $u_r$ gives
\begin{equation}
    \mathsf{Q}(u;u_r) \coloneq
    \mathsf{G}_p(u) + \mathsf{G}_n(u_r) + \mathsf{S}^{-1}(u) \ni 0.
\end{equation}
The inclusion $\mathsf{Q}(u;u_r) \ni 0$ is solved by Douglas--Rachford splitting into $\mathsf{F}_1(u;u_r) = \mathsf{G}_p(u)+\mathsf{G}_n(u_r)$ and $\mathsf{F}_2(u) = \mathsf{S}^{-1}(u)$. One Douglas--Rachford step, written in the variables $u_m, w_m, z_m \in \mathbb{X}_s$ of the inner iteration, reads
\begin{equation}
\label{eq: dr}
\begin{aligned}
    u_m &= \mathrm{res}_{\gamma}(\mathsf{F}_2)(z_m), &\quad w_m &= \mathrm{res}_{\gamma}(\mathsf{F}_1)(2u_m-z_m),\\
    z_{m+1} &= z_m + w_m - u_m, &&
\end{aligned}
\end{equation}
and, provided a solution exists, $u_m$ converges weakly to a solution of $\mathsf{Q}(u;u_r) \ni 0$. The hypothesis for that convergence \cite{BauschkeCombettes2019} is the maximal monotonicity of $\mathsf{F}_1(\cdot\,;u_r)$ and $\mathsf{F}_2$ on $\mathbb{X}_s$. A linear rate is not guaranteed when $H_{0,p} = 0$, since $\operatorname{Re}\mathcal{G}_p(j\omega) \rightarrow 0$ as $\omega \rightarrow \infty$, so that $\mathsf{G}_p$ is monotone but not strongly monotone.  

\begin{example}
\label{ex: base}
Consider an RFC with
\begin{equation}
    \mathcal{G}_p(s) = \frac{2}{s+1}, \qquad \mathcal{G}_n(s) = -\frac{3}{s+2}.
\end{equation}
By \cref{circuits}, this device is realized in the current-controlled architecture of \cref{fig: RCrelaycircuit}(a) by $\bar{\bar{R}}_p = 2\,\Omega$, $\bar{\bar{C}}_p = 0.5\,$F, $\bar{\bar{R}}_n = -1.5\,\Omega$, $\bar{\bar{C}}_n = -1/3\,$F, and in the voltage-controlled architecture of \cref{fig: RCrelaycircuit}(b) by $R_p = 0.5\,\Omega$, $L_p = 0.5\,$H, $R_n = -2/3\,\Omega$, $L_n = -1/3\,$H. The two circuits carry the same $\mathcal{G}_p$ and $\mathcal{G}_n$ and therefore solve the same inclusion \eqref{inclusion}. \Cref{alg: algo2} is run on $\mathbb{X}_s$ at $\varepsilon_{\mathrm{tol}} = 0.005$, started from the sinusoid $\sin(2\pi t/t^*) \in \mathbb{X}_s$, which carries no information about the switching instants. It takes $14$ outer iterations of $400$ Douglas--Rachford steps \eqref{eq: dr} each, at $\gamma = 26.67$. \cref{fig: dr} the simulation against the computed output and the outer iterations.

\begin{figure}[!tb]
    \centering
    \pgfplotslegendfromname{drlegend}

\vspace{2pt}

\begin{tikzpicture}
\begin{axis}[rfcaxis, width=0.53\columnwidth, height=0.42\columnwidth,
             xmin=0, xmax=3.5255, ymin=-1.25, ymax=1.25, ytick={-1,0,1},
             ylabel={$y$ [V], $u$ [A]},
             legend to name=drlegend,
             legend style={font=\scriptsize, legend columns=3}]
  \addplot[mgray, line width=1.6pt] table[x=t, y=vexact] {Figures/fig3a.dat};
  \addlegendentry{$y$, closed form}
  \addplot[mblue, dashed]           table[x=t, y=valg]   {Figures/fig3a.dat};
  \addlegendentry{$y$, Alg.~1}
  \addplot[mred, line width=0.6pt]  table[x=t, y=irelay] {Figures/fig3a.dat};
  \addlegendentry{$u$}
\end{axis}
\end{tikzpicture}%
\hfill
\begin{tikzpicture}
\begin{axis}[width=0.50\columnwidth, height=0.42\columnwidth, ymode=log,
             xlabel={outer iteration $r$}, grid=major, grid style={gray!30},
             tick label style={font=\footnotesize}, label style={font=\footnotesize},
             xmin=0, xmax=15, ymin=6e-4, ymax=4,
             xtick={0,5,10,15}, ytick={1e-3,1e-2,1e-1,1},
             every axis plot/.append style={line width=0.7pt}]
  \addplot[mblue, mark=*, mark size=1.0pt, skip coords between index={13}{14}]
        table[x=k, y=rel] {Figures/fig3b.dat};
  \addplot[mblue, only marks, mark=triangle*, mark size=2.2pt]
        coordinates {(14,8e-4)};
  \addplot[mred, dotted, line width=1pt] coordinates {(0,5e-3) (15,5e-3)};
\end{axis}
\end{tikzpicture}
    \caption{\Cref{alg: algo2} on the RFC of \cref{fig: RCrelaycircuit}. Left: over one period $t^* = 3.5255\,$s, the periodic solution $y$ returned by the algorithm (dashed) on the closed-form limit cycle (grey), and the relay output $u$; the two traces of $y$ differ by at most $2.7\cdot10^{-4}\,$V. Right: the relative change $\max\lvert u_{r+1}-u_r\rvert/\max\lvert u_r \rvert$ of the outer iteration, against the tolerance $\varepsilon_{\mathrm{tol}} = 5\cdot10^{-3}$ (dotted).}
    \label{fig: dr}
\end{figure}
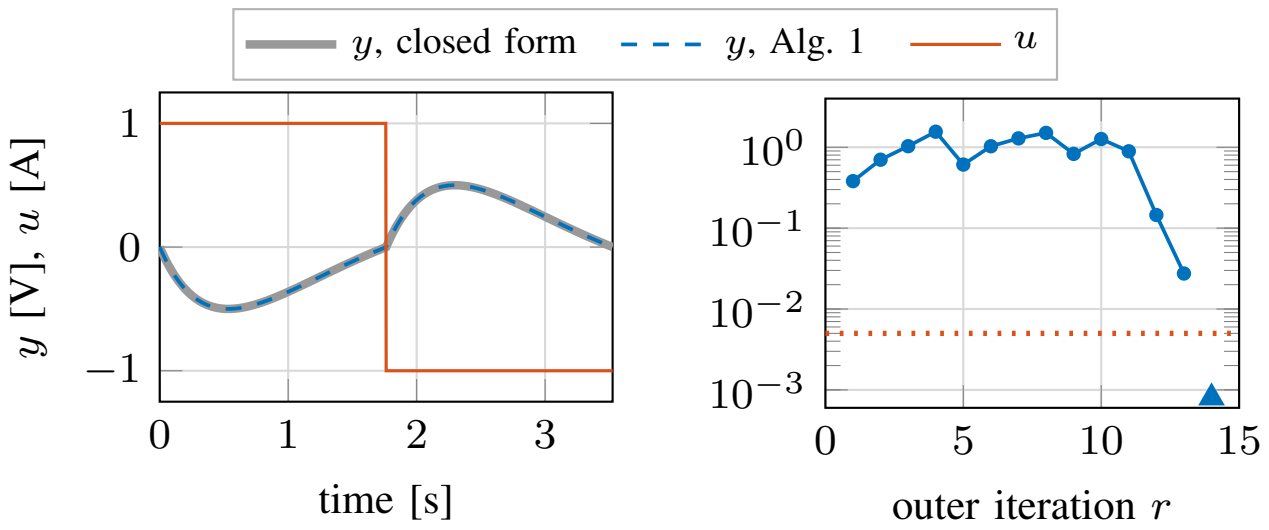

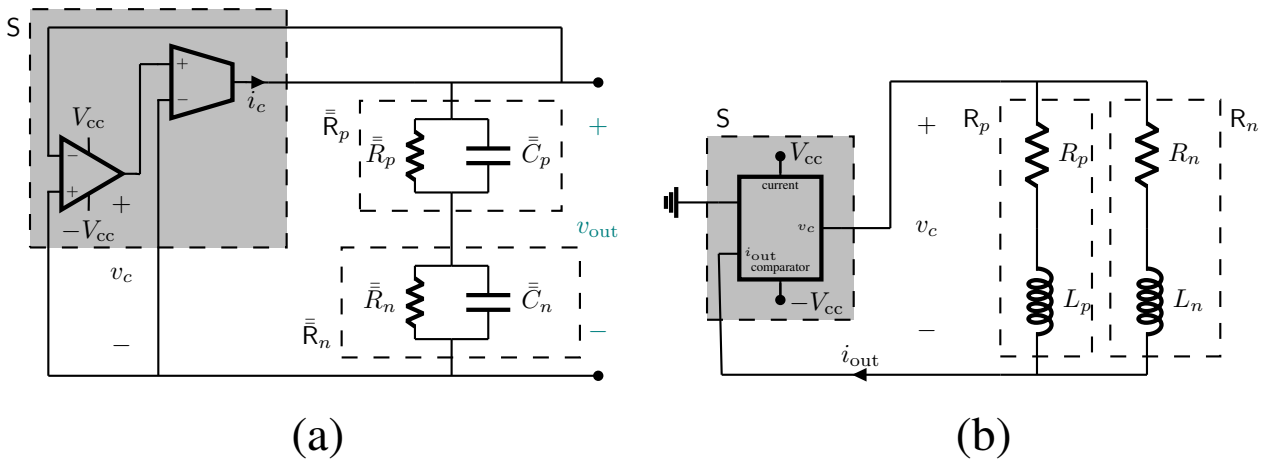
\begin{figure}[!tb]
    \centering
    \begin{subfigure}[b]{0.49\columnwidth}
        \begin{circuitikz}[american voltages,scale=0.485, transform shape]
            \ctikzset{amplifiers/scale=0.5, amp symbol font={\tiny}}
            \fill[gray!50] (-3.25, 1.75) rectangle (0.25, 5);
            \draw (-3,0) to [short, -*] (4.5,0);
            \draw (2.5,4) to [short, -] (2.5, 3.5);
            \draw (2.5,3.5) to [short, -] (2,3.5);
            \draw (2.5,3.5) to [short, -] (3,3.5);
            \draw (2,2.5) to [/tikz/circuitikz/bipoles/length= 0.75cm, R, l^=$\bar{\bar{R}}_p$] (2,3.5);     
            \draw (3,2.5) to [/tikz/circuitikz/bipoles/length= 1cm, C, l_=$\bar{\bar{C}}_p$] (3,3.5);
            \draw (2,2.5) to [short, -] (2.5,2.5);
            \draw (3,2.5) to [short, -] (2.5,2.5);
            \draw (2.5, 2.5) to [short, -] (2.5, 1.5);
            \draw (2,1.5) to [short, -] (2.5,1.5);
            \draw (3,1.5) to [short, -] (2.5,1.5);
            \draw (2,0.5) to [/tikz/circuitikz/bipoles/length= 0.75cm, R, l^=$\bar{\bar{R}}_n$] (2, 1.5);
            \draw (3,0.5) to [/tikz/circuitikz/bipoles/length= 1cm, C, l_=$\bar{\bar{C}}_n$] (3, 1.5);
            \draw (2,0.5) to [short, -] (2.5,0.5);
            \draw (3,0.5) to [short, -] (2.5,0.5);
            \draw (2.5, 0.5) to [short, -] (2.5, 0);
            \draw (0,4) to [short, -] (2,4);
            \draw (2,4) to [short, -*] (4.5,4);

            \draw[teal] (4.5,4) to [open, v^= $v_{\mathrm{out}}$] (4.5,0);
            \draw (4,4) to [short, -] (4, 4.75);
            \draw (4,4.75) to [short, -] (-3, 4.75);

            \draw (-3,3) node[op amp, anchor=-] (opamp) {};
            \draw (-3,4.75) to [short, -] (opamp.-);
            \draw (-3,0) to [short, -] (opamp.+);
            \draw (-2.45, 3.25) node[above] {$V_{\mathrm{cc}}$}  to [short, -] (opamp.up);
            \draw (-2.45, 2.25) node[below] {$-V_{\mathrm{cc}}$}  to [short, -] (opamp.down);

            \draw (-2,2.75) to [open, v^= $v_{c}$] (-2,0);

            \draw (-1.5,4.25) node [gm amp,noinv input up, anchor=+] (vtoi) {};
            \draw(vtoi.out) to [short, -, i_=$i_c$] (0,4);

            \draw (opamp.out) to [short, -] (-1.75,2.75);
            \draw (-1.75,2.75) to [short, -] (-1.75, 4.25);
            \draw (-1.75, 4.25) to [short, -] (vtoi.+);

            \draw (vtoi.-) to [short, -] (-1.5,0);

            \draw[dashed] (1.25, 2.25) -- (4, 2.25) -- (4, 3.75) -- (1.25, 3.75) node[below left] {$\bar{\bar{\mathsf{R}}}_p$} -- cycle;
            \draw[dashed] (1, 0.25) node[above left] {$\bar{\bar{\mathsf{R}}}_n$} -- (4.25, 0.25) -- (4.25, 1.75) -- (1, 1.75)  -- cycle;

            \draw[dashed] (-3.25,1.75) -- (0.25, 1.75) -- (0.25, 5) -- (-3.25, 5) node[below left] {$\mathsf{S}$} -- cycle;
            
        \end{circuitikz} 
        \caption{}
    \end{subfigure}\hfill
     \begin{subfigure}[b]{0.49\columnwidth}
        \begin{circuitikz}[american voltages,scale=0.485, transform shape]
            \ctikzset{amplifiers/scale=0.5, amp symbol font={\tiny}}
            \tikzset{myICwl/.style={muxdemux,
            muxdemux def={Lh=2.5, Rh=2.5, w=2,
            NR=1, NL=2, NB=1, NT=1,},
            muxdemux label={L2 = $i_{\mathrm{out}}$,R1= $v_{c}$, Ni=current, Si = comparator},}
            }
            \fill[gray!50] (-2, 3.25) rectangle (0,0.75);
            \draw (4,0) to [short,-] (2,0);
            \draw (2,0) to [short, -, i_= $i_{\mathrm{out}}$] (-1.8,0);
            
            \draw (2.5,4) to [short, /tikz/circuitikz/bipoles/length= 1cm, R, l^=$R_p$ ] (2.5,2);
            \draw (2.5,2) to [short, L,l^=$L_p$] (2.5,0);

            \draw (4,4) to [short, /tikz/circuitikz/bipoles/length= 1cm, R, l^=$R_n$ ] (4,2);
            \draw (4,2) to [short, L,l^=$L_n$] (4,0);

            \draw (0.5,4) to [short, -] (2,4);
            \draw (2,4) to [short, -] (4,4);
            \draw (1,4) to [open, v^=$v_{c}$] (1,0);

            \draw (-1,2) node[myICwl] (ccomp) {};
            \draw (-1.8, 0) to [short, -] (ccomp.lpin 2);
            \draw (ccomp.rpin 1) to [short, -] (0.5,2);
            \draw (ccomp.tpin 1) to [short, *-]  (-1,2.75) node[above right] {$V_{\mathrm{cc}}$};
            \draw (ccomp.bpin 1) to [short, *-] (-1,1.25) node[below right] {$-V_{\mathrm{cc}}$};
            \draw (ccomp.lpin 1) to[short,-] (-2,2.35) node[ground, rotate = -90] {};

            \draw(0.5,2) to [short, -] (0.5,4);
            \draw[dashed] (2, 0.25) -- (3.25, 0.25) -- (3.25, 3.75) -- (2, 3.75) node[below left] {$\mathsf{R}_{p}$} -- cycle;
            \draw[dashed] (3.5, 0.25)  -- (5, 0.25) -- (5, 3.75) node[below right] {$\mathsf{R}_{n}$} -- (3.5, 3.75)  -- cycle;
            \draw[dashed] (-2, 0.75) -- (0, 0.75) -- (0, 3.25) -- (-2, 3.25) node[above right] {$\mathsf{S}$} -- cycle;
        \end{circuitikz} 
        \caption{}
    \end{subfigure}
    \caption{(a) Circuit diagram of an RFC with a current-controlled linear device $\bar{\bar{\mathscr{D}}}$ as given by \cref{prop: split}. (b) Circuit diagram of an RFC with a voltage-controlled linear device $\mathscr{D}$ as given by \cref{prop: split}. In both diagrams $V_{\mathrm{cc}} = 1\,$V, and the elements of the device carrying $\bar{\bar{\mathsf{R}}}_n$ in (a) and $\mathsf{R}_n$ in (b) take negative values, realized by a negative impedance converter \cite{Chua1987LinearCircuits}.}
    \label{fig: RCrelaycircuit}
\end{figure}
\end{example}

\section{Synthesis of Waveform Generators Using RFCs}
\label{sec: synth}
\subsection{RFC with a Desired Period}
Let there exist a symmetric periodic output of the RFC with period $t^* = 2h^*$. Along the lines of \cite{Astrom1995}, $h^*$ is a solution of
\begingroup\predisplaypenalty=100
\begin{equation}
\label{eq: anti-sol}
\begin{aligned}
    &\frac{H_{1,p}h^*}{2}+\sum_{\mu=2}^{N}\frac{H_{\mu,p}}{\lambda_{\mu,p}}\tanh\Big(\frac{\lambda_{\mu,p}h^*}{2}\Big)\\
    &\qquad = \frac{H_{1,n}h^*}{2}+\sum_{\mu=2}^{M}\frac{H_{\mu,n}}{\lambda_{\mu,n}}\tanh\Big(\frac{\lambda_{\mu,n}h^*}{2}\Big),
\end{aligned}
\end{equation}
\endgroup
whose corresponding output keeps one sign on $(0, h^*)$.

The switching condition \eqref{eq: anti-sol} is exact, of the same kind as the exact frequency-domain condition of Tsypkin \cite{Tsypkin1959} and the exact state-space condition of \cite{Astrom1995}, and is solved without approximation.
Recalling \cref{circuits}, consider a `baseline' RFC with given $\lambda_{\mu,p}, H_{\mu,p}, \forall \mu\in\{1,\ldots, N\}$ and $\lambda_{\mu,n}, H_{\mu,n}, \forall \mu\in\{1,\ldots, M\}$ that produces a periodic signal with period $t^*$. Then changing its period from $t^*$ to a desired period $t_d = \frac{1}{\alpha} t^* $ amounts to scaling the following parameters with $\alpha$,
    \begin{align}
    \label{formulae}
        \lambda_{\mu,p_{\mathrm{new}}} &= \alpha \lambda_{\mu,p}, \quad \lambda_{\mu,n_{\mathrm{new}}} = \alpha \lambda_{\mu,n},\notag\\
        H_{\mu,p_{\mathrm{new}}} &= \alpha H_{\mu,p}, \quad H_{\mu,n_{\mathrm{new}}} = \alpha H_{\mu,n},
    \end{align}
In this way, the output amplitude of the RFC with new period $t_d$ remains identical to the old RFC whose output's period is $t^*$. Since scaling the poles is equivalent to scaling the component values in the circuit, changing the period of an RFC's output needs modifications on the values of $R, L, C$ of the constitutive circuit. To illustrate this, consider the two transfer functions in \cref{tab: RLvalues}.
\begin{table}[!tb]\footnotesize
 \caption{Corresponding $\bar{\bar{R}}$ and $\bar{\bar{C}}$ values of the current-controlled circuit before and after scaling the transfer function from the period $t^* = 3.5255\,$s to $t_d = 5\,$s.}
    \centering
    \begin{tabular}{c||c|c|c|c}
       Transfer function& $\bar{\bar{R}}_p$ & $\bar{\bar{C}}_p$ & $\bar{\bar{R}}_n$ &  $\bar{\bar{C}}_n$ \\ \hhline{=====}
        $\frac{-s+1}{(s+1)(s+2)}$ & $2\,\Omega$ & $0.5$ F & $-1.5\,\Omega$ & $-0.33$ F \\ \hline
        $\frac{-0.7051s + 0.4972}{(s+0.7051)(s+1.4102)}$ & $2\,\Omega$ & $0.71$ F & $-1.5\,\Omega$ & $-0.47$ F \\
    \end{tabular}
    \label{tab: RLvalues}
\end{table}   

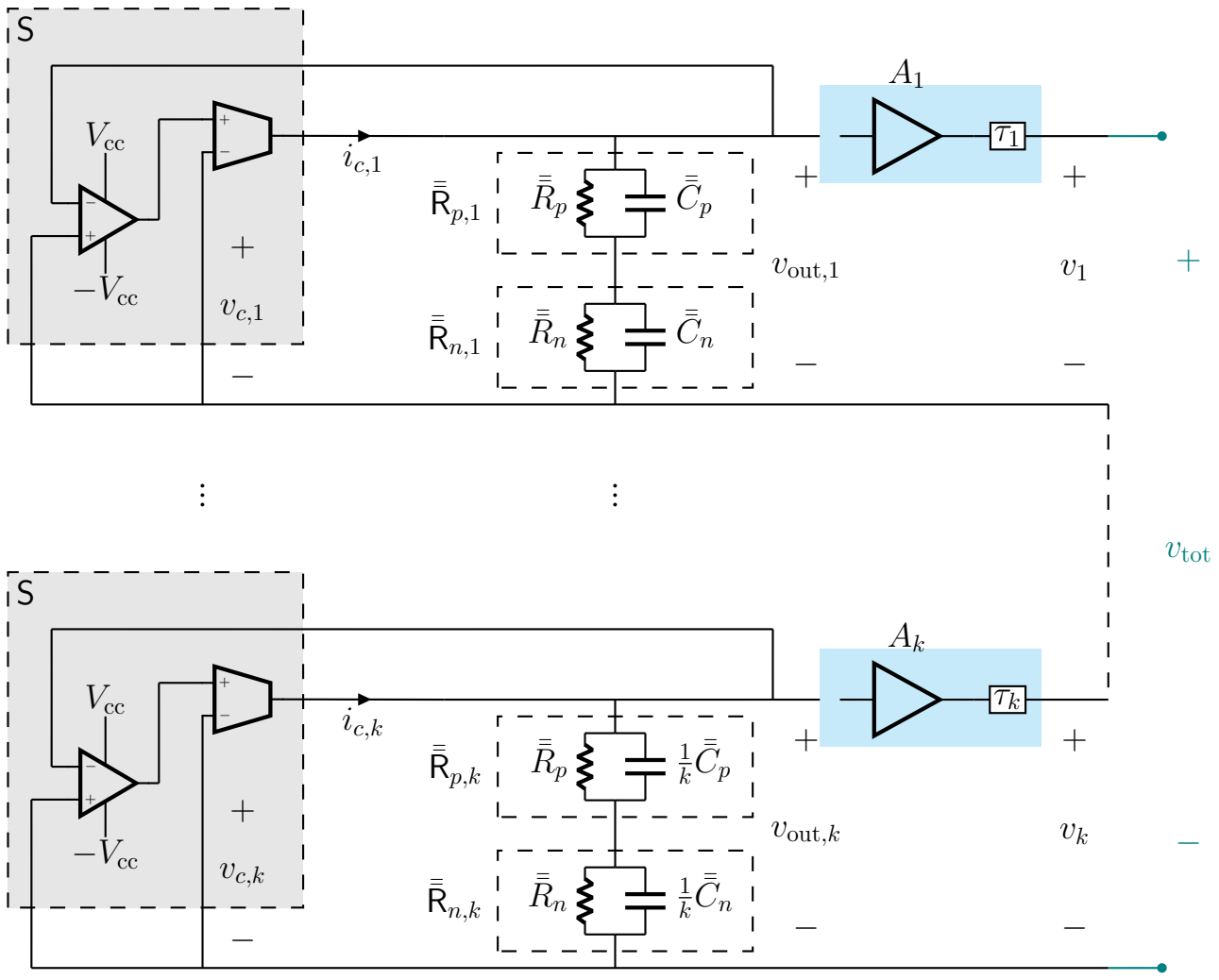
\begin{figure}[!tb]
    \centering
    \newcommand{\rfcbranch}[3]{%
      \begin{scope}[yshift=#3cm]
        \fill[gray!20] (-4.1,0.9) rectangle (0.3,5.9);
        \fill[cyan!20] (8.0,3.3) rectangle (11.3,4.75);
        \draw (-3.75,0) to [short,-] (12.3,0);
        \draw (2.4,4)   to [short,-] (8.0,4);
        \draw (4.95,4)   to [short,-] (4.95,3.5);
        \draw (4.95,3.5) to [short,-] (4.5,3.5);
        \draw (4.95,3.5) to [short,-] (5.4,3.5);
        \draw (4.5,2.5) to [/tikz/circuitikz/bipoles/length=0.75cm, R, l^=$\bar{\bar{R}}_p$] (4.5,3.5);
        \draw (5.4,2.5) to [/tikz/circuitikz/bipoles/length=1cm,   C, l_=$#2\bar{\bar{C}}_p$] (5.4,3.5);
        \draw (4.5,2.5)  to [short,-] (4.95,2.5);
        \draw (5.4,2.5)  to [short,-] (4.95,2.5);
        \draw (4.95,2.5) to [short,-] (4.95,1.5);
        \draw (4.5,1.5)  to [short,-] (4.95,1.5);
        \draw (5.4,1.5)  to [short,-] (4.95,1.5);
        \draw (4.5,0.5) to [/tikz/circuitikz/bipoles/length=0.75cm, R, l^=$\bar{\bar{R}}_n$] (4.5,1.5);
        \draw (5.4,0.5) to [/tikz/circuitikz/bipoles/length=1cm,   C, l_=$#2\bar{\bar{C}}_n$] (5.4,1.5);
        \draw (4.5,0.5)  to [short,-] (4.95,0.5);
        \draw (5.4,0.5)  to [short,-] (4.95,0.5);
        \draw (4.95,0.5) to [short,-] (4.95,0);
        \draw[dashed] (3.2,2.25) rectangle (7.0,3.75);
        \draw[dashed] (3.2,0.25) rectangle (7.0,1.75);
        \node[anchor=east, inner sep=2pt] at (3.05,3.0) {$\bar{\bar{\mathsf{R}}}_{p,#1}$};
        \node[anchor=east, inner sep=2pt] at (3.05,1.0) {$\bar{\bar{\mathsf{R}}}_{n,#1}$};
        \draw (7.8,4) to [open, v^=$v_{\mathrm{out},#1}$] (7.8,0);
        \draw (7.3,4)    to [short,-] (7.3,5.05);
        \draw (7.3,5.05) to [short,-] (-3.45,5.05);
        \draw (-3.2,3) node[op amp, anchor=-] (opamp#1) {};
        \draw (opamp#1.-)  to [short,-] (-3.45,3);
        \draw (-3.45,3)    to [short,-] (-3.45,5.05);
        \draw (opamp#1.+)  to [short,-] (-3.75,2.51);
        \draw (-3.75,2.51) to [short,-] (-3.75,0);
        \draw (opamp#1.up)   to [short,-] (-2.647,3.75)
              node[above, inner sep=1pt] {$V_{\mathrm{cc}}$};
        \draw (opamp#1.down) to [short,-] (-2.647,1.95)
              node[below, inner sep=1pt] {$-V_{\mathrm{cc}}$};
        \draw (-1.2,4.25) node[gm amp, noinv input up, anchor=+] (vtoi#1) {};
        \draw (opamp#1.out) to [short,-] (-1.85,2.755);
        \draw (-1.85,2.755) to [short,-] (-1.85,4.25);
        \draw (-1.85,4.25)  to [short,-] (vtoi#1.+);
        \draw (vtoi#1.-)    to [short,-] (-1.2,0);
        \draw (vtoi#1.out)  to [short,-,i_=$i_{c,#1}$] (2.4,4);
        \draw (-0.6,2.755) to [open, v^=$v_{c,#1}$] (-0.6,0);
        \draw (8.3,4)  to [amp, l^={$A_{#1}$}] (10.3,4);
        \draw (10.3,4) to [short,-] (12.3,4);
        \node[draw, fill=white, inner sep=1.5pt] at (10.8,4) {$\tau_{#1}$};
        \draw (11.8,4) to [open, v^=$v_{#1}$] (11.8,0);
        \draw[dashed] (-4.1,0.9) rectangle (0.3,5.9);
        \node[anchor=north west, inner sep=2pt] at (-4.05,5.85) {$\mathsf{S}$};
      \end{scope}}
    \begin{circuitikz}[american voltages, scale=0.47, transform shape, font=\Large]
        \ctikzset{amplifiers/scale=0.5, amp symbol font={\tiny}}
        \rfcbranch{1}{}{0}
                \rfcbranch{k}{\tfrac{1}{k}}{-8.4}
        \node at (-1.2,-1.25)  {$\vdots$};
        \node at (4.95,-1.25)  {$\vdots$};
        \draw[teal] (12.3,4)    to [short, fill=teal, -o] (13.1,4);
        \draw[teal] (12.3,-8.4) to [short, fill=teal, -o] (13.1,-8.4);
        \draw[dashed] (12.3,0) to [short,-] (12.3,-4.4);
        \draw[teal] (13.5,4) to [open, v^={$v_{\mathrm{tot}}$}] (13.5,-8.4);
            \end{circuitikz}
    \caption{Series combination of $k$ RFCs with a linear device $\bar{\bar{\mathscr{D}}}$ as given by \cref{prop: split}. Each branch carries a relay $\mathsf{S}$ (grey), the two impedances $\bar{\bar{\mathsf{R}}}_{p,k}$ and $\bar{\bar{\mathsf{R}}}_{n,k}$ of its linear device, and the gain and delay circuitry (blue). The output voltage of each relay feedback circuit is scaled by a gain $A_k$ and delayed by $\tau_k$. The series connection adds the resulting voltages $v_{k}$ into the total output voltage $v_{\mathrm{tot}}$.}
    \label{fig: fullRCcircuit}
\end{figure}

\subsection{RFC with a Desired Waveform}
Consider now the problem of generating an arbitrary zero-mean periodic waveform $y_{\mathrm{ref}}(t)$ with period $t_{\mathrm{ref}} = 2h_{\mathrm{ref}}$, in both the current-controlled architecture and the voltage-controlled one. The construction starts from a baseline RFC in either of the two configurations presented in \cref{prop: split} with base period $t^* = t_{\mathrm{ref}}$. The Fourier coefficients of $y_{\mathrm{ref}}(t)$ are then calculated according to
\begin{equation}
    c_{\mathrm{ref},\nu} = \frac{1}{2h_{\mathrm{ref}}}\int_{0}^{2h_{\mathrm{ref}}} y_{\mathrm{ref}}(t)\mathrm{e}^{-\frac{j\nu\pi t}{h_{\mathrm{ref}}}}\,dt,
\end{equation}
for both the reference signal and the relay feedback signal with the same period. The reference signal is then approximated by a network combination of RFCs, with a decreasing period $t_{R_k} = t_{\mathrm{ref}}/k$. 

The approximated signal is a summation of relay signals amplified by a factor $A_k$ and delayed by $\tau_k$. Therefore, the Fourier coefficients of the $k$-th approximation follow, for every frequency index $\nu$, from $\prescript{k}{}{c}_{a,\nu} = \prescript{k-1}{}{c}_{a,\nu} + A_k c_{R_k,\nu}\mathrm{e}^{-j\nu\pi\tau_k/h_{\mathrm{ref}}}$. The branch of order $m$ contributes only at the frequency indices $m, 3m, 5m, \ldots$, starting from $m$. After the loop the first $k$ Fourier coefficients of the approximation equal those of the reference exactly, and the error is the tail beyond the index $k$ which is chosen by the user. \Cref{alg: signalapprox} describes the procedure to approximate a reference signal up to an order $k$.
\begin{algorithm}[H]
    \caption{Approximating a signal with a combination of RFCs}
    \begin{algorithmic}
        \State \textbf{Given:} $y_{\mathrm{ref}}$ with period $t_{\mathrm{ref}} = 2h_{\mathrm{ref}}$, baseline relay signal $y_{R}$ with period $t^* = t_{\mathrm{ref}}$, order $k$; and $c_{R_m,\nu} \coloneq c_{R,\nu/m}$ when $m$ divides $\nu$ and $0$ otherwise
        \State $c_{\mathrm{ref},\nu} \gets \frac{1}{2h_{\mathrm{ref}}}\int_{0}^{2h_{\mathrm{ref}}} y_{\mathrm{ref}}(t)\mathrm{e}^{-\frac{j\nu\pi t}{h_{\mathrm{ref}}}}\,dt$
        \State $c_{R,\nu} \gets \frac{1}{2h_{\mathrm{ref}}}\int_{0}^{2h_{\mathrm{ref}}} y_{R}(t) \mathrm{e}^{-\frac{j\nu\pi t}{h_{\mathrm{ref}}}}\,dt$
        \State $y_{a,0} \gets 0$;\quad $c_{a,\nu} \gets 0$ for all $\nu$
        \For{$m \gets 1$ to $k$}
            \State $\hat{A}_m \gets \frac{c_{\mathrm{ref},m} - c_{a,m}}{c_{R,1}}$
            \State $\varphi_m \gets \angle \hat{A}_m$;\quad $A_m \gets \lvert\hat{A}_m\rvert$
            \State $\tau_m \gets -\varphi_m h_{\mathrm{ref}}/(\pi m)$;\quad \textbf{if} $\tau_m < 0$ \textbf{then} $\tau_m \gets \tau_m + 2h_{\mathrm{ref}}/m$
            \State $y_{a,m}(t) \gets y_{a,m-1}(t) + A_m y_{R}(m(t-\tau_m))$
            \State $c_{a,\nu} \gets c_{a,\nu} + A_m c_{R_m,\nu}\mathrm{e}^{-\frac{j\nu\pi\tau_m}{h_{\mathrm{ref}}}}$ for all $\nu$
        \EndFor
        \State \textbf{return} $y_{a,k}$
    \end{algorithmic}
    \label{alg: signalapprox}
\end{algorithm}

\Cref{alg: signalapprox} costs one discrete Fourier transform of the reference and one of the baseline relay signal, each $O(N_s\log N_s)$ in the number $N_s$ of samples per period, followed by one coefficient update per order. The update of order $m$ touches only the multiples of $m$ among the $N_f$ retained frequency indices, so the updates together cost $O(N_f\log k)$ and the total cost is $O(N_s \log N_s + N_f\log k)$.

In \cref{fig: fullRCcircuit}, a circuit diagram is given for $k$ RC RFCs, where the RFCs are combined in a series interconnection, along with the circuitry that scales and delays each output voltage $v_{\mathrm{out},k}$. The outputs are summed by a series interconnection in the current-controlled architecture, where $y$ is a voltage and Kirchhoff's voltage law adds the branch voltages. Similarly, by a parallel interconnection in the voltage-controlled one, $y$ is a current and Kirchhoff's current law adds the branch currents.

\subsection{Results Related to Waveform Generators}
\label{sec: res}
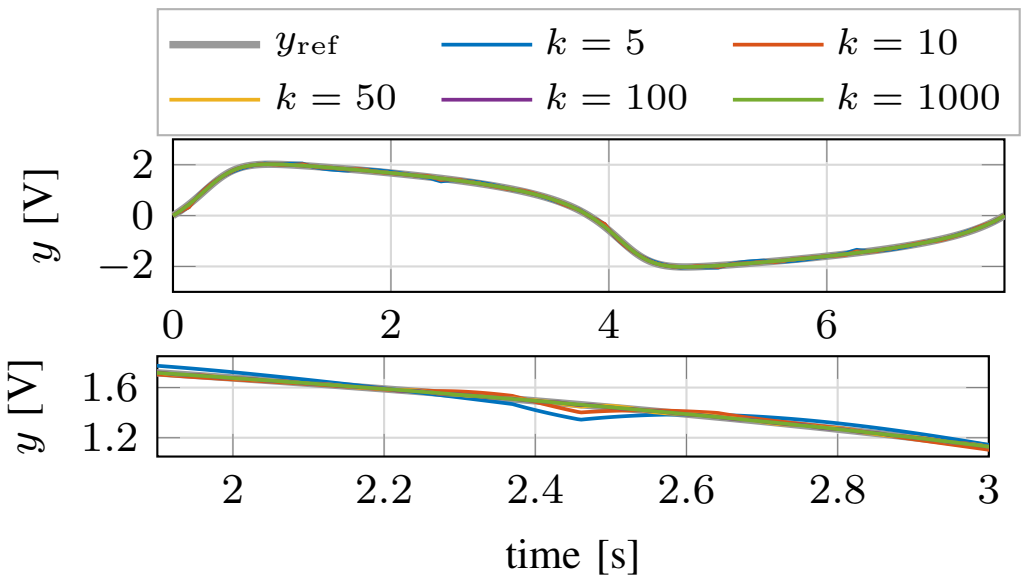
\begin{figure}[!tb]
    \centering
    \begin{tikzpicture}
\begin{axis}[rfcaxis, xmin=0, xmax=7.63, ymin=-3, ymax=3, xlabel={},
             legend style={font=\scriptsize, legend columns=3}]
  \addplot[mgray, line width=1.4pt] table[x=t, y=vref]  {Figures/fig6.dat};
  \addlegendentry{$y_{\mathrm{ref}}$}
  \addplot[mblue]   table[x=t, y=k5]    {Figures/fig6.dat}; \addlegendentry{$k=5$}
  \addplot[mred]    table[x=t, y=k10]   {Figures/fig6.dat}; \addlegendentry{$k=10$}
  \addplot[myellow] table[x=t, y=k50]   {Figures/fig6.dat}; \addlegendentry{$k=50$}
  \addplot[mpurple] table[x=t, y=k100]  {Figures/fig6.dat}; \addlegendentry{$k=100$}
  \addplot[mgreen]  table[x=t, y=k1000] {Figures/fig6.dat}; \addlegendentry{$k=1000$}
\end{axis}
\end{tikzpicture}

\vspace{-3pt}

\begin{tikzpicture}
\begin{axis}[rfcaxis, height=0.26\columnwidth, xmin=1.9, xmax=3.0, ymin=1.05, ymax=1.85,
             ytick={1.2,1.6}]
  \addplot[mgray, line width=1.4pt] table[x=t, y=vref]  {Figures/fig6.dat};
  \addplot[mblue]   table[x=t, y=k5]    {Figures/fig6.dat};
  \addplot[mred]    table[x=t, y=k10]   {Figures/fig6.dat};
  \addplot[myellow] table[x=t, y=k50]   {Figures/fig6.dat};
  \addplot[mpurple] table[x=t, y=k100]  {Figures/fig6.dat};
  \addplot[mgreen]  table[x=t, y=k1000] {Figures/fig6.dat};
\end{axis}
\end{tikzpicture}
    \caption{The Van der Pol oscillator with damping parameter $2$ and its approximation for different orders of $k$. The lower panel magnifies $t \in [1.9, 3.0]\,$s, where the order $k = 5$ departs from the reference by up to $0.12\,$V and the order $k = 10$ by up to $0.062\,$V.}
    \label{fig: kVDP1-increase}
\end{figure}

To test the developed procedure for waveform generator synthesis, an RFC network is built that replicates the solution of the Van der Pol oscillator with damping parameter $2$. Every branch of every network below is the RFC of \cref{ex: base}, carrying $\mathcal{G}_p(s) = 2/(s+1)$ and $\mathcal{G}_n(s) = -3/(s+2)$, rescaled by \eqref{formulae} so that the branch of order $k$ has period $t_{\mathrm{ref}}/k$. The reference period is $t_{\mathrm{ref}} = 2\,$s for $y_{\mathrm{ref},1}$ and $y_{\mathrm{ref},3}$, and $t_{\mathrm{ref}} = 7.6299\,$s for the Van der Pol solution. \Cref{fig: kVDP1-increase} shows the approximation of orders $k = 5, 10, 50, 100$ and $1000$, computed with exact delays. Writing $E_{\mathrm{RMS}} = \sqrt{\frac{1}{t_{\mathrm{ref}}}\int_{0}^{t_{\mathrm{ref}}} \lvert y_{\mathrm{ref}}-y_a \rvert ^{2}\,dt}$ for the root mean square of the error over one period, \Cref{tab: rms} reports $E_{\mathrm{RMS}}$ at the orders $k = 5, 10, 100, 500$ and $1000$, for a sampling time of $t_s = 1\cdot10^{-5}\,$s to which every delay is rounded, and for three reference signals: $y_{\mathrm{ref},1}(t) = \sin(\pi t)$, the solution $y_{\mathrm{ref},2}(t)$ of the Van der Pol oscillator, and $y_{\mathrm{ref},3}(t) = \sin(\pi t) + \sin(2\pi t)$. For all three reference signals the error decays monotonically with the order $k$. The delay $\tau_k$ has to be resolved by the sampling grid. The branch of order $k$ has period $t_{\mathrm{ref}}/k$, so a delay quantized to $t_s$ misplaces its phase by a fraction of order $kt_s/t_{\mathrm{ref}}$ of that period, and the approximation stops improving once this phase error dominates the tail. 

\begin{figure}[!tb]
    \centering
    \begin{tikzpicture}
\begin{axis}[rfcaxis, xmin=0, xmax=2, ymin=-1.5, ymax=1.5, xlabel={},
             legend style={font=\scriptsize}]
  \addplot[mgray, line width=1.4pt] table[x=t, y=vref]   {Figures/fig7.dat};
  \addlegendentry{$y_{\mathrm{ref},1}$}
  \addplot[mblue] table[x=t, y=va]     {Figures/fig7.dat}; \addlegendentry{$y_{a}$}
  \addplot[mred]  table[x=t, y=vafilt] {Figures/fig7.dat}; \addlegendentry{$y_{a,\mathrm{filt}}$}
\end{axis}
\end{tikzpicture}

\vspace{-3pt}

\begin{tikzpicture}
\begin{axis}[rfcaxis, height=0.26\columnwidth, xmin=0, xmax=0.2, ymin=-0.02, ymax=0.62,
             ytick={0,0.3,0.6}, xtick={0,0.05,0.1,0.15,0.2},
             xticklabel style={/pgf/number format/fixed}]
  \addplot[mgray, line width=1.4pt] table[x=t, y=vref]   {Figures/fig7.dat};
  \addplot[mblue] table[x=t, y=va]     {Figures/fig7.dat};
  \addplot[mred]  table[x=t, y=vafilt] {Figures/fig7.dat};
\end{axis}
\end{tikzpicture}
    \caption{Effect of the low-pass filter when generating $y_{\mathrm{ref},1}(t) = \sin(\pi t)$ for $k = 10$. The lower panel magnifies $t \in [0, 0.2]\,$s, where the unfiltered deviation reaches $0.083\,$V and the filtered one $0.0025\,$V; over the whole period the filtered deviation reaches $0.005\,$V.}
    \label{fig: unfiltvsfilt}
\end{figure}
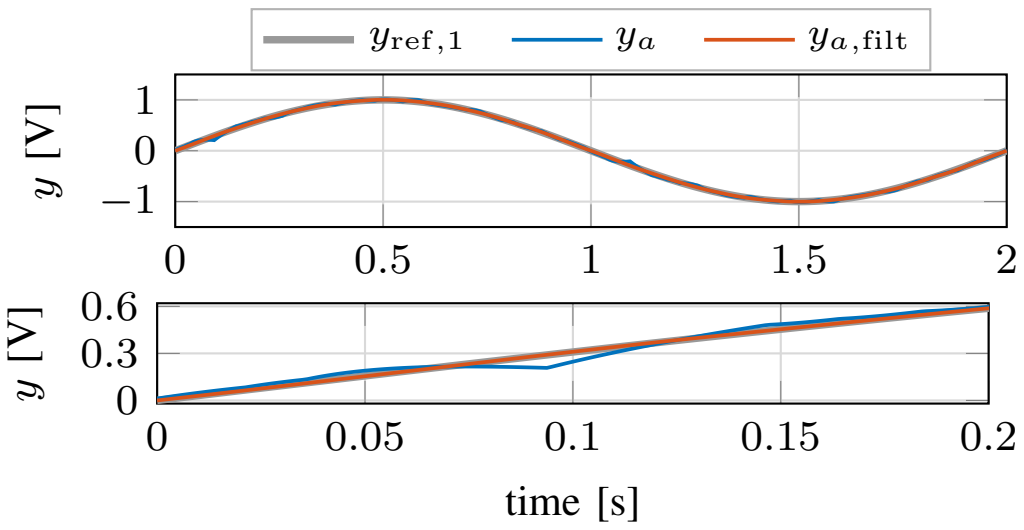

\begin{table}[!tb]\footnotesize\setlength{\tabcolsep}{4pt}
    \caption{RMS error for the three reference signals for increasing orders of $k$, at the sampling time $t_s = 1\cdot10^{-5}\,$s to which every delay is rounded.}
    \centering
    \begin{tabular}{c||c|c|c|c|c}
        $k$ & 5 & 10 & 100 & 500& 1000 \\ \hline \hline
        $E_{RMS,y_{\mathrm{ref},1}}$ & 0.04077 & 0.01871 & 0.00144 & 0.00025 & 0.00010\\
        $E_{RMS,y_{\mathrm{ref},2}}$ & 0.04154 & 0.02545 & 0.00211 & 0.00036 & 0.00015 \\
        $E_{RMS,y_{\mathrm{ref},3}}$ & 0.12817 & 0.04485 & 0.00359 & 0.00052 & 0.00027
    \end{tabular}
    \label{tab: rms}
\end{table}
Although a higher order $k$ results in a better approximation, this also results in a more complex system with more RFCs. Another option to smooth the resulting output signal is to use a low-pass filter. A first-order low-pass filter is taken here, with a transfer function given as
    $\mathcal{F}_{\mathrm{lp}}(s) = \frac{1}{\frac{1}{\omega_c}s+1}$,
where $\omega_c$ is the cut-off frequency of the low-pass filter. Choosing $\omega_c = \frac{2\pi}{t_{\mathrm{ref}}}$, the higher-frequency components of the resulting signal are attenuated. To ensure the accuracy of the approximation, the inverse of this filter is applied to the reference signal. The reference signal and both the unfiltered and the filtered signal of the approximation are shown in \cref{fig: unfiltvsfilt}. Using a low-pass filter, the RMS error is reduced by a factor of approximately 10 and is in the same range as for the order $k = 100$. 

\begin{remark}
The resource count of the network is influenced by the filtered design. The first-order filter brings the $k = 10$ approximation into the accuracy range of the $k = 100$ approximation, so ten branches, ten gains and ten delays suffice for an accuracy that would otherwise require one hundred of each. 
\end{remark}

\begin{remark}
The synthesis assumes that every branch starts from the zero state. A perturbation of that state leaves the orbit which a branch approaches unchanged whenever the limit cycle is locally orbitally stable. But it shifts the asymptotic phase along that orbit, so the relative phases prescribed by $\tau_k$ are no longer met and the superposition degrades. A common time-triggered reset of the branches, which the switch design parameter of Section~III already admits, restores those phases. 
\end{remark}

\section{Conclusion}
\label{sec: con}
In this paper, a method is provided to characterize and synthesize an RFC whose linear components are energetically mixed. These components are either voltage-controlled or current-controlled, and one of them is energy dissipating while the other is energy producing. Furthermore, a method is given to compute the periodic output of an RFC in an algorithmic fashion by exploiting monotonicity. Moreover, a synthesis procedure is given to design a waveform generator by combining RFCs in a network configuration. 

Component tolerances perturb the residues and the poles of the linear device, and compensating such mismatch by a linear controller around the device remains open. In a network, the branches are coupled only through the output summation, so their synchronization, and the uniqueness and stability of the resulting periodic output, are open as well. Note that, for a single RFC, local orbital stability of the symmetric limit cycle is accessible through the Poincar\'e map of the switching surface \cite{Astrom1995, Goncalves2001}. 

\bibliographystyle{IEEEtran}
\bibliography{references1, refnew}
\balance
\ifarxiv
\flushcolsend
\clearpage
\raggedcolsend
\raggedend
\makeatletter
\setlength{\@fptop}{0pt}
\setlength{\@fpsep}{10pt plus 1fil}
\setlength{\@fpbot}{0pt plus 1fil}
\makeatother
\appendices
\crefalias{section}{appendix}
\twocolumn[{%
  \centering{\scshape Use of Generative AI\par}
  \vspace{4pt}
  \begin{minipage}{\textwidth}
  Generative AI tools (ChatGPT 6.3 Astra) were used for the following
  parts of the work presented in this Appendix: proofreading of the
  proofs for correctness and typos, software testing for the simulations.
  All AI-generated content used has been reviewed by the authors, and
  the authors take full responsibility for the content of this entire paper.
  \end{minipage}\par
  \vspace{8pt}
}]

\section{Proof of \texorpdfstring{\cref{circuits}}{Lemma V.1}}
\label{app: lemproof}

\begin{proof}
Consider the LTI devices in \cref{circuits}. Omitting the
subscripts $p$ and $n$, the transfer functions in \eqref{tf_set}
can be expressed as
\begin{equation}
 \begin{aligned}
 \mathcal H(s)&=\sigma\left(H_0+
      \sum_{\mu\in I}\frac{H_\mu}{s+\lambda_\mu}\right),\\
 I&=\{\mu\in\{1,\ldots,K\}\mid H_\mu>0\}.
 \end{aligned}
 \label{eq: unified}
\end{equation}
For the devices $\mathscr{D}_p$ and $\bar{\bar{\mathscr{D}}}_p$,
the transfer functions belong to $\mathbb{S}_{p,N}$ and
$(\sigma,K)=(1,N)$. Similarly, for $\mathscr{D}_n$ and
$\bar{\bar{\mathscr{D}}}_n$, the transfer functions belong to
$\mathbb{S}_{n,M}$ and $(\sigma,K)=(-1,M)$. Here, $H_\mu\geq 0$,
$\mu=0,\ldots,K$, $\lambda_1=0$ and $0<\lambda_2<\ldots<\lambda_K$
for $K\geq2$. For $\mu\in I$, the residue of $\mathcal H(s)$ at
$s=-\lambda_\mu$ is $\sigma H_\mu$. For $H_\mu=0$, $\mu\geq1$,
the corresponding branch is omitted.

\emph{i)} Consider the voltage-controlled device $\mathscr D_p$
or $\mathscr D_n$ with admittance $\mathcal H_{p,N}(s)$ or
$\mathcal H_{n,M}(s)$, respectively. Let $H_0>0$ and let $i_\mu$
denote the current through the $\mu$th series RL branch.
Connecting these branches in parallel with $R_0$ and applying
Kirchhoff's voltage and current laws for zero initial conditions,
one obtains
\begin{align*}
 \tilde v(s)&=(sL_\mu+R_\mu)\tilde i_\mu(s),\quad \mu\in I,\\
 \tilde i(s)&=\frac{\tilde v(s)}{R_0}+\sum_{\mu\in I}\tilde i_\mu(s)\\
 &=\left(\frac{1}{R_0}+
     \sum_{\mu\in I}\frac{1/L_\mu}{s+R_\mu/L_\mu}\right)\tilde v(s).
\end{align*}
Equating the constant terms, poles and residues of the above
admittance and $\mathcal H(s)$ in \eqref{eq: unified} yields
\begin{equation*}
 R_0=\frac{\sigma}{H_0},\quad L_\mu=\frac{\sigma}{H_\mu},
 \quad R_\mu=\lambda_\mu L_\mu,\quad \mu\in I.
\end{equation*}
For $H_0=0$, the resistor $R_0$ and the corresponding term
$\tilde v(s)/R_0$ in the expression of $\tilde i(s)$ are omitted. For $1\in I$, $\lambda_1=0$ and hence, the first
branch consists of the inductor $L_1$ only.

\emph{ii)} Consider the current-controlled device
$\bar{\bar{\mathscr D}}_p$ or $\bar{\bar{\mathscr D}}_n$ with
impedance $\bar{\bar{\mathcal H}}_{p,N}(s)$ or
$\bar{\bar{\mathcal H}}_{n,M}(s)$, respectively. Let $v_\mu$
denote the voltage across the $\mu$th parallel RC branch and
$g_\mu$ the conductance of its resistor. Since these branches are
connected in series with $\bar{\bar R}_0$, the current through
each of them is $i$. For zero initial conditions, one obtains
\begin{align*}
 \tilde i(s)&=(s\bar{\bar C}_\mu+g_\mu)\tilde v_\mu(s),\quad\mu\in I,\\
 \tilde v(s)&=\bar{\bar R}_0\tilde i(s)+\sum_{\mu\in I}\tilde v_\mu(s)\\
 &=\left(\bar{\bar R}_0+
   \sum_{\mu\in I}\frac{1/\bar{\bar C}_\mu}{s+g_\mu/\bar{\bar C}_\mu}
   \right)\tilde i(s).
\end{align*}
Equating the constant terms, poles and residues of the above
impedance and $\mathcal H(s)$ in \eqref{eq: unified} yields
\begin{equation*}
 \bar{\bar R}_0=\sigma H_0,\quad
 \bar{\bar C}_\mu=\frac{\sigma}{H_\mu},\quad
 g_\mu=\lambda_\mu\bar{\bar C}_\mu,\quad \mu\in I.
\end{equation*}
Therefore, $\bar{\bar R}_\mu=1/(\lambda_\mu\bar{\bar C}_\mu)$ for
$\mu\in I$, $\mu\geq 2$. For $1\in I$, $g_1=0$ and the first branch consists of a
capacitor only. For $H_0=0$, $\bar{\bar R}_0=0$ and the series
resistor is replaced by a short circuit. Substituting $\sigma=1$ and $\sigma=-1$
in the expressions obtained in i) and ii) yields the component
values in \cref{circuits}.
\end{proof}

\section{Proof of \texorpdfstring{\cref{thm: tfandhankel}}{Theorem V.1}}
\label{app: thmproof}

\begin{proof}
Consider either of the two RFCs in \cref{prop: split}.
For the LTI device with transfer function \eqref{eq: unified},
the state and output equations in \eqref{eq: devstate} are
\begin{equation*}
 \begin{aligned}
 \dot x_\mu(t)&=-\lambda_\mu x_\mu(t)+u(t),\quad \mu=1,\ldots,K,\\
 y(t)&=\sigma\left(H_0u(t)+\sum_{\mu=1}^K H_\mu x_\mu(t)\right).
 \end{aligned}
\end{equation*}
Here, the input and the output of the device are given by
\begin{equation}
 (u,y)=
 \begin{cases}
 (v,i),&\text{voltage-controlled device},\\
 (i,v),&\text{current-controlled device}.
 \end{cases}
 \label{eq: pow}
\end{equation}
For $\mu\in\{1,\ldots,K\}\setminus I$, the state $x_\mu$ occurs
neither in $y$ nor in the quadratic functions $W_p$ and $W_n$
of \cref{thm: tfandhankel}.

Let $\Sigma$ denote the Hankel operator of the device and
$\mathbb D$ its domain in \eqref{eq: dom}. For $a\in\{p,n\}$,
$\Sigma_a=\Gamma_a$ for $\mathscr D_a$ and
$\Sigma_a=\bar{\bar\Gamma}_a$ for $\bar{\bar{\mathscr D}}_a$.
Hence,
\begin{equation*}
 (\Sigma,\mathbb D)=
 \begin{cases}
  (\Sigma_p,\mathbb D_p),&\sigma=1,\\
  (\Sigma_n,\mathbb D_n),&\sigma=-1.
 \end{cases}
\end{equation*}
Since $\sigma^2=1$, it follows from \eqref{eq: unified} that
the constant term and the residues of $\sigma\mathcal H(s)$ are
nonnegative. Hence, the LTI system with transfer function
$\sigma\mathcal H(s)$ is a relaxation system \cite[Thm.~2]{10384160}. For $H_1>0$, this
transfer function has a pole at the origin. Hence, the assumption
in \cite[Thm.~5]{10384160} that the state matrix is Hurwitz is
not satisfied. The expression of $\Sigma u$ is derived below
using the impulse response of the device.

Recall from \eqref{eq: dom} that
\begin{align*}
 \ell_\mu(u)&=\lim_{T\to\infty}\int_0^T e^{-\lambda_\mu\theta}u(\theta)\,d\theta,\\
 \mathbb D&=\{u\in\mathbb L_2\mid
        \ell_\mu(u)\text{ exists for all }\mu\in I\},
\end{align*}
where $\mathbb L_2=\mathbb L_2(\mathbb R_{\geq 0})$.
For $\lambda_\mu>0$ and
$u\in\mathbb L_2$, the Cauchy--Schwarz inequality yields
\begin{align*}
 \int_0^\infty e^{-\lambda_\mu\theta}|u(\theta)|\,d\theta
 &\leq\left(\int_0^\infty e^{-2\lambda_\mu\theta}\,d\theta\right)^{1/2}\|u\|_2\\
 &=\frac{\|u\|_2}{\sqrt{2\lambda_\mu}}.
\end{align*}
Hence, $\mathbb D=\mathbb L_2$ for $H_1=0$. For $H_1>0$,
$u\in\mathbb L_2$ belongs to $\mathbb D$ if and only if
$\lim_{T\to\infty}\int_0^T u(\theta)\,d\theta$ exists and is finite.
In either case, $\mathbb D$ is a linear subspace of $\mathbb L_2$
containing all the functions in $\mathbb L_2$ with compact support.

Now, the impulse response of the LTI device is given by
\begin{equation*}
 \rho(t)=\sigma H_0\delta(t)+
          \sigma\sum_{\mu\in I}H_\mu e^{-\lambda_\mu t}.
\end{equation*}
Let $\hat u$ be the past input and $u(\theta)=\hat u(-\theta)$
for $\theta\geq0$. For $t>0$, the support of $\delta(t+\cdot)$
is disjoint from $[0,\infty)$. Hence, using the definition of the
Hankel operator in Section~II-B, for $u\in\mathbb D$, one obtains
\begin{equation}
 \begin{aligned}
 (\Sigma u)(t)
 &=\lim_{T\to\infty}\int_0^T \rho(t+\theta)u(\theta)\,d\theta\\
 &=\sigma\sum_{\mu\in I}H_\mu e^{-\lambda_\mu t}\ell_\mu(u).
 \end{aligned}
 \label{eq: rk1}
\end{equation}
In the last equality, $e^{-\lambda_\mu(t+\theta)}
=e^{-\lambda_\mu t}e^{-\lambda_\mu\theta}$ and \eqref{eq: dom} are used.
Multiplying \eqref{eq: rk1} by $w(t)$, $w\in\mathbb D$, integrating
over $[0,T]$ and letting $T\to\infty$ yields
\begin{align}
 \langle w,\Sigma u\rangle
 &=\lim_{T\to\infty}\int_0^T w(t)(\Sigma u)(t)\,dt\notag\\
 &=\sigma\sum_{\mu\in I}H_\mu\ell_\mu(u)\ell_\mu(w)
 =\langle\Sigma w,u\rangle. \label{eq: sym}
\end{align}
In particular, setting $w=u$ in \eqref{eq: sym} yields
\begin{equation}
 \langle u,\Sigma u\rangle=\sigma\sum_{\mu\in I}H_\mu\ell_\mu(u)^2.
 \label{eq: sgn}
\end{equation}
Since $H_\mu>0$ for all $\mu\in I$, \eqref{cym1} and \eqref{cym2}
follow by substituting $\sigma=1$ and $\sigma=-1$, respectively.

For $H_1=0$, using \eqref{eq: rk1} and the above bound on
$|\ell_\mu(u)|$, one obtains
\begin{equation}
 \|\Sigma u\|_2\leq
 \sum_{\mu\in I}\frac{H_\mu|\ell_\mu(u)|}{\sqrt{2\lambda_\mu}}
 \leq\left(\sum_{\mu=2}^K\frac{H_\mu}{2\lambda_\mu}\right)\|u\|_2.
 \label{eq: bnd}
\end{equation}
For $H_1>0$, the term corresponding to $\mu=1$ in \eqref{eq: rk1}
is the constant $\sigma H_1\ell_1(u)$. The remaining terms belong
to $\mathbb L_2$. Hence, $\Sigma u\in\mathbb L_2$ if and only if
$\ell_1(u)=0$. For instance, for $u(t)=e^{-t}$, $\ell_1(u)=1$
and $\Sigma u\notin\mathbb L_2$. In this case,
$\langle w,\Sigma u\rangle$ denotes the pairing in \eqref{eq: sym}.
The limit exists for every $w\in\mathbb D$ by \eqref{eq: dom}.

Next, let $W=W_p$ for $\sigma=1$ and $W=W_n$ for $\sigma=-1$,
i.e.,
\begin{equation*}
 W(x)=\frac{\sigma}{2}\sum_{\mu\in I}H_\mu x_\mu^2.
\end{equation*}
For any locally integrable input $u$, the state $x$ in
\eqref{eq: devstate} is locally absolutely continuous. Taking the
time derivative of $W$ along the state trajectory, one obtains
for almost every $t$,
\begin{align}
 \frac{dW}{dt}
 &=\sigma\sum_{\mu\in I}H_\mu x_\mu(-\lambda_\mu x_\mu+u)\notag\\
 &=u(y-\sigma H_0u)-\sigma\sum_{\mu\in I}\lambda_\mu H_\mu x_\mu^2\notag\\
 &=vi-\sigma\left(H_0u^2+
       \sum_{\mu=2}^K\lambda_\mu H_\mu x_\mu^2\right).
 \label{eq: diss}
\end{align}
In the last equality, \eqref{eq: pow} and $\lambda_1=0$ are used.
Since $H_0\geq0$ and $\lambda_\mu H_\mu\geq0$, it follows that
\begin{equation*}
 \frac{dW_p}{dt}\leq v(t)i(t),\qquad
 \frac{dW_n}{dt}\geq v(t)i(t).
\end{equation*}
\end{proof}

\subsection{Determination of the state of the LTI device}

Taking the Laplace transform of \eqref{eq: devstate}, for any
input admitting a Laplace transform, one obtains
\begin{align*}
 \tilde x_\mu(s)&=\frac{\tilde u(s)+x_\mu(0)}{s+\lambda_\mu},\\
 \tilde y(s)&=\mathcal H(s)\tilde u(s)
       +\sigma\sum_{\mu\in I}\frac{H_\mu x_\mu(0)}{s+\lambda_\mu}.
\end{align*}
For $x(0)=0$, one obtains $\tilde y(s)=\mathcal H(s)\tilde u(s)$
as in \cref{prop: split}. Now, let $u$ be locally integrable on
$(-\infty,t]$ and define $u_t(\theta)=u(t-\theta)$, $\theta\geq0$.
For $R>0$, let $x_R=(x_{1,R},\ldots,x_{K,R})^\top$ be the state
in \eqref{eq: devstate} with $x_R(t-R)=0$. Then,
\begin{align*}
 x_{\mu,R}(t)&=\int_{t-R}^t e^{-\lambda_\mu(t-\tau)}u(\tau)\,d\tau\\
 &=\int_0^R e^{-\lambda_\mu\theta}u_t(\theta)\,d\theta.
\end{align*}
Now, for $u_t\in\mathbb D$, $\lim_{R\to\infty}x_{\mu,R}(t)
=\ell_\mu(u_t)$ for all $\mu\in I$. Hence, using \eqref{eq: sgn},
\begin{equation*}
 \lim_{R\to\infty}W(x_R(t))
 =\frac{\sigma}{2}\sum_{\mu\in I}H_\mu\ell_\mu(u_t)^2
        =\frac12\langle u_t,\Sigma u_t\rangle.
\end{equation*}

Consider now a locally integrable $T$-periodic input $u$ on
$\mathbb R$, $T>0$. If $u$ is nonzero on a set of positive
measure, $u_t\notin\mathbb L_2$, since the integral of $|u|^2$
is the same over every period. Furthermore, if
$\lim_{R\to\infty}\int_{t-R}^t u(\theta)\,d\theta$ exists and
is finite, then, for any $a<b$,
\begin{equation*}
 \int_a^b u(\theta)\,d\theta
 =\lim_{n\to\infty}\int_{a-nT}^{b-nT}u(\theta)\,d\theta=0,
\end{equation*}
which implies that $u=0$ almost everywhere. To determine a
$T$-periodic state, integrating \eqref{eq: devstate} over
$[t-T,t]$ and substituting $x_\mu(t-T)=x_\mu(t)$ yields
\begin{align*}
 x_\mu(t)&=e^{-\lambda_\mu T}x_\mu(t)\\
 &\quad+\int_{t-T}^{t}e^{-\lambda_\mu(t-\theta)}u(\theta)\,d\theta.
\end{align*}
Therefore, for $\lambda_\mu>0$, the unique $T$-periodic solution
is given by
\begin{equation}
 x_\mu^{\mathrm{per}}(t)=
 \frac{\displaystyle\int_{t-T}^t e^{-\lambda_\mu(t-\theta)}
       u(\theta)\,d\theta}{1-e^{-\lambda_\mu T}}.
 \label{eq: periodicstate}
\end{equation}
Indeed, substituting $\theta=\tau+T$ in the expression of
$x_\mu^{\mathrm{per}}(t+T)$ gives $x_\mu^{\mathrm{per}}(t)$.
Differentiating \eqref{eq: periodicstate} with respect to $t$,
for almost every $t$, one obtains
\begin{align*}
 \dot x_\mu^{\mathrm{per}}(t)+\lambda_\mu x_\mu^{\mathrm{per}}(t)
 &=\frac{u(t)-e^{-\lambda_\mu T}u(t-T)}{1-e^{-\lambda_\mu T}}\\
 &=u(t).
\end{align*}
Since $1-e^{-\lambda_\mu T}\ne0$, the periodicity condition
determines $x_\mu^{\mathrm{per}}(t)$ uniquely.

For $\lambda_1=0$, $x_1(t)=x_1(0)+\int_0^t u(\theta)\,d\theta$
is $T$-periodic if and only if $\int_0^T u(\theta)\,d\theta=0$.
In this case, any choice of $x_1(0)$ results in a periodic solution.

Let $T=2h$ and $u(t+h)=-u(t)$. Then,
\begin{align*}
 x_1(t+h)+x_1(t)
 &=2x_1(0)+\int_0^h u(\theta)\,d\theta\\
 &\quad+\int_0^t\big(u(\theta+h)+u(\theta)\big)\,d\theta\\
 &=2x_1(0)+\int_0^h u(\theta)\,d\theta.
\end{align*}
Thus, the condition $x_1(t+h)=-x_1(t)$ determines $x_1(0)$
uniquely. Substituting for $x_1(0)$, one obtains
\begin{equation}
 x_1^{\mathrm{per}}(t)=\int_0^t u(\theta)\,d\theta
               -\frac12\int_0^h u(\theta)\,d\theta.
 \label{eq: intnormalization}
\end{equation}
For $\lambda_\mu>0$, substituting $\theta=\tau+h$ in the expression
of $x_\mu^{\mathrm{per}}(t+h)$ in \eqref{eq: periodicstate} yields
$x_\mu^{\mathrm{per}}(t+h)=-x_\mu^{\mathrm{per}}(t)$. 

For $H_1>0$, the current $i_1$ through the inductor in i) of
\cref{circuits} and the voltage $v_1$ across the capacitor in ii)
are given by $\sigma H_1x_1$ in the respective realizations.
Using the expressions of $L_1$ and $\bar{\bar C}_1$, one obtains
\begin{align*}
 L_1 i_1&=x_1,\quad \dot x_1=v
                 &&\text{in case i)},\\
 \bar{\bar C}_1 v_1&=x_1,\quad \dot x_1=i
                 &&\text{in case ii)}.
\end{align*}
Thus, $x_1$ is the flux linkage in i) and the charge in ii).
In either case, the contribution of this branch to $W$ is
$\sigma H_1x_1^2/2$ and the power dissipated in the branch is
zero by \eqref{eq: diss}.

\section{Proof of \texorpdfstring{\cref{cor: cyclmon}}{Corollary V.1.1}}
\label{app: corproof}

\begin{proof}
Let $(\Sigma,\mathbb D)=(\Sigma_p,\mathbb D_p)$ or
$(\Sigma_n,\mathbb D_n)$ as in \cref{thm: tfandhankel}. For
$q\in\mathbb Z_{\geq1}$ and $u_0,\ldots,u_q\in\mathbb D$, let
$y_m=\Sigma u_m$, $m=0,\ldots,q$, and $u_{q+1}=u_0$.
Using the linearity of $\Sigma$ and \eqref{eq: sym}, one obtains
\begin{align*}
 &\langle\Sigma(u_m-u_{m+1}),u_m-u_{m+1}\rangle\\
 &\quad=\langle\Sigma u_m,u_m\rangle
       +\langle\Sigma u_{m+1},u_{m+1}\rangle\\
 &\qquad\quad-2\langle\Sigma u_m,u_{m+1}\rangle.
\end{align*}
Now, summing both sides of the above equality over $m$ and
using $u_{q+1}=u_0$, it follows that
\begin{align*}
 &\sum_{m=0}^q\langle y_m,u_m-u_{m+1}\rangle\\
 &\quad=\frac12\sum_{m=0}^q
 \langle\Sigma(u_m-u_{m+1}),u_m-u_{m+1}\rangle\\
 &\quad=\frac{\sigma}{2}\sum_{m=0}^q\sum_{\mu\in I}
        H_\mu\ell_\mu(u_m-u_{m+1})^2.
\end{align*}
Since $u_m-u_{m+1}\in\mathbb D$, using \eqref{cym1} for
$\Sigma=\Sigma_p$ and \eqref{cym2} for $\Sigma=\Sigma_n$ yields
\eqref{eq: cyclmon1} and \eqref{eq: acyclmon2}, respectively.
\end{proof}

\section{Proof of \texorpdfstring{\cref{prop: potential}}{Proposition V.1}}
\label{app: potproof}

\begin{proof}
Consider the function $f$ in \eqref{eq: pot}. Using
\eqref{eq: sgn}, for any $u\in\mathbb D$, one has
\begin{equation*}
 f(u)=\frac{\sigma}{2}\sum_{\mu\in I}H_\mu\ell_\mu(u)^2
     =\frac12\langle u,\Sigma u\rangle.
\end{equation*}
Now, for $u,w\in\mathbb D$ and $\vartheta\in[0,1]$,
\begin{align*}
 &\vartheta f(u)+(1-\vartheta)f(w)-f(\vartheta u+(1-\vartheta)w)\\
 &\quad=\frac{\sigma}{2}\sum_{\mu\in I}H_\mu\big\{
       \vartheta\ell_\mu(u)^2+(1-\vartheta)\ell_\mu(w)^2\\
 &\hspace{15mm}-(\vartheta\ell_\mu(u)+(1-\vartheta)\ell_\mu(w))^2\big\}\\
 &\quad=\frac{\sigma}{2}\vartheta(1-\vartheta)
       \sum_{\mu\in I}H_\mu\big(\ell_\mu(u)-\ell_\mu(w)\big)^2.
\end{align*}
Hence, $f$ is convex for $\sigma=1$ and concave for $\sigma=-1$.

For $u,w\in\mathbb D$ and $\varepsilon\in\mathbb R$, expanding
$f(u+\varepsilon w)$ and using \eqref{eq: sym} yields
\begin{equation}
 \begin{aligned}
 f(u+\varepsilon w)-f(u)
 &=\frac{\varepsilon}{2}\big(\langle w,\Sigma u\rangle+
                   \langle u,\Sigma w\rangle\big)\\
 &\quad+\varepsilon^2 f(w)\\
 &=\varepsilon\langle\Sigma u,w\rangle+\varepsilon^2 f(w).
 \end{aligned}
 \label{eq: increment}
\end{equation}
Dividing both sides of \eqref{eq: increment} by $\varepsilon$
and taking the limit as $\varepsilon\to0$, it follows that
\begin{equation*}
 Df(u)w=\lim_{\varepsilon\to0}
 \frac{f(u+\varepsilon w)-f(u)}{\varepsilon}
 =\langle\Sigma u,w\rangle,
\end{equation*}
which is linear in $w$. Hence, $f$ is G\^{a}teaux differentiable
on $\mathbb D$ in the sense of \eqref{eq: grad}.
\end{proof}

\subsection{Representation of the derivative of \texorpdfstring{$f$}{f}}

Let $u\in\mathbb D$. For $H_1=0$, $\mathbb D=\mathbb L_2$ and,
by \eqref{eq: bnd}, the gradient of $f$ in $\mathbb L_2$ is
$\Sigma u$. For $H_1>0$ and $\ell_1(u)=0$, $\Sigma u\in\mathbb L_2$
and $|Df(u)w|\leq\|\Sigma u\|_2\|w\|_2$ for all $w\in\mathbb D$.

Consider now $H_1>0$ and $\ell_1(u)\ne0$. Let
$w_n(t)=\frac1n\mathbf1_{[0,n]}(t)$, $n\geq1$. Then, $w_n\in\mathbb D$ and
\begin{align*}
 \|w_n\|_2&=\frac{1}{\sqrt n},\qquad \ell_1(w_n)=1,\\
 \ell_\mu(w_n)&=\frac{1-e^{-\lambda_\mu n}}{n\lambda_\mu},
                    \qquad\mu=2,\ldots,K.
\end{align*}
Thus, $\|w_n\|_2\to0$, whereas, by \eqref{eq: sym},
\begin{equation*}
 \lim_{n\to\infty}Df(u)w_n=\sigma H_1\ell_1(u).
\end{equation*}
Since $\sigma H_1\ell_1(u)\ne0$, $Df(u)$ is unbounded on
$\mathbb D$ with respect to the $\mathbb L_2$ norm.

For $H_1>0$, define a norm on $\mathbb D$ as
\begin{equation}
 \|w\|_{\mathbb D}^2=\|w\|_2^2+|\ell_1(w)|^2.
 \label{eq: energyip}
\end{equation}
Using $|\ell_\mu(w)|\leq\|w\|_2/\sqrt{2\lambda_\mu}$ for
$\mu\geq2$, one obtains
\begin{align*}
 |Df(u)w|&\leq H_1|\ell_1(u)\ell_1(w)|
        +\sum_{\mu=2}^K\frac{H_\mu}{2\lambda_\mu}\|u\|_2\|w\|_2\\
 &\leq C\|u\|_{\mathbb D}\|w\|_{\mathbb D},\\
 |f(w)|&\leq\tfrac C2\|w\|_{\mathbb D}^2,
\end{align*}
where $C=H_1+\sum_{\mu=2}^K H_\mu/(2\lambda_\mu)$.
Substituting $\varepsilon=1$ in \eqref{eq: increment} yields
\begin{equation*}
 \frac{|f(u+w)-f(u)-Df(u)w|}{\|w\|_{\mathbb D}}
 \leq\frac C2\|w\|_{\mathbb D},\quad w\ne0.
\end{equation*}
Therefore, $f$ is Fr\'echet differentiable with respect to the
norm defined in \eqref{eq: energyip}.

Consider the Hilbert space $\mathbb H_\Sigma=\mathbb L_2\oplus
\mathbb R$ equipped with the inner product
\begin{equation*}
 ((u,a),(w,b))_{\mathbb H_\Sigma}=\langle u,w\rangle+ab.
\end{equation*}
Define $\iota:\mathbb D\to\mathbb H_\Sigma$ by
$\iota u=(u,\ell_1(u))$. Then, $\|\iota u\|_{\mathbb H_\Sigma}
=\|u\|_{\mathbb D}$. For any $u\in\mathbb D$ and $a\in\mathbb R$,
using the sequence $w_n$ defined above, one obtains
\begin{equation*}
 \begin{aligned}
 \iota\big(u+(a-\ell_1(u))w_n\big)
 &=\big(u+(a-\ell_1(u))w_n,a\big)\\
 &\longrightarrow(u,a).
 \end{aligned}
\end{equation*}
Furthermore, for any $v\in\mathbb L_2$, the truncation
$\mathsf P_n v$ belongs to $\mathbb D$ and
$\|v-\mathsf P_n v\|_2\to0$. Hence, $\iota(\mathbb D)$ is dense
in $\mathbb H_\Sigma$.

It follows from \eqref{eq: rk1} that
$\Sigma u-\sigma H_1\ell_1(u)\in\mathbb L_2$. This decomposition
of $\Sigma u$ into a constant and a square integrable function
is unique, since the only constant function in $\mathbb L_2$
is the zero function. Thus, for $u,w\in\mathbb D$,
\begin{equation}
 \begin{aligned}
 \langle\Sigma u,w\rangle
 &=\int_0^\infty\big((\Sigma u)(t)-\sigma H_1\ell_1(u)\big)w(t)\,dt\\
 &\quad+\sigma H_1\ell_1(u)\ell_1(w).
 \end{aligned}
 \label{eq: pairingembed}
\end{equation}
Now, for $(v,a)\in\mathbb H_\Sigma$, define
\begin{equation}
 \widehat\Sigma(v,a)=
 \left(\sigma\sum_{\mu=2}^K H_\mu\ell_\mu(v)e^{-\lambda_\mu(\cdot)},
       \sigma H_1a\right).
 \label{eq: hilberthankel}
\end{equation}
Since $\lambda_\mu>0$ for $\mu\geq2$, the first component
belongs to $\mathbb L_2$ for every $v\in\mathbb L_2$. As in
\eqref{eq: bnd}, its norm is bounded by
$\sum_{\mu=2}^K H_\mu\|v\|_2/(2\lambda_\mu)$. Hence,
$\widehat\Sigma$ is of finite rank and $\|\widehat\Sigma\|\leq C$.
Furthermore, for $(w,b)\in\mathbb H_\Sigma$,
\begin{align*}
 \big(\widehat\Sigma(v,a),(w,b)\big)_{\mathbb H_\Sigma}
 &=\sigma\sum_{\mu=2}^K H_\mu\ell_\mu(v)\ell_\mu(w)
   +\sigma H_1ab.
\end{align*}
Interchanging $(v,a)$ and $(w,b)$ leaves the right hand side
unchanged. Hence, $\widehat\Sigma$ is self-adjoint. Substituting
$\iota u$ and $\iota w$ for $(v,a)$ and $(w,b)$, respectively,
and using \eqref{eq: pairingembed}, one obtains
\begin{equation*}
 (\widehat\Sigma\iota u,\iota w)_{\mathbb H_\Sigma}
 =\langle\Sigma u,w\rangle=Df(u)w.
\end{equation*}
Thus, for $F(x)=\tfrac12(x,\widehat\Sigma x)_{\mathbb H_\Sigma}$,
$F(\iota u)=f(u)$. Furthermore, using the self-adjointness of
$\widehat\Sigma$, for $x,h\in\mathbb H_\Sigma$, one obtains
\begin{align*}
 &|F(x+h)-F(x)-(\widehat\Sigma x,h)_{\mathbb H_\Sigma}|\\
 &\qquad=\tfrac12|(h,\widehat\Sigma h)_{\mathbb H_\Sigma}|
 \leq\tfrac C2\|h\|_{\mathbb H_\Sigma}^2.
\end{align*}
Hence, $\nabla F(x)=\widehat\Sigma x$.

\section{Proof of \texorpdfstring{\cref{lem: hankelsign}}{Lemma V.2}}
\label{app: hankelsign}

\begin{proof}
\emph{i)} Consider the transfer function
\begin{equation*}
 \mathcal G(s)=G_0+\sum_{\mu=1}^K\frac{G_\mu}{s+\lambda_\mu},
 \quad 0=\lambda_1<\lambda_2<\ldots<\lambda_K,
\end{equation*}
where $G_0,\ldots,G_K\in\mathbb R$. Let $\Gamma_{\mathcal G}$
be the Hankel operator of $\mathcal G$ and let $\ell_\mu$ be
as in \eqref{eq: dom}. Recall that $\mathbb D_{\mathcal G}$
consists of all $u\in\mathbb L_2(\mathbb R_{\geq0})$ for which
$\ell_\mu(u)$ exists whenever $G_\mu\ne0$, $\mu=1,\ldots,K$.
Proceeding as in the derivation of \eqref{eq: rk1} and
\eqref{eq: sgn}, for any $u\in\mathbb D_{\mathcal G}$,
\begin{align*}
 (\Gamma_{\mathcal G}u)(t)&=\sum_{\substack{1\leq\mu\leq K\\G_\mu\ne0}}
                 G_\mu e^{-\lambda_\mu t}\ell_\mu(u),\quad t>0,\\
 \langle u,\Gamma_{\mathcal G}u\rangle
 &=\sum_{\substack{1\leq\mu\leq K\\G_\mu\ne0}}G_\mu\ell_\mu(u)^2.
\end{align*}
Hence, if $G_\mu\geq0$, $\mu=1,\ldots,K$, then
$\langle u,\Gamma_{\mathcal G}u\rangle\geq0$.

Conversely, let $\langle u,\Gamma_{\mathcal G}u\rangle\geq0$
for all $u\in\mathbb D_{\mathcal G}$. Consider the linear map
\begin{equation*}
 u\mapsto\big(\ell_1(u),\ldots,\ell_K(u)\big),\quad
 u\in C_c^\infty((0,\infty)).
\end{equation*}
Suppose its range is a proper subspace of $\mathbb R^K$.
Then, there exists a nonzero $\xi\in\mathbb R^K$ orthogonal
to this subspace. Thus, for every such $u$,
\begin{equation*}
 0=\sum_{\mu=1}^K\xi_\mu\ell_\mu(u)
 =\int_0^\infty\left(\sum_{\mu=1}^K\xi_\mu e^{-\lambda_\mu t}\right)u(t)\,dt.
\end{equation*}
If the sum in the integrand is nonzero at some $t>0$, then, by
continuity, it is strictly positive or strictly negative on an
open interval containing $t$. Choosing a nonnegative, nonzero
smooth function $u$ with compact support in this interval
contradicts the above equality. Hence,
$\sum_{\mu=1}^K\xi_\mu e^{-\lambda_\mu t}=0$ for all $t>0$.
Taking the first $K-1$ derivatives and letting $t\downarrow0$
in the original equality and its derivatives, one obtains
\begin{equation*}
 \sum_{\mu=1}^K\xi_\mu=0,\quad
 \sum_{\mu=1}^K(-\lambda_\mu)^q\xi_\mu=0,\quad 1\leq q<K.
\end{equation*}
Since $\lambda_1,\ldots,\lambda_K$ are distinct, the corresponding
Vandermonde matrix is nonsingular. Thus, $\xi=0$, which is a
contradiction. Hence, the range is $\mathbb R^K$.

Now, for any $\nu\in\{1,\ldots,K\}$, choose
$u\in C_c^\infty((0,\infty))\subset\mathbb D_{\mathcal G}$
such that $\ell_\nu(u)=1$ and $\ell_\mu(u)=0$ for $\mu\ne\nu$.
Substituting in the expression of $\langle u,\Gamma_{\mathcal G}u\rangle$
yields
\begin{equation*}
 0\leq\langle u,\Gamma_{\mathcal G}u\rangle
 =\sum_{\mu=1}^K G_\mu\ell_\mu(u)^2=G_\nu.
\end{equation*}

\emph{ii)} Substituting $s=j\omega$, $\omega\ne0$, in the
expression of $\mathcal G(s)$ and taking the real part yields
\begin{equation}
 \operatorname{Re}\mathcal G(j\omega)
 =G_0+\sum_{\mu=2}^K
       \frac{\lambda_\mu G_\mu}{\lambda_\mu^2+\omega^2}.
 \label{eq: reG}
\end{equation}
Here, $\operatorname{Re}(G_1/(j\omega))=0$. For $G_\mu\geq0$,
$\mu=1,\ldots,K$, each term in the summation is nonnegative.
Hence, $G_0\geq0$ implies $\operatorname{Re}\mathcal G(j\omega)\geq0$. Conversely, if
$\operatorname{Re}\mathcal G(j\omega)\geq0$ for all $\omega\ne0$,
then $G_0=\lim_{|\omega|\to\infty}\operatorname{Re}\mathcal G(j\omega)
\geq0$.
\end{proof}

\subsection{Nonexistence of a nonzero periodic output for the RFC in Remark~IV.1}

Consider the RFC in Remark~IV.1 with $\mathcal G_p(s)=2/(s+1)$
and $\mathcal G_n(s)=-1/(s+2)$. The transfer function of the
interconnection of the two LTI devices is given by
\begin{align*}
 \mathcal G(s)&=\frac{s+3}{(s+1)(s+2)},\\
 \operatorname{Re}\mathcal G(j\omega)
 &=\frac{2}{1+\omega^2}-\frac{2}{4+\omega^2}
 =\frac{6}{(1+\omega^2)(4+\omega^2)}.
\end{align*}
Let $u$ be the relay output and $y$ the output of the LTI device
with transfer function $\mathcal G=\mathcal G_p+\mathcal G_n$.
Suppose $y$ is $T$-periodic, $T>0$. Since $H_{1,p}=H_{1,n}=0$,
only the states corresponding to $\lambda_{2,p}=1$ and
$\lambda_{2,n}=2$ occur in the expression of $y$.
Using \eqref{eq: devstate}, one obtains
\begin{align*}
 \dot x_{2,p}&=-x_{2,p}+u,\qquad \dot x_{2,n}=-2x_{2,n}+u,\\
 y&=2x_{2,p}-x_{2,n}.
\end{align*}
For convenience, define $\Delta z(t)=z(t+T)-z(t)$. Since
$\Delta y=0$, $\Delta x_{2,n}=2\Delta x_{2,p}$. Hence,
\begin{align*}
 2\Delta\dot x_{2,p}&=-2\Delta x_{2,p}+2\Delta u
                  =-4\Delta x_{2,p}+\Delta u,\\
 \Rightarrow\qquad \Delta u&=-2\Delta x_{2,p},\quad
 \Delta\dot x_{2,p}=-3\Delta x_{2,p}.
\end{align*}
If $y$ is nonzero at some instant, then by continuity it is
nonzero on an open interval. Since $\mathsf S$ is single valued
away from zero, $u\in-\mathsf S(y)$ and $y(t+T)=y(t)$ imply
$\Delta u=0$ almost everywhere on this interval. Using
$\Delta x_{2,p}(t)=e^{-3t}\Delta x_{2,p}(0)$,
it follows that $\Delta x_{2,p}=\Delta x_{2,n}=0$ and $\Delta u=0$
almost everywhere on $\mathbb R_{\geq0}$. Thus, any nonzero
periodic output results in a periodic input-output pair.

Consider now a $T$-periodic pair $(u,y)$ satisfying the above
state and output equations and $u\in-\mathsf S(y)$. Since
$\Delta u=0$, one has $\Delta x_{2,p}=\Delta x_{2,n}=0$ also for
$y=0$. Furthermore, $|u(t)|\leq1$ and $y$ is continuous. Hence,
$u$ and $y$ are square integrable over $[0,T)$.
For a $T$-periodic signal $z$ with $z|_{[0,T)}\in\mathbb L_2([0,T);\mathbb R)$,
define its $k$th Fourier coefficient as
\begin{equation}
 c_{z,k}=\frac{1}{T}\int_0^T z(t)e^{-j\omega_k t}\,dt,
 \quad \omega_k=\frac{2\pi k}{T},\quad k\in\mathbb Z.
 \label{eq: periodiccoeff}
\end{equation}
For any $T$-periodic solution of \eqref{eq: devstate}, including
the case $\lambda_\mu=0$, multiplying the state equation
by $e^{-j\omega_k t}$ and integrating by parts, one obtains
\begin{equation*}
 c_{u,k}=\frac1T\left[x_\mu(t)e^{-j\omega_k t}\right]_0^T
                 +(\lambda_\mu+j\omega_k)c_{x_\mu,k}.
\end{equation*}
Using $x_\mu(0)=x_\mu(T)$ and $e^{-j\omega_k T}=1$ yields
\begin{equation}
 (\lambda_\mu+j\omega_k)c_{x_\mu,k}=c_{u,k}.
 \label{eq: periodicmode}
\end{equation}
Substituting $\lambda_{2,p}=1$ and $\lambda_{2,n}=2$ in
\eqref{eq: periodicmode} for $x_{2,p}$ and $x_{2,n}$, respectively, yields
\begin{equation*}
 c_{y,k}=2c_{x_{2,p},k}-c_{x_{2,n},k}
             =\mathcal G(j\omega_k)c_{u,k}.
\end{equation*}
Furthermore, since $u\in-\mathsf S(y)$, $u(t)y(t)=-|y(t)|$
for almost every $t$. Using Parseval's identity,
\begin{align*}
 0&\geq-\frac1T\int_0^T|y(t)|\,dt=\frac1T\int_0^T u(t)y(t)\,dt\\
 &=\sum_{k\in\mathbb Z}\operatorname{Re}\mathcal G(j\omega_k)
                   |c_{u,k}|^2\geq0.
\end{align*}
Since $\operatorname{Re}\mathcal G(j\omega_k)>0$ for all
$k\in\mathbb Z$, $c_{u,k}=c_{y,k}=0$ for all
$k\in\mathbb Z$. By completeness of the Fourier basis, $u=y=0$
almost everywhere. Thus, $(0,0)$ is the only periodic pair
$(u,y)$ satisfying the relay relation and the equations of the
LTI device. Hence, the RFC in Remark~IV.1 does not admit a
nonzero periodic output.

\section{Maximal monotonicity of the operators used in \texorpdfstring{\cref{sec: Algo}}{Section V}}
\label{app: maxmon}

\subsection{Monotonicity of \texorpdfstring{$\mathsf G_p$ and $-\mathsf G_n$ on $\mathbb X_s$}{the periodic input-output operators}}

Let $T=t^*=2h^*$ and consider the $T$-periodic extension of
$z\in\mathbb L_2([0,T);\mathbb R)$. Here, the inner product and
the norm on $\mathbb L_2([0,T);\mathbb R)$ are given by
\begin{equation*}
 \langle v,w\rangle=\int_0^T v(t)w(t)\,dt,\quad
 \|v\|_2^2=\langle v,v\rangle.
\end{equation*}
Equality of the signals is understood almost everywhere.
Since $\|z(\cdot+h^*)\|_2=\|z\|_2$, the linear map
$z\mapsto z(\cdot+h^*)+z$ is bounded. By \eqref{eq: symsub},
its kernel is $\mathbb X_s$. Thus, $\mathbb X_s$ is a closed
subspace of $\mathbb L_2([0,T);\mathbb R)$ and hence, is a real
Hilbert space. Now, using \eqref{eq: periodiccoeff},
\begin{align*}
 c_{z(\cdot+h^*),k}
 &=\frac{e^{j\omega_k h^*}}{T}
       \int_{h^*}^{T+h^*}z(t)e^{-j\omega_k t}\,dt\\
 &=(-1)^kc_{z,k}.
\end{align*}
Hence, by the completeness of the Fourier basis,
\begin{align*}
 z\in\mathbb X_s
 &\ \Longleftrightarrow\ (1+(-1)^k)c_{z,k}=0,\quad k\in\mathbb Z\\
 &\ \Longleftrightarrow\ c_{z,2k}=0,\quad k\in\mathbb Z.
\end{align*}
In particular, $c_{z,0}=0$ for $z\in\mathbb X_s$.

For $a\in\{p,n\}$, recall that $\mathsf G_a=\mathsf R_a^{-1}$
in 1) of \cref{prop: split} and $\mathsf G_a=\bar{\bar{\mathsf R}}_a$
in 2). For $u\in\mathbb X_s$, the state of the device in
\eqref{eq: devstate} is given by \eqref{eq: periodicstate} for
$\lambda_{\mu,a}>0$ and by \eqref{eq: intnormalization} for
$\lambda_{1,a}=0$. These states depend linearly on $u$ and are
uniquely determined by $x_\mu(t+h^*)=-x_\mu(t)$. Substituting
in the output equation, one obtains
\begin{equation*}
 (\mathsf G_a u)(t+h^*)=-(\mathsf G_a u)(t),\quad a\in\{p,n\}.
\end{equation*}
Hence, $\mathsf G_a$ maps $\mathbb X_s$ into $\mathbb X_s$
and all the even Fourier coefficients of $\mathsf G_a u$ vanish.

Let $(\mathsf G_\star,\mathcal G_\star)$ denote either
$(\mathsf G_p,\mathcal G_p)$ or $(-\mathsf G_n,-\mathcal G_n)$.
Using \eqref{eq: periodicmode}, for any odd integer $k$,
\begin{align*}
 c_{\mathsf G_\star u,k}
 &=\mathcal G_\star(j\omega_k)c_{u,k},\\
 \mathcal G_\star(j\omega_k)
 &=H_0+\frac{H_1}{j\omega_k}+
       \sum_{\mu=2}^K\frac{H_\mu}{\lambda_\mu+j\omega_k}.
\end{align*}
Here, $K=N$ for $\mathsf G_p$ and $K=M$ for $-\mathsf G_n$.
The corresponding subscripts $p$ and $n$ are omitted.
Since $|\omega_k|\geq2\pi/T$, it follows that
\begin{equation*}
 |\mathcal G_\star(j\omega_k)|\leq H_0+\frac{H_1T}{2\pi}
            +\sum_{\mu=2}^K\frac{H_\mu}{\lambda_\mu}.
\end{equation*}
Thus, $\mathcal G_\star(j\omega_k)$ is bounded over the odd
integers $k$. Furthermore, by \eqref{eq: reG},
$\operatorname{Re}\mathcal G_\star(j\omega_k)\geq0$. Using
Parseval's identity, one obtains
\begin{align*}
 \|\mathsf G_\star u\|_2^2
 &=T\sum_{k\ \mathrm{odd}}|\mathcal G_\star(j\omega_k)|^2|c_{u,k}|^2\\
 &\leq\sup_{k\ \mathrm{odd}}|\mathcal G_\star(j\omega_k)|^2\|u\|_2^2,\\
 \langle u,\mathsf G_\star u\rangle
 &=T\sum_{k\ \mathrm{odd}}\operatorname{Re}\mathcal G_\star(j\omega_k)
                  |c_{u,k}|^2\geq0.
\end{align*}
In the last equality, the real part is taken on both sides
since $u$ and $\mathsf G_\star u$ are real valued.
Since $\mathsf G_\star$ is linear, substituting $u-v$ for $u$
in the above inequality yields
\begin{equation*}
 \langle u-v,\mathsf G_\star u-\mathsf G_\star v\rangle\geq0,
 \quad u,v\in\mathbb X_s.
\end{equation*}
Hence, $\mathsf G_p$ and $-\mathsf G_n$ are bounded and
monotone on $\mathbb X_s$.

Note that for $u_k(t)=\cos(\omega_k t)$, $k$ odd,
\begin{equation*}
 \frac{\langle u_k,\mathsf G_pu_k\rangle}{\|u_k\|_2^2}
 =\operatorname{Re}\mathcal G_p(j\omega_k)
 \longrightarrow H_{0,p}\quad\text{as }k\to\infty.
\end{equation*}
Thus, for $H_{0,p}=0$, there exists no $\epsilon>0$ such that
$\langle u,\mathsf G_pu\rangle\geq\epsilon\|u\|_2^2$ for all
$u\in\mathbb X_s$. Hence, $\mathsf G_p$ is not strongly monotone.

\subsection{Determination of the resolvents in \texorpdfstring{\eqref{eq: dr}}{(24)}}

Let $\mathsf T$ be a monotone relation on $\mathbb X_s$. Recall
that for $\gamma>0$, the resolvent of $\mathsf T$ is given by
\begin{equation*}
 \mathrm{res}_{\gamma}(\mathsf T)=(\mathsf I+\gamma\mathsf T)^{-1}.
\end{equation*}
To establish maximal monotonicity of $\mathsf T$, it suffices to
show that the range of $\mathsf I+\gamma\mathsf T$ is $\mathbb X_s$.
Indeed, let $(u,y)\in\mathbb X_s\times\mathbb X_s$ satisfy
\begin{equation*}
 \langle u-v,y-z\rangle\geq0,\quad
      \forall\, v\in\mathbb X_s,\quad\forall\,z\in\mathsf T(v).
\end{equation*}
If the range is $\mathbb X_s$, then there exist $v$ and
$z\in\mathsf T(v)$ such that $u+\gamma y=v+\gamma z$. Hence,
\begin{equation*}
 0\leq\langle u-v,y-z\rangle=-\frac1\gamma\|u-v\|_2^2.
\end{equation*}
Thus, $u=v$ and $y=z\in\mathsf T(u)$. Hence, the graph of
$\mathsf T$ has no proper monotone extension. Applying the same
argument to two representations $w=u+\gamma y=v+\gamma z$,
with $y\in\mathsf T(u)$ and $z\in\mathsf T(v)$, yields $u=v$.
Hence, $\mathrm{res}_{\gamma}(\mathsf T)$ is single valued.

Consider now $w=u+\gamma\mathsf G_\star u$ for a given
$w\in\mathbb X_s$. Taking the Fourier coefficients on both sides
and solving for $c_{u,k}$, one obtains
\begin{equation*}
 c_{u,k}=
 \begin{cases}
  \dfrac{c_{w,k}}{1+\gamma\mathcal G_\star(j\omega_k)},& k\text{ odd},\\
  0,& k\text{ even}.
 \end{cases}
\end{equation*}
For odd $k$, $\operatorname{Re}\mathcal G_\star(j\omega_k)\geq0$.
Hence, $|1+\gamma\mathcal G_\star(j\omega_k)|\geq1$. Thus,
$\sum_k|c_{u,k}|^2\leq\sum_k|c_{w,k}|^2$ and
$c_{u,-k}=\overline{c_{u,k}}$. The resulting
$u\in\mathbb X_s$ satisfies $w=(\mathsf I+\gamma\mathsf G_\star)u$.
This proves maximal monotonicity of $\mathsf G_p$ and $-\mathsf G_n$.

For a given $u_r\in\mathbb X_s$, consider
$\mathsf F_1(u;u_r)=\mathsf G_pu+\mathsf G_nu_r$. Clearly,
$\mathsf F_1(u;u_r)-\mathsf F_1(v;u_r)=\mathsf G_p(u-v)$.
Furthermore,
\begin{align*}
 w&=u+\gamma\mathsf F_1(u;u_r)\\
  &=u+\gamma\mathsf G_pu+\gamma\mathsf G_nu_r.
\end{align*}
Therefore, $\mathsf F_1(\cdot\,;u_r)$ is maximal monotone and
\begin{equation}
 \mathrm{res}_{\gamma}(\mathsf F_1)(w)=(\mathsf I+\gamma\mathsf G_p)^{-1}
                  (w-\gamma\mathsf G_nu_r).
 \label{eq: affine-res}
\end{equation}

Now, let $y=(\mathsf G_p+\mathsf G_n)u$. Since the characteristic
$\mathsf S$ of the relay switch $\mathscr S$ in \cref{def:relay} is odd,
\begin{equation*}
 u\in-\mathsf S(y)\ \Longleftrightarrow\
 -y\in\mathsf S^{-1}(u)\ \Longleftrightarrow\
 0\in y+\mathsf S^{-1}(u).
\end{equation*}
Thus, one obtains \eqref{inclusion}. Let $\mathsf F_2=\mathsf S^{-1}$
on $\mathbb X_s$. For $v,q\in\mathbb X_s$, $q\in\mathsf F_2(v)$
if and only if $q(t)\in\mathsf S^{-1}(v(t))$ for almost every
$t\in[0,T)$. Since $0\in\mathsf S^{-1}(v)$ for $|v|\leq1$ and
$\mathsf S^{-1}(v)=\varnothing$ for $|v|>1$,
\begin{equation*}
 \operatorname{dom}\mathsf F_2
 =\{v\in\mathbb X_s\mid |v(t)|\leq1\text{ a.e.}\}.
\end{equation*}
For scalar $v$ and $q$, the inverse relation in (22) satisfies
\begin{equation*}
 q\in\mathsf S^{-1}(v)\ \Longleftrightarrow\
 \begin{cases}
 v\in[-1,1],\\
 q(a-v)\leq0,\quad\forall a\in[-1,1].
 \end{cases}
\end{equation*}
Let $q_i\in\mathsf S^{-1}(v_i)$, $i=1,2$. Choosing $a=v_2$
for $i=1$ and $a=v_1$ for $i=2$ and adding the resulting
inequalities yields $(q_1-q_2)(v_1-v_2)\geq0$. Integrating
this inequality for $q_i(t)\in\mathsf S^{-1}(v_i(t))$ over
$[0,T]$ yields the monotonicity of $\mathsf F_2$ on $\mathbb X_s$.

For a given $w\in\mathbb X_s$, to determine $v$ satisfying
$w\in v+\gamma\mathsf F_2(v)$,
let $q=(w-v)/\gamma$. Substituting for $q$ in the above
characterization of $\mathsf S^{-1}$, one obtains
\begin{equation*}
 v(t)=
 \begin{cases}
 -1,&w(t)<-1,\\
 w(t),&-1\leq w(t)\leq1,\\
 1,&w(t)>1.
 \end{cases}
\end{equation*}
Since the pointwise projection $P_{[-1,1]}$ is odd,
$v(t+h^*)=-v(t)$ and hence, $v,q\in\mathbb X_s$. Thus,
$\mathsf F_2$ is maximal monotone and
$\mathrm{res}_{\gamma}(\mathsf F_2)(w)=P_{[-1,1]}w$ for every $\gamma>0$.

\subsection{Weak convergence of the Douglas--Rachford iteration}

For a fixed outer iterate $u_r$ of \cref{alg: algo2}, consider
the inclusion $0\in\mathsf Q(u;u_r)$ in (23). For convenience,
denote $\mathsf F_1(u;u_r)$ by $\mathsf F_1u$. In \eqref{eq: dr},
$m$ denotes the index of the inner iteration. Let $u_*$ be a
solution of $0\in\mathsf F_1u_*+\mathsf F_2(u_*)$ and define
$p=u_*-\gamma\mathsf F_1u_*$. Then,
\begin{align*}
 p-u_*&\in\gamma\mathsf F_2(u_*),\\
 (2u_*-p)-u_*&=\gamma\mathsf F_1u_*.
\end{align*}
In other words,
\begin{equation*}
 u_*=\mathrm{res}_{\gamma}(\mathsf F_2)(p)
    =\mathrm{res}_{\gamma}(\mathsf F_1)(2u_*-p).
\end{equation*}
Hence, $p$ is a fixed point of the iteration in \eqref{eq: dr}.
Conversely, using \eqref{eq: dr},
\begin{align*}
 z_m-u_m&\in\gamma\mathsf F_2(u_m),\\
 2u_m-z_m-w_m&=\gamma\mathsf F_1w_m,\\
 z_{m+1}&=z_m+w_m-u_m.
\end{align*}
At a fixed point, $w_m=u_m$. Adding the first two relations
yields $0\in\mathsf F_1u_m+\mathsf F_2(u_m)$.

Now, let $d_m=u_m-w_m$. Using the monotonicity of $\mathsf F_2$
and $\mathsf F_1$, respectively, one obtains
\begin{align*}
 0&\leq\langle u_m-u_*,z_m-p-(u_m-u_*)\rangle,\\
 0&\leq\langle w_m-u_*,2(u_m-u_*)-(z_m-p)-(w_m-u_*)\rangle.
\end{align*}
Adding the above inequalities and rearranging the terms yields
$\langle z_m-p,d_m\rangle\geq\|d_m\|_2^2$. Hence,
\begin{equation}
 \begin{aligned}
 \|z_{m+1}-p\|_2^2
 &=\|z_m-p\|_2^2+\|d_m\|_2^2\\
 &\quad-2\langle z_m-p,d_m\rangle\\
 &\leq\|z_m-p\|_2^2-\|d_m\|_2^2.
 \end{aligned}
 \label{eq: drdistance}
\end{equation}
Summing both sides of \eqref{eq: drdistance} from $m=1$ to $l$,
\begin{equation*}
 \|z_{l+1}-p\|_2^2+\sum_{m=1}^l\|d_m\|_2^2\leq\|z_1-p\|_2^2.
\end{equation*}
Thus, $(z_m)$ is bounded and $\lim_{m\to\infty}\|d_m\|_2=0$.
Furthermore, since $u_m=P_{[-1,1]}z_m$, $\|u_m\|_2\leq\sqrt T$.

Consider any subsequence of $(z_m,u_m)$. The space
$\mathbb X_s\times\mathbb X_s$, with the sum of the two inner
products over $[0,T)$, is a separable Hilbert space. Let
$\{\psi_j\}_{j\geq1}$ be an orthonormal basis of this space.
By boundedness, successively extracting subsequences for
$j=1,2,\ldots$ and taking the diagonal subsequence, one obtains
\begin{equation*}
 \lim_{l\to\infty}\langle (z_{m_l},u_{m_l}),\psi_j\rangle=\beta_j,
 \quad j\geq1.
\end{equation*}
For any $J\geq1$, using Bessel's inequality,
\begin{equation*}
 \sum_{j=1}^J|\beta_j|^2
 \leq\sup_m\big(\|z_m\|_2^2+\|u_m\|_2^2\big)<\infty.
\end{equation*}
Thus, $(z,u)=\sum_{j\geq1}\beta_j\psi_j$ belongs to
$\mathbb X_s\times\mathbb X_s$. Approximating any element of
this space by its first $J$ terms and using the above uniform
bound yields $(z_{m_l},u_{m_l})\rightharpoonup(z,u)$.
For convenience, the index $m$ is retained for this subsequence. Define
$b_m=(z_m-u_m)/\gamma$. Then, $b_m\in\mathsf F_2(u_m)$ and
\begin{align*}
 \gamma\mathsf F_1w_m&=d_m-\gamma b_m,\\
 b_m+\mathsf F_1u_m
 &=\gamma^{-1}d_m+\mathsf G_p(u_m-w_m)\\
 &=(\gamma^{-1}\mathsf I+\mathsf G_p)d_m\longrightarrow0.
\end{align*}
Here, convergence to zero is in the norm of $\mathbb X_s$.
Furthermore, since $\mathsf G_p$ is bounded and linear,
$\mathsf F_1u_m\rightharpoonup\mathsf F_1u$. Hence,
$b_m\rightharpoonup b=(z-u)/\gamma=-\mathsf F_1u$.
To show that $b\in\mathsf F_2(u)$, observe that
\begin{align*}
 \langle u_m-u,b_m-b\rangle
 &=\langle u_m-u,b_m+\mathsf F_1u_m\rangle\\
 &\quad-\langle u_m-u,\mathsf G_p(u_m-u)\rangle\\
 &\leq\|u_m-u\|_2\|b_m+\mathsf F_1u_m\|_2.
\end{align*}
In the last inequality, the monotonicity of $\mathsf G_p$ and
Cauchy--Schwarz inequality are used. The right hand side tends to
zero. Now, for any $q\in\mathsf F_2(v)$,
\begin{align*}
 0&\leq\langle u_m-v,b_m-q\rangle\\
 &=\langle u_m-u,b_m-b\rangle+\langle u_m-u,b-q\rangle\\
 &\quad+\langle u-v,b_m-b\rangle+\langle u-v,b-q\rangle.
\end{align*}
Taking the limit superior as $m\to\infty$ and using weak
convergence of $u_m$ and $b_m$, one obtains
$\langle u-v,b-q\rangle\geq0$. By maximal monotonicity of
$\mathsf F_2$, $b\in\mathsf F_2(u)$. Hence, $0\in\mathsf Q(u;u_r)$,
$z=u-\gamma\mathsf F_1u$ is a fixed point of the iteration in
\eqref{eq: dr} and $u=\mathrm{res}_{\gamma}(\mathsf F_2)(z)$.

Finally, let $p$ and $p'$ be two weak limit points of $(z_m)$.
Since $(u_m)$ is bounded, the above derivation applies to a
further subsequence in each case. Thus, both $p$ and $p'$ are
fixed points. From \eqref{eq: drdistance}, $\|z_m-p\|_2^2$ and
$\|z_m-p'\|_2^2$ are nonincreasing and bounded from below. Hence,
\begin{align*}
 &\|z_m-p\|_2^2-\|z_m-p'\|_2^2\\
 &\qquad=2\langle z_m,p'-p\rangle+\|p\|_2^2-\|p'\|_2^2
\end{align*}
has a limit. Evaluating this limit along the two subsequences
yields $\langle p,p'-p\rangle=\langle p',p'-p\rangle$, i.e.,
$\|p-p'\|_2^2=0$. Since every subsequence has a further subsequence
with the same weak limit, $z_m\rightharpoonup p$ and
$u_m\rightharpoonup\mathrm{res}_{\gamma}(\mathsf F_2)(p)$.

\subsection{Stopping criterion of \texorpdfstring{\cref{alg: algo2}}{Algorithm 1}}

For a fixed $u_r$, the inner iterates $u_m$ converge weakly
to a solution of (23), provided such a solution exists.
The stopping criterion in \cref{alg: algo2} involves two successive
outer iterates. Let $u_r[n]$ be the $n$th entry of the computed
outer iterate on the grid $t_n=nt^*/N_{\mathrm{DR}}$, $n=0,\ldots,N_{\mathrm{DR}}-1$,
where $N_{\mathrm{DR}}$ is even. For $\max_n|u_r[n]|>0$, the
outer iteration is terminated if
\begin{equation*}
 \frac{\max_n|u_{r+1}[n]-u_r[n]|}{\max_n|u_r[n]|}
 <\varepsilon_{\mathrm{tol}}.
\end{equation*}
If $\max_n|u_r[n]|=0$, the numerator alone is compared with
$\varepsilon_{\mathrm{tol}}$. Let $z_m^{(r)}$
denote $z_m$ in \eqref{eq: dr} at the $r$th outer iteration.
Observe from \eqref{eq: affine-res} and \eqref{eq: dr} that
$u_1=z_1^{(1)}=0$ yields the zero solution of \eqref{inclusion}.

In \cref{ex: base}, $N_{\mathrm{DR}}=2^{14}$, $\gamma=26.67$ and
$\varepsilon_{\mathrm{tol}}=5\cdot10^{-3}$. To determine
$u_1=z_1^{(1)}$, the discrete Fourier transform of the samples
of $\sin(2\pi t/t^*)$ is computed. The coefficients with even
indices are set to zero and the inverse discrete Fourier
transform is taken. For odd $k$, the multipliers corresponding
to $\mathsf G_n$ and $(\mathsf I+\gamma\mathsf G_p)^{-1}$ are
$\mathcal G_n(j\omega_k)$ and $(1+\gamma\mathcal G_p(j\omega_k))^{-1}$,
respectively. After $400$ iterations of \eqref{eq: dr}, one obtains
\begin{equation*}
 u_{r+1}=P_{[-1,1]}z_{401}^{(r)},\qquad
 z_1^{(r+1)}=z_{401}^{(r)}.
\end{equation*}
Thus, (23) is solved approximately at each outer iteration.
For the RFC in \cref{ex: base}, $u_{15}[n]=u_{14}[n]$ for all
$n$ in floating point arithmetic. The relative change at $r=14$
is therefore zero. In \cref{fig: dr}, this value is indicated by
a triangle at $8\cdot10^{-4}$ on the logarithmic scale.

\subsection{Maximal monotonicity of \texorpdfstring{$\sigma\Sigma$ and $\sigma\widehat\Sigma$}{the signed Hankel operators}}

Consider now the inner product on $\mathbb L_2(\mathbb R_{\geq0})$.
For $H_1=0$, it follows from \eqref{eq: sgn} and \eqref{eq: bnd}
that $\sigma\Sigma$ is bounded and monotone on
$\mathbb L_2=\mathbb L_2(\mathbb R_{\geq0})$.
Let $(u,y)\in\mathbb L_2\times\mathbb L_2$ satisfy
$\langle u-v,y-\sigma\Sigma v\rangle\geq0$ for all $v\in\mathbb L_2$.
Substituting $v=u+\varepsilon w$ and $v=u-\varepsilon w$,
$w\in\mathbb L_2$, $\varepsilon>0$, one obtains
\begin{equation*}
 |\langle w,y-\sigma\Sigma u\rangle|
 \leq\varepsilon\langle w,\sigma\Sigma w\rangle.
\end{equation*}
Letting $\varepsilon\to0$, $\langle w,y-\sigma\Sigma u\rangle=0$
for all $w\in\mathbb L_2$. Hence, $y=\sigma\Sigma u$, which
proves maximal monotonicity of $\sigma\Sigma$ on $\mathbb L_2$.
For $H_1>0$ and $x=(v,a)\in\mathbb H_\Sigma$, using
\eqref{eq: hilberthankel}, one obtains
\begin{equation*}
 (x,\sigma\widehat\Sigma x)_{\mathbb H_\Sigma}
 =H_1a^2+\sum_{\mu=2}^K H_\mu\ell_\mu(v)^2\geq0.
\end{equation*}
Applying the same argument with the inner product of
$\mathbb H_\Sigma$ yields maximal monotonicity of
$\sigma\widehat\Sigma$ on $\mathbb H_\Sigma$.

\section{Switching condition, time scaling, and waveform synthesis}
\label{app: switch}

\subsection{Determination of the half period of a symmetric periodic output}

Consider an RFC as in \cref{prop: split}. Let $y$ be a symmetric
periodic output with half period $h^*>0$ as defined in
\cref{sec: background}. Choose the origin of time at a zero of
$y$. Since $y(t+h^*)=-y(t)$ and $y$ vanishes exactly once in
$[0,h^*)$, its next zero occurs at $t=h^*$. By continuity,
$y$ is either positive or negative throughout $(0,h^*)$.
Hence, for the relay output $u\in-\mathsf S(y)$, one has
\begin{equation*}
 u(t)=u_0,\quad 0<t<h^*,\qquad u(t+h^*)=-u(t)\quad\text{a.e.},
\end{equation*}
where $u_0\in\{-1,1\}$. Since $u$ is bounded, the states in
\eqref{eq: devstate} are continuous at $h^*$. Taking the right
and left limits of the output equation at $h^*$ yields
\begin{align*}
 0&=y(h^*+0)-y(h^*-0)\\
  &=(H_{0,p}-H_{0,n})(-u_0-u_0)\\
  &=-2u_0(H_{0,p}-H_{0,n}),
\end{align*}
which implies that $H_{0,p}=H_{0,n}$.

For any $h>0$, consider the $2h$-periodic input $u_h$ given by
$u_h(0)=0$, $u_h(t)=u_0$ for $0<t<h$ and $u_h(t+h)=-u_h(t)$.
Let $x_\lambda^h$ be the solution of $\dot x=-\lambda x+u_h$
satisfying $x_\lambda^h(t+h)=-x_\lambda^h(t)$. For $\lambda>0$, integrating
the state equation from $0$ to $t$, $0\leq t\leq h$, and
subsequently setting $t=h$, one obtains
\begin{equation}
 \begin{aligned}
 x_\lambda^h(t)&=e^{-\lambda t}x_\lambda^h(0)
                  +\frac{u_0}{\lambda}(1-e^{-\lambda t}),\\
 -x_\lambda^h(0)&=e^{-\lambda h}x_\lambda^h(0)
                  +\frac{u_0}{\lambda}(1-e^{-\lambda h}),\\
 \Rightarrow\quad x_\lambda^h(0)
 &=-\frac{u_0}{\lambda}\frac{1-e^{-\lambda h}}{1+e^{-\lambda h}}\\
 &=-\frac{u_0}{\lambda}\tanh\left(\frac{\lambda h}{2}\right).
 \end{aligned}
 \label{eq: arcstate}
\end{equation}
For $\lambda=0$, substituting $u_h(t)=u_0$, $0<t<h$, in
\eqref{eq: intnormalization} yields
\begin{equation}
 x_0^h(t)=u_0t-\frac{u_0h}{2},\qquad 0\leq t\leq h.
 \label{eq: arcstate0}
\end{equation}
Observe that $\lim_{\lambda\downarrow0}x_\lambda^h(0)=-u_0h/2
=x_0^h(0)$. The solution for $h\leq t\leq2h$ is obtained using
$x_\lambda^h(t)=-x_\lambda^h(t-h)$.

For this choice of the initial conditions, using $H_{0,p}=H_{0,n}$,
the response of the LTI device with transfer function
$\mathcal G_p+\mathcal G_n$ to $u_h$ is given by
\begin{equation}
 y_h(t)=\sum_{\mu=1}^N H_{\mu,p}x_{\lambda_{\mu,p}}^h(t)
       -\sum_{\mu=1}^M H_{\mu,n}x_{\lambda_{\mu,n}}^h(t).
 \label{eq: branchstate}
\end{equation}
For $h=h^*$, $u_{h^*}=u$ almost everywhere. Hence, the
difference between the two solutions
of each state equation is of the form $ce^{-\lambda t}$, where
$c$ is the difference in the initial conditions. Since
$\lambda\geq0$, $\lim_{t\to\infty}(y(t)-y_{h^*}(t))$ exists.
By periodicity, $y(t)-y_{h^*}(t)$ is constant. Furthermore,
\begin{equation*}
 y(t+h^*)-y_{h^*}(t+h^*)=-\big(y(t)-y_{h^*}(t)\big).
\end{equation*}
Therefore, $y(t)=y_{h^*}(t)$ for all $t$.

Evaluating \eqref{eq: branchstate} at $t=0$ for $h=h^*$, using
\eqref{eq: arcstate} and \eqref{eq: arcstate0} and dividing
by $-u_0$, one obtains
\begin{align*}
 &\frac{H_{1,p}h^*}{2}+\sum_{\mu=2}^{N}\frac{H_{\mu,p}}{\lambda_{\mu,p}}
    \tanh\left(\frac{\lambda_{\mu,p}h^*}{2}\right)\\
 &\quad=\frac{H_{1,n}h^*}{2}+\sum_{\mu=2}^{M}
   \frac{H_{\mu,n}}{\lambda_{\mu,n}}
   \tanh\left(\frac{\lambda_{\mu,n}h^*}{2}\right),
\end{align*}
which is precisely \eqref{eq: anti-sol}. Moreover, since
$u\in-\mathsf S(y)$,
\begin{equation*}
 u_0y_{h^*}(t)<0,\quad 0<t<h^*.
\end{equation*}

Conversely, let $H_{0,p}=H_{0,n}$ and let $h^*>0$ be a solution
of \eqref{eq: anti-sol} satisfying the above inequality. Then,
$y_{h^*}(0)=y_{h^*}(h^*)=0$ and $u_{h^*}\in-\mathsf S(y_{h^*})$
on $(0,h^*)$. Since both $u_{h^*}$ and $y_{h^*}$ change sign
after $h^*$, the same relation holds on $(h^*,2h^*)$.
At the switching instants, $u_{h^*}=0\in-\mathsf S(0)$. Thus,
$y_{h^*}$ is a symmetric periodic output of the RFC with half
period $h^*$.

Consider now the RFC in \cref{ex: base}. Substituting
$H_{1,p}=H_{1,n}=0$, $(H_{2,p},\lambda_{2,p})=(2,1)$ and
$(H_{2,n},\lambda_{2,n})=(3,2)$ from (25) in \eqref{eq: anti-sol} yields
\begin{equation*}
 2\tanh(h^*/2)=\tfrac32\tanh h^*
 =\frac{3\tanh(h^*/2)}{1+\tanh^2(h^*/2)}.
\end{equation*}
Since $h^*>0$, dividing by $\tanh(h^*/2)$ yields
$\tanh(h^*/2)=1/\sqrt2$. Hence,
\begin{equation*}
 t^*=2h^*=4\log(1+\sqrt2)\approx3.5255\,\mathrm s.
\end{equation*}
To verify the sign of $y_{h^*}$ on $(0,h^*)$, let $u_0=1$.
Using \eqref{eq: arcstate} and \eqref{eq: branchstate}, one obtains
\begin{align*}
 y_{h^*}(t)&=2\big(1-(1+1/\sqrt2)e^{-t}\big)\\
 &\quad-\tfrac32\big(1-(1+2\sqrt2/3)e^{-2t}\big)\\
 &=\tfrac12\big((e^{h^*/2-t}-\sqrt2)^2-1\big).
\end{align*}
Here, $\tanh h^*=2\sqrt2/3$ and $e^{h^*/2}=1+\sqrt2$ are used.
For $0<t<h^*$, $\sqrt2-1<e^{h^*/2-t}<\sqrt2+1$ and hence,
$y_{h^*}(t)<0$. The minimum value of $y_{h^*}(t)$ is $-1/2$
and is attained at $t=h^*/2-\log\sqrt2$. Since
$y_{h^*}(t+h^*)=-y_{h^*}(t)$, the amplitude of the closed-form
solution in \cref{fig: dr} is $1/2$.

\subsection{Determination of the parameters of an RFC with a desired period}

Let $t^*$ be the period of the symmetric periodic output $y$
of the baseline RFC. For a desired period $t_d>0$, define
$\alpha=t^*/t_d$ and $u_{\mathrm{new}}(t)=u(\alpha t)$.
For $(a,K)\in\{(p,N),(n,M)\}$ and $\mu=1,\ldots,K$, denote
the state in \eqref{eq: devstate} by $x_{\mu,a}$. Let
\begin{equation*}
 x_{\mu,a_{\mathrm{new}}}(t)=\frac{1}{\alpha}x_{\mu,a}(\alpha t).
\end{equation*}
Taking the time derivative and using \eqref{eq: devstate},
\begin{align*}
 \dot x_{\mu,a_{\mathrm{new}}}(t)
 &=-\lambda_{\mu,a}x_{\mu,a}(\alpha t)+u(\alpha t)\\
 &=-\alpha\lambda_{\mu,a}x_{\mu,a_{\mathrm{new}}}(t)+u_{\mathrm{new}}(t).
\end{align*}
Furthermore, $H_{\mu,a}x_{\mu,a}(\alpha t)=
\alpha H_{\mu,a}x_{\mu,a_{\mathrm{new}}}(t)$. Hence, choosing
$\lambda_{\mu,a_{\mathrm{new}}}=\alpha\lambda_{\mu,a}$ and
$H_{\mu,a_{\mathrm{new}}}=\alpha H_{\mu,a}$ as in \eqref{formulae},
with $H_{0,a_{\mathrm{new}}}=H_{0,a}$, one obtains
\begin{align*}
 y_{\mathrm{new}}(t)&=y(\alpha t),\\
 u_{\mathrm{new}}(t)&\in-\mathsf S(y_{\mathrm{new}}(t)),\\
 y_{\mathrm{new}}(t+t_d)&=y(\alpha t+t^*)=y_{\mathrm{new}}(t).
\end{align*}
With $y(0)=0$, the only zeros of $y$ in $[0,t^*)$ are $0$ and $h^*$. Hence,
a positive period smaller than $t^*$ would have to be $h^*$. This is
excluded by $y(t+h^*)=-y(t)$ for $0<t<h^*$. Hence, $t^*$ is
the fundamental period of $y$. Any period $T$ of $y_{\mathrm{new}}$
gives a period $\alpha T$ of $y$. Thus, $t_d$ is the fundamental
period of $y_{\mathrm{new}}$. Furthermore,
\begin{equation*}
 \max_{0\leq t\leq t_d}|y_{\mathrm{new}}(t)|
 =\max_{0\leq t\leq t^*}|y(t)|.
\end{equation*}
Substituting \eqref{formulae} in the expressions of the
inductances and capacitances in \cref{circuits}, for $H_{\mu,a}>0$
and $\mu\geq1$, one obtains
\begin{equation*}
 L_{\mu,a_{\mathrm{new}}}=\frac{L_{\mu,a}}{\alpha},\qquad
 \bar{\bar C}_{\mu,a_{\mathrm{new}}}=\frac{\bar{\bar C}_{\mu,a}}{\alpha}.
\end{equation*}
For $\mu\geq2$, the products $\lambda_{\mu,a}L_{\mu,a}$ and
$\lambda_{\mu,a}\bar{\bar C}_{\mu,a}$ remain unchanged. Hence,
$R_{\mu,a}$ and $\bar{\bar R}_{\mu,a}$ remain unchanged.
The same holds for the resistors corresponding to $H_{0,a}>0$.

\subsection{Determination of the gains and delays of the RFCs}

Consider the real valued reference signal $y_{\mathrm{ref}}$ of
zero mean and period $T=t_{\mathrm{ref}}=2h_{\mathrm{ref}}$ in
\cref{alg: signalapprox}. Let $y_{\mathrm{ref}}$ be square
integrable over $[0,T)$. The baseline RFC is chosen such that
its symmetric periodic output $y_R$ has period $t^*=T$ and
$y_R(0)=0$. Denote the $\nu$th Fourier coefficients of
$y_{\mathrm{ref}}$ and $y_R$ by $c_{\mathrm{ref},\nu}$ and
$c_{R,\nu}$, respectively. Using (28) with
$\omega_1=2\pi/T=\pi/h_{\mathrm{ref}}$, one obtains
\begin{align*}
 Tc_{R,\nu}
 &=\int_0^{T/2} y_R(t)e^{-j\nu\omega_1t}\,dt\\
 &\quad+\int_0^{T/2}y_R(t+T/2)e^{-j\nu\omega_1(t+T/2)}\,dt.
\end{align*}
Since $y_R(t+T/2)=-y_R(t)$ and $e^{-j\nu\omega_1T/2}=(-1)^\nu$,
\begin{equation}
 c_{R,\nu}=\frac{1-(-1)^\nu}{T}
     \int_0^{T/2}y_R(t)e^{-j\nu\omega_1t}\,dt.
 \label{eq: baselinecoeff}
\end{equation}
Hence, $c_{R,\nu}=0$ for all even values of $\nu$. For $\nu=1$,
taking the imaginary part on both sides of \eqref{eq: baselinecoeff},
\begin{equation*}
 \operatorname{Im}c_{R,1}
 =-\frac{2}{T}\int_0^{T/2}y_R(t)\sin(\omega_1t)\,dt\ne0,
\end{equation*}
since $y_R(t)$ is either strictly positive or strictly negative
on $(0,T/2)$ and $\sin(\omega_1t)>0$ on the same interval.
Hence, $c_{R,1}\ne0$.

For the RFC of order $m$, $t_{R_m}=t_{\mathrm{ref}}/m$.
Let $c_{R_m,\nu}$ denote the $\nu$th Fourier coefficient of
$y_R(mt)$ over $[0,T)$. Since $y_R(mt+T)=y_R(mt)$,
\begin{align*}
 c_{R_m,\nu}
 &=\frac1T\int_{T/m}^{T+T/m}y_R(mt)e^{-j\nu\omega_1t}\,dt\\
 &=e^{-j2\pi\nu/m}c_{R_m,\nu}.
\end{align*}
Thus, $c_{R_m,\nu}=0$ unless $\nu=mn$ for some $n\in\mathbb Z$.
For $\nu=mn$, substituting $s=mt$ and using the periodicity
of the integrand, one obtains
\begin{align*}
 c_{R_m,mn}
 &=\frac1{mT}\int_0^{mT}y_R(s)e^{-jn\omega_1s}\,ds\\
 &=\frac1T\int_0^T y_R(s)e^{-jn\omega_1s}\,ds=c_{R,n}.
\end{align*}
Hence, as in \cref{alg: signalapprox},
\begin{equation}
 c_{R_m,\nu}=
 \begin{cases}
 c_{R,\nu/m},&m\mid\nu,\\
 0,&m\nmid\nu.
 \end{cases}
 \label{eq: branchcoeff}
\end{equation}
Now, substituting $s=t-\tau_m$ and integrating over one period,
\begin{equation*}
 \frac1T\int_0^T y_R(m(t-\tau_m))e^{-j\nu\omega_1t}\,dt
 =c_{R_m,\nu}e^{-j\nu\omega_1\tau_m}.
\end{equation*}
It follows from \eqref{eq: baselinecoeff} and \eqref{eq: branchcoeff}
that the $m$th RFC contributes only at the odd multiples of $m$.

Let $y_{a,0}=0$. After the $m$th iteration of \cref{alg: signalapprox},
the value of $c_{a,\nu}$ is the $\nu$th Fourier coefficient of
$y_{a,m}$, denoted by $\,{}^mc_{a,\nu}$. Since
$y_{a,m}(t)=y_{a,m-1}(t)+A_my_R(m(t-\tau_m))$, it follows that
\begin{equation*}
 {}^mc_{a,m}={}^{m-1}c_{a,m}+A_mc_{R,1}e^{-jm\omega_1\tau_m}.
\end{equation*}
The objective is to determine $A_m$ and $\tau_m$ such that
$\,{}^mc_{a,m}=c_{\mathrm{ref},m}$. To this end, equating
the above expression to $c_{\mathrm{ref},m}$ and using
$c_{R,1}\ne0$, one obtains
\begin{align*}
 A_me^{-jm\omega_1\tau_m}
 &=\frac{c_{\mathrm{ref},m}-{}^{m-1}c_{a,m}}{c_{R,1}}
 \eqqcolon\widehat A_m,\\
 \Rightarrow\qquad A_m&=|\widehat A_m|,\qquad
 \varphi_m=\angle\widehat A_m,\\
 \tau_m&\equiv-\frac{\varphi_m}{m\omega_1}
        =-\frac{\varphi_m h_{\mathrm{ref}}}{m\pi}
          \pmod{T/m}.
\end{align*}
For $\widehat A_m\ne0$, $\varphi_m\in(-\pi,\pi]$ and $\tau_m$
is chosen in $[0,t_{R_m})$. For $\widehat A_m=0$, set
$\varphi_m=\tau_m=0$. Using \eqref{eq: branchcoeff}, one obtains
\begin{equation*}
 {}^mc_{a,\nu}=
 \begin{cases}
 {}^{m-1}c_{a,\nu},&1\leq\nu<m,\\
 c_{\mathrm{ref},m},&\nu=m.
 \end{cases}
\end{equation*}
Thus, by induction, $\,{}^kc_{a,\nu}=c_{\mathrm{ref},\nu}$,
$\nu=1,\ldots,k$. Since $y_{a,k}$ and $y_{\mathrm{ref}}$ are
real valued and have zero mean, the equality holds for all
$|\nu|\leq k$. Thus, for $y_a=y_{a,k}$ and exact delays, using
Parseval's identity in the expression of $E_{\mathrm{RMS}}$ in
\cref{sec: res} yields
\begin{align*}
 E_{\mathrm{RMS}}^2&=\frac1T\int_0^T |y_{\mathrm{ref}}(t)-y_{a,k}(t)|^2\,dt\\
 &=2\sum_{\nu>k}|c_{\mathrm{ref},\nu}-{}^kc_{a,\nu}|^2.
\end{align*}

In \cref{fig: kVDP1-increase}, the delays are applied exactly.
For the results in \cref{tab: rms}, each delay is rounded to
the nearest multiple of $t_s$. To determine the effect of
rounding, consider the Fourier coefficients obtained by
integration as in \eqref{eq: periodiccoeff}. Let
$\,{}^{m-1}c_{a,m}$ be computed using the rounded delays of the
first $m-1$ RFCs. Denote the delay obtained for the $m$th RFC
prior to rounding by $\tau_m^{\mathrm{ex}}$. Then,
\begin{equation*}
 c_{\mathrm{ref},m}-{}^{m-1}c_{a,m}
 =A_mc_{R,1}e^{-jm\omega_1\tau_m^{\mathrm{ex}}}.
\end{equation*}
Since the RFCs of order higher than $m$ do not contribute to
the $m$th harmonic, for $k\geq m$ and the rounded delay
$\tau_m=\tau_m^{\mathrm{ex}}+\Delta\tau_m$, one has
\begin{equation*}
 {}^kc_{a,m}-{}^{m-1}c_{a,m}
 =A_mc_{R,1}e^{-jm\omega_1\tau_m}.
\end{equation*}
Subtracting the second equality from the first and using
$A_m\geq0$, one obtains
\begin{align*}
 |c_{\mathrm{ref},m}-{}^kc_{a,m}|
 &=A_m|c_{R,1}|\,|1-e^{-jm\omega_1\Delta\tau_m}|\\
 &=2A_m|c_{R,1}|\left|\sin\left(\frac{m\omega_1\Delta\tau_m}{2}\right)\right|.
\end{align*}
Furthermore, $|\Delta\tau_m|\leq t_s/2$. Hence, the error in
the delay relative to the period of the $m$th RFC satisfies
$|\Delta\tau_m|/(T/m)\leq mt_s/(2T)$.

\subsection{Computational complexity of \texorpdfstring{\cref{alg: signalapprox}}{Algorithm 2}}

Consider the implementation of \cref{alg: signalapprox} using
samples of $y_{\mathrm{ref}}$ and $y_R$ at $t_n=nT/N_s$,
$n=0,\ldots,N_s-1$. Let the retained positive frequency
indices be $1,\ldots,N_f$, where
$1\leq k\leq N_f\leq\lfloor(N_s-1)/2\rfloor$. The coefficients
at the corresponding negative indices follow by conjugate
symmetry. At iteration $m$, only the coefficients at multiples
of $m$ need to be updated. Thus, for $k$ RFCs, the number of
updates of the positive frequency coefficients is bounded by
\begin{align*}
 \sum_{m=1}^k\left\lfloor\frac{N_f}{m}\right\rfloor
 &\leq N_f\sum_{m=1}^k\frac1m\\
 &\leq N_f\left(1+\int_1^k\frac{1}{x}\,dx\right)\\
 &=N_f(1+\log k).
\end{align*}
The number of operations required to compute $A_m$ and $\tau_m$
is independent of $N_f$. Furthermore, computation of the discrete
Fourier transforms of $y_R$ and $y_{\mathrm{ref}}$ using the fast
Fourier transform requires $O(N_s\log N_s)$ operations. Hence,
the computational complexity of determining the coefficients in
\cref{alg: signalapprox} is $O(N_s\log N_s+N_f\log k)$ for $k\geq2$
and $O(N_s\log N_s+N_f)$ for $k=1$.

Taking the inverse discrete Fourier transform of the retained
coefficients yields the samples of the corresponding truncated
Fourier series. In case the output is computed by adding the
outputs of all the $k$ RFCs at each of the $N_s$ sampling
instants, $\Theta(kN_s)$ additional operations are required,
assuming a constant cost for each evaluation of $y_R$.

\subsection{Initial conditions of the RFCs}

Let $x_R$ denote the vector of the states in \eqref{eq: devstate}
of the two LTI devices on the prescribed periodic solution of
the baseline RFC. Let $t^*=t_{\mathrm{ref}}$ and $y_R(0)=0$.
Using \eqref{formulae} with $\alpha=m$, the state of the
$m$th RFC is given by $x_m(t)=x_R(mt)/m$ and the corresponding
output is $y_R(mt)$. Hence, the contribution of the $m$th RFC
to $y_{a,k}(t)$ is $A_my_R(m(t-\tau_m))$.
Consider a common reset at $t=t_r$ as in
Remark~VI.2. Let $\eta_m(\theta)$, $-\tau_m\leq\theta<0$, denote
the history stored in the delay element at $t_r^+$. To obtain
the prescribed output for $t\geq t_r$, choose
\begin{align*}
 x_m(t_r^+)&=\frac1m x_R(mt_r),\\
 \eta_m(\theta)&=y_R(m(t_r+\theta)),\quad -\tau_m\leq\theta<0.
\end{align*}
Indeed, for $t_r\leq t<t_r+\tau_m$, the output of the delay
element is $\eta_m(t-t_r-\tau_m)=y_R(m(t-\tau_m))$.
For $t\geq t_r+\tau_m$, the same expression follows by
continuing the prescribed periodic solution from $x_m(t_r^+)$.
If the RFC admits more than one solution from this state, the
switching instants and the values of $u$ between successive
switching instants are those of the prescribed solution.

In case the delay is realized by a change in the initial phase
of the RFC, the required state is
\begin{equation*}
 x_m(t_r^+)=\frac1m x_R\big(m(t_r-\tau_m)\big).
\end{equation*}
In this case, the output of the RFC is multiplied by $A_m$
without any further delay.

Note that $y(0)=0$ need not imply $x(0)=0$. Consider the
unscaled RFC of \cref{ex: base} with $t^*=4\log(1+\sqrt2)$.
For the periodic solution
with $u_0=1$, using \eqref{eq: arcstate}, one obtains
\begin{align*}
 x_{2,p}(0)&=-\tanh(h^*/2)=-\frac1{\sqrt2},\\
 x_{2,n}(0)&=-\frac12\tanh h^*=-\frac{\sqrt2}{3},\\
 y(0)&=2x_{2,p}(0)-3x_{2,n}(0)=0.
\end{align*}
Consider now the zero initial condition in Remark~VI.2.
For $x_{2,p}(0)=x_{2,n}(0)=0$, choosing $u(t)=1$ up to the first
positive zero of $y$ and solving the state equations yields
\begin{align*}
 y(t)&=2(1-e^{-t})-\tfrac32(1-e^{-2t})\\
     &=\tfrac12(1-e^{-t})(1-3e^{-t}).
\end{align*}
Hence, $y(t)<0$ for $0<t<\log 3$ and $y(\log 3)=0$.
Thus, $u(t)=1$ satisfies $u(t)\in-\mathsf S(y(t))$ on this
interval. The first zero after $t=0$ occurs at $\log 3$,
whereas for the periodic solution it occurs at
$h^*=2\log(1+\sqrt2)$. Moreover, since $0\in\mathsf S(0)$,
$u(t)=y(t)=0$ is also a solution for the zero initial condition.
Consequently, a common reset to the zero state alone does not
determine the phases of the periodic outputs. The gains and
delays in \cref{alg: signalapprox} are computed for the periodic
outputs with the prescribed relative phases.

\pgfplotsset{
  wgaxis/.style={width=0.455\columnwidth, height=0.435\columnwidth,
    grid=major, grid style={gray!30},
    tick label style={font=\scriptsize}, label style={font=\scriptsize},
    every axis plot/.append style={line width=0.7pt}},
  wgaxisW/.style={width=0.285\textwidth, height=0.21\textwidth,
    grid=major, grid style={gray!30},
    tick label style={font=\scriptsize}, label style={font=\scriptsize},
    every axis plot/.append style={line width=0.7pt}}}

\vspace{1.555pt}
\section{Simulation of the Waveform Generator}
\label{app: wavegen}

Consider the problem of generating a burst of three spikes
using the RFCs of \cref{ex: base}. The reference signal is
obtained from the Hindmarsh--Rose neuron model \cite{Hindmarsh1984}
\begin{equation}
 \begin{aligned}
 \dot x&=y-x^3+3x^2-z+2,\\
 \dot y&=1-5x^2-y,\\
 \dot z&=0.005\big(4(x+1.6)-z\big).
 \end{aligned}
 \label{eq: burst}
\end{equation}
Using the parameters in \cref{tab: wg-spec}, the mean of $600001$ equidistant samples of $z$ on $[3000,6000]$
is computed. Let $c_0<\cdots<c_{18}$ be the instants at which
$z$ crosses this mean from below, obtained by linear interpolation.
Let $T_*=(c_{18}-c_0)/18$. Of $200001$ equidistant points
on $[c_{16},c_{16}+T_*]$, let $\theta_*$ be the first at which
$x$ attains its minimum sample value. Here,
$T_*\approx156.575518$ and $\theta_*\approx5644.638288$.

For $t_n=nt_{\mathrm{ref}}/N_s$, $n=0,\ldots,N_s-1$, let
$\xi_n=x(\theta_*+nT_*/N_s)$ and $\bar\xi$ be the mean of
these samples. Then, the reference signal satisfies
\begin{equation}
 y_{\mathrm{ref}}(t_n)=\frac{\xi_n-\bar\xi}
 {\max_{0\leq j<N_s}|\xi_j-\bar\xi|}.
 \label{eq: wg-reference}
\end{equation}
The piecewise linear interpolant, with
$y_{\mathrm{ref}}(t_{\mathrm{ref}})=y_{\mathrm{ref}}(0)$,
is extended periodically. Hence, $y_{\mathrm{ref}}$ has zero mean.

The periodic output $y_R$ is obtained from \eqref{eq: arcstate}
and \eqref{eq: branchstate} with $u_0=1$, after changing the
period of the RFC to $t_{\mathrm{ref}}$ using \eqref{formulae}.
In \cref{alg: signalapprox}, the Fourier coefficients of
$y_{\mathrm{ref}}$ and $y_R$ are computed using
\[
 \widehat y_\nu=\frac{1}{N_s}\sum_{n=0}^{N_s-1}
 y(t_n)e^{-j2\pi\nu n/N_s}.
\]
As in \cref{tab: rms}, each delay $\tau_m$ is rounded to the
nearest multiple of $t_s$ before updating $c_{a,\nu}$. The
same gains and delays are used for both configurations in
\cref{fig: wg-net}.

\par\medskip
\noindent\begin{minipage}{\columnwidth}
\captionsetup{font=footnotesize,hypcap=false,type=figure}
\centering
\begin{tikzpicture}
\begin{axis}[wgaxis, xmode=log, ymode=log, xmin=1, xmax=3000, ymin=1e-13, ymax=0.3,
  xlabel={index $\nu$}, ylabel={$|\widehat y_{\mathrm{ref},\nu}|$}]
\addplot[draw=none, fill=gray!15, forget plot] coordinates {(1,1e-13) (100,1e-13) (100,0.3) (1,0.3)} \closedcycle;
\addplot[mgray, line width=1.1pt] coordinates {(1,0.0983756) (2,0.0165296) (3,0.0187251) (4,0.0247035) (5,0.0174868) (6,0.0114413) (7,0.0174348) (8,0.0189692) (9,0.0111736) (10,0.00971499) (11,0.0212278) (12,0.0256509) (13,0.0198803) (14,0.0079854) (15,0.00607259) (16,0.0109747) (17,0.00871164) (18,0.00680259) (19,0.0122075) (20,0.0138038) (21,0.00887776) (22,0.00689556) (23,0.0145195) (24,0.0178871) (25,0.0140804) (26,0.00561891) (27,0.00354367) (28,0.0070589) (29,0.00523203) (30,0.0051291) (31,0.0100581) (32,0.011396) (33,0.00764431) (34,0.00548305) (35,0.0109015) (36,0.0134716) (37,0.0105994) (38,0.00412244) (40,0.00481414) (41,0.00309192) (42,0.00415608) (43,0.00851744) (45,0.00661222) (46,0.00443628) (48,0.0102671) (49,0.00802136) (51,0.00169754) (52,0.00342461) (54,0.00347427) (56,0.00806109) (57,0.00562942) (59,0.00630142) (61,0.00598762) (63,0.00156502) (65,0.000791427) (67,0.00597963) (69,0.0046812) (71,0.0046909) (73,0.00436622) (76,0.00210476) (78,0.00246371) (81,0.00378771) (83,0.00340929) (86,0.00117985) (88,0.00179651) (91,0.00388316) (94,0.00155948) (97,0.00210766) (100,0.00155173) (103,0.00301438) (106,0.00109707) (110,0.000731961) (113,0.000669958) (117,0.00166166) (120,0.001307) (124,0.00108745) (128,0.001748) (132,0.000823663) (136,0.000864672) (141,0.000803971) (145,0.00027683) (150,0.000512099) (154,0.000129034) (159,0.000533861) (164,0.000561977) (169,8.18169e-05) (175,0.000379164) (180,0.000113498) (186,0.000159589) (192,8.8369e-05) (198,0.000120873) (204,8.34689e-05) (210,0.000101946) (217,3.14979e-05) (224,0.000164478) (231,0.000213661) (238,6.11205e-05) (245,0.000122713) (253,6.37118e-05) (261,3.81398e-05) (269,8.6202e-05) (278,8.69417e-05) (286,6.20735e-05) (295,3.14578e-05) (304,7.19077e-05) (314,4.50365e-05) (324,5.10163e-05) (334,3.74915e-05) (345,1.37234e-05) (355,1.75956e-05) (367,1.64405e-05) (378,1.14572e-05) (390,1.09151e-05) (402,1.03022e-05) (415,1.21924e-05) (428,9.07678e-06) (441,5.58668e-06) (455,6.85098e-06) (469,1.16809e-06) (484,2.27336e-06) (499,4.71064e-06) (515,1.57389e-06) (531,2.26942e-06) (548,1.43085e-06) (565,8.56064e-07) (583,9.88783e-07) (601,6.46024e-07) (620,1.94452e-07) (639,5.98962e-07) (659,3.75391e-07) (680,6.25441e-08) (701,1.72871e-08) (724,4.33339e-08) (746,7.18196e-08) (770,3.83451e-08) (794,2.21699e-08) (819,1.47103e-08) (844,1.84805e-08) (871,2.11701e-08) (898,6.22264e-09) (926,1.05377e-08) (956,5.84866e-10) (986,5.07085e-09) (1017,2.25019e-09) (1048,4.79491e-10) (1081,9.97634e-10) (1115,6.25811e-10) (1150,4.67718e-10) (1186,2.30113e-10) (1224,6.12279e-11) (1262,8.99687e-11) (1302,4.51581e-11) (1343,2.67962e-11) (1385,8.81311e-12) (1428,1.04264e-11) (1473,6.73159e-12) (1519,3.12877e-12) (1567,1.49962e-12) (1616,5.18073e-13) (1667,3.66173e-13) (1719,1.62757e-13) (1773,1.03572e-13) (1829,1e-13) (1886,1e-13) (1946,1e-13) (2007,1e-13) (2070,1e-13) (2135,1e-13) (2202,1e-13) (2271,1e-13) (2342,1e-13) (2415,1e-13) (2491,1e-13) (2570,1e-13) (2650,1e-13) (2733,1e-13) (2819,1e-13) (2908,1e-13) (2999,1e-13)};
\node[font=\tiny, anchor=west, gray!55!black] at (axis cs:1.5,4e-13) {$1\leq\nu\leq100$};
\draw[dashed, black!65, line width=0.7pt] (axis cs:300,1e-13) -- (axis cs:300,0.3);
\node[font=\tiny, anchor=east, fill=white, inner sep=1pt] at (axis cs:270,3e-10) {$\nu=300$};
\end{axis}
\node[font=\scriptsize, anchor=north] at ([yshift=-1pt]current bounding box.south) {(a)};
\end{tikzpicture}
\hfill
\begin{tikzpicture}
\begin{axis}[wgaxis, xmode=log, ymode=log, xmin=1, xmax=120, ymin=6e-3, ymax=0.25,
  xlabel={order $k$}, ylabel={RMS value}]
\addplot[mgray, line width=1.3pt] coordinates {(1,0.125363) (2,0.122823) (3,0.119986) (4,0.113374) (5,0.110567) (6,0.109765) (7,0.107315) (8,0.10458) (9,0.103542) (10,0.1029) (12,0.0937642) (13,0.0898294) (14,0.0892845) (16,0.0873167) (18,0.0856327) (20,0.0814952) (23,0.0778196) (25,0.0700796) (28,0.068758) (32,0.0644348) (35,0.0611791) (39,0.0549955) (44,0.0506474) (49,0.0443848) (55,0.0421312) (62,0.0364237) (69,0.0323662) (77,0.0280024) (86,0.0223363) (96,0.0189039) (107,0.0159335) (120,0.0128556)};
\addplot[mred, mark=square, mark size=1.1pt, mark repeat=3] coordinates {(1,0.125319) (2,0.12312) (3,0.120238) (4,0.115051) (5,0.112361) (6,0.11119) (7,0.108422) (8,0.105051) (9,0.103856) (10,0.102943) (12,0.0915426) (13,0.0871183) (14,0.0863832) (16,0.0845424) (18,0.0830848) (20,0.078892) (23,0.0744955) (25,0.0671802) (28,0.0657667) (32,0.0612848) (35,0.0578027) (39,0.0520508) (44,0.047743) (49,0.0409233) (55,0.0386534) (62,0.0315329) (69,0.0274538) (77,0.0238858) (86,0.0183193) (96,0.0140763) (107,0.0107249) (120,0.00753426)};
\addplot[mblue, mark=diamond, mark size=1.1pt, mark repeat=3] coordinates {(1,0.023909) (2,0.0242442) (3,0.0106218) (4,0.0122012) (5,0.00982744) (6,0.00954311) (7,0.00888042) (8,0.0100058) (9,0.0103703) (10,0.0103362) (12,0.0114497) (13,0.0122581) (14,0.0124007) (16,0.0123012) (18,0.0123807) (20,0.0130438) (23,0.0135288) (25,0.0142254) (28,0.0142073) (32,0.0146951) (35,0.0141213) (39,0.0134528) (44,0.0138109) (49,0.0140838) (55,0.0137508) (62,0.0135339) (69,0.0131418) (77,0.0121636) (86,0.0122072) (96,0.0117252) (107,0.011451) (120,0.0104433)};
\end{axis}
\node[font=\scriptsize, anchor=north] at ([yshift=-1pt]current bounding box.south) {(b)};
\end{tikzpicture}

\caption{(a) Magnitudes of the Fourier coefficients of $y_{\mathrm{ref}}$
at selected indices. Values below $10^{-13}$ are shown at $10^{-13}$.
(b) RMS values of the harmonics above order $k$ for
$y_{\mathrm{ref}}$ (squares) and $y_{a,k}$ (diamonds). The grey curve
gives the RMS error in approximating $y_{\mathrm{ref}}$.}
\label{fig: spec}
\end{minipage}
\par\medskip

In \cref{fig: spec}(b), $(2\sum_{\nu=k+1}^{N_s/2-1}
|\widehat y_\nu|^2)^{1/2}$ is computed for $y=y_{\mathrm{ref}}$
and for $y=y_{a,k}$ obtained using the closed-form solution.
The latter first exceeds the former at $k=104$. Here,
$100$ RFCs are used for the highest order approximation.

\onecolumn
\begingroup
\setlength{\parindent}{1em}
\captionsetup{font=small,hypcap=false}
\noindent\begin{minipage}{\textwidth}
\centering\small
\captionof{table}{Simulation parameters of the Hindmarsh--Rose model and the waveform generators in \cref{fig: wg-net}.}
\label{tab: wg-spec}
\renewcommand{\arraystretch}{1.2}
\setlength{\tabcolsep}{6pt}
\begin{tabular}{@{}>{\raggedright\arraybackslash}p{0.25\linewidth}|>{\raggedright\arraybackslash}p{\dimexpr0.75\linewidth-2\tabcolsep-\arrayrulewidth\relax}@{}}
\hline
Hindmarsh--Rose model \eqref{eq: burst} &
$(x(0),y(0),z(0))=(-1.6,-10,2)$, $t\in[0,6000]$. RK45 (\texttt{solve\_ivp} in SciPy) with dense output, maximum step $0.2$ and $(\mathrm{rtol},\mathrm{atol})=(10^{-11},10^{-13})$.\\
\cref{alg: signalapprox} & $t_{\mathrm{ref}}=2\,\mathrm s$, $N_s=2^{16}$, $t_s=10^{-5}\,\mathrm s$.
Ties are rounded to the even multiple of $t_s$. For $\hat A_m=0$, $\varphi_m=0$.\\
\hline
Scaling of \cref{ex: base} &
$t^*=4\log(1+\sqrt2)\,\mathrm s$, $\alpha_m=mt^*/t_{\mathrm{ref}}$, $t_{R_m}=t_{\mathrm{ref}}/m$. In \eqref{formulae},
$\alpha=\alpha_m$. The resistances are unchanged and the capacitances and inductances are divided by $\alpha_m$.\\
\cref{alg: algo2} &
$N_{\mathrm{DR}}=2^{14}$, $\gamma=26.67$, $400$ inner iterations,
$\varepsilon_{\mathrm{tol}}=0.005$. The initial iterates are obtained from
$\sin(2\pi t/t_{\mathrm{ref}})$ as in Appendix~VI-D. The output of the first RFC is interpolated linearly, extended periodically and evaluated at $mt$ for the $m$th RFC.\\
State-space model \eqref{eq: devstate} &
$(x_{2,p,m}(0),x_{2,n,m}(0))=(10^{-3}/(2\alpha_m),0)$. Fourth-order Runge--Kutta method with step size $t_{R_m}/2000$ and final time $12t_{R_m}$.\\
\hline
Initial conditions of the RFCs &
The initial voltages across $\bar{\bar C}_{p,m}$ and $\bar{\bar C}_{n,m}$ are $10^{-3}\,\mathrm V$ and $0\,\mathrm V$, respectively. The initial currents through $L_{p,m}$ and $L_{n,m}$ are $10^{-3}\,\mathrm A$ and $0\,\mathrm A$, respectively.\\
\texttt{ngspice} 47 (SPARSE 1.3) &
$t^*\approx3.5254943481\,\mathrm s$ in $\alpha_m$, final time $20t_{R_m}$, print step and maximum step $t_{R_m}/16000$, \texttt{uic}. The output of \texttt{wrdata} has nine significant digits.\\
Integration and tolerances &
Gear, $\mathrm{maxord}=2$, $\mathrm{trtol}=1$, $(\mathrm{reltol},\mathrm{abstol})=(10^{-11},10^{-16})$,
$(\mathrm{vntol},\mathrm{chgtol})=(10^{-14},10^{-18})$.\\
\hline
\end{tabular}
\end{minipage}\par
\vspace{12pt}
\noindent\begin{minipage}{\textwidth}
\centering
\begin{minipage}{0.484\textwidth}
\centering
\includegraphics[height=410pt]{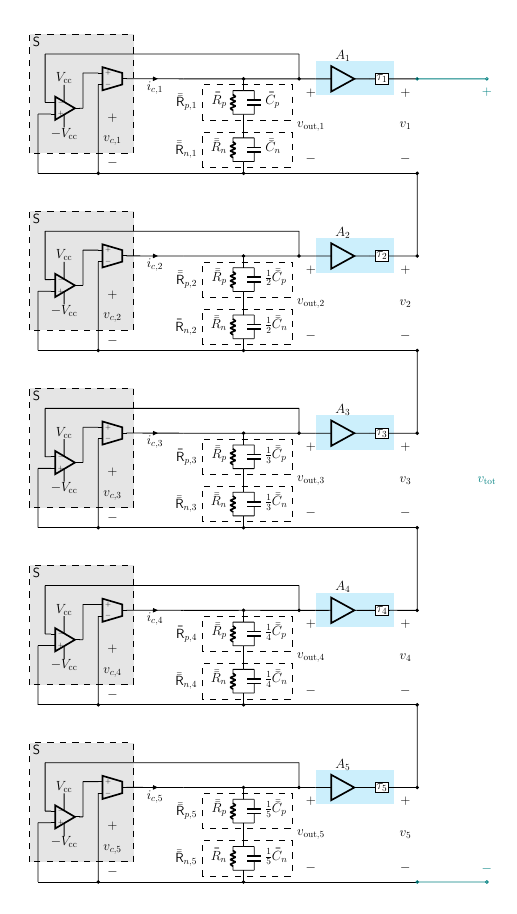}\par (a)
\end{minipage}\hfill
\begin{minipage}{0.484\textwidth}
\centering
\includegraphics[height=410pt]{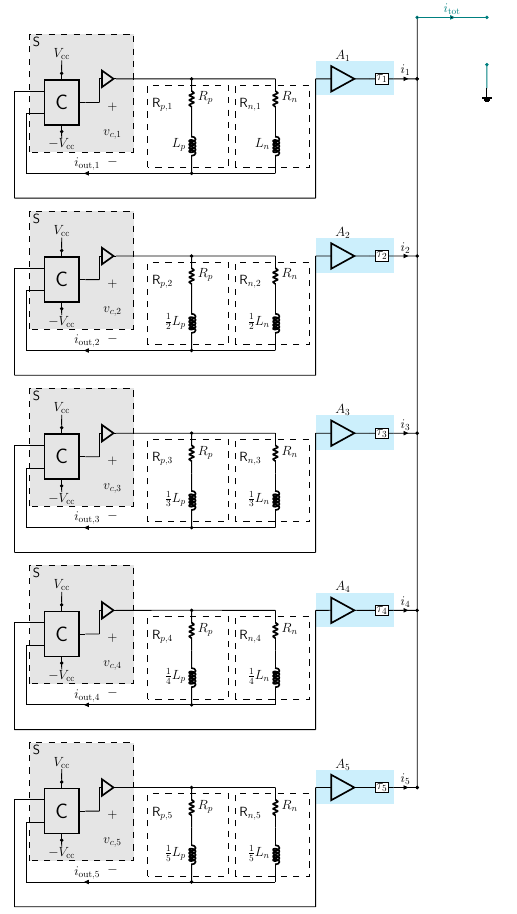}\par (b)
\end{minipage}
\captionof{figure}{Waveform generators for $k=5$.
(a) The voltages $v_m(t)=A_m v_{\mathrm{out},m}(t-\tau_m)$ of the current-controlled RFCs
are added in series. The supplies of the RFCs are isolated from one another.
(b) The currents $i_m(t)=A_m i_{\mathrm{out},m}(t-\tau_m)$ of the voltage-controlled RFCs
are added in parallel. Here, $\bar{\bar C}_a$ and $L_a$ denote the capacitance and inductance of the first RFC,
respectively, $a\in\{p,n\}$.}
\label{fig: wg-net}
\end{minipage}\par
\endgroup
\clearpage

\begingroup
\setlength{\parindent}{1em}
\captionsetup{font=small,hypcap=false}
\noindent\begin{minipage}{\textwidth}
 \centering
 \input{Figures/figburst}
 \captionof{figure}{Approximation of the signal in \eqref{eq: wg-reference}.
 (a) The reference signal and the output voltage for $k=5,20,50$ current-controlled RFCs over two periods of the reference signal.
 (b) The three spikes in one period. The black curve corresponds to $k=100$.
 (c) RMS errors for the closed-form solution (grey), \cref{alg: algo2} (diamonds),
 the state-space model (triangles), the current-controlled (squares) and the
 voltage-controlled RFCs (circles).}
 \label{fig: burst}
\end{minipage}\par
\vspace{12pt}
\noindent\begin{minipage}{\textwidth}
\centering\small
\captionof{table}{RMS error $E_i(k)$ in approximating the reference signal and RMS difference $D^{(i)}(100)$
with respect to the closed-form solution. The voltages and currents are expressed in V and A, respectively.}
\label{tab: wg-errors}
\renewcommand{\arraystretch}{1.2}
\newcommand{\wgBurstRows}{%
Closed-form solution ($i=1$) & 0.1105668 & 0.1029004 & 0.08149525 & 0.04424535 & 0.01807733 & -- \\%
\cref{alg: algo2} ($i=2$) & 0.1105664 & 0.1028999 & 0.08149506 & 0.04424540 & 0.01807705 & $2.25\cdot 10^{-5}$ \\%
State-space model ($i=3$) & 0.1105653 & 0.1028984 & 0.08149448 & 0.04424557 & 0.01807613 & $9.15\cdot 10^{-5}$ \\%
Current-controlled RFCs ($i=4$) & 0.1105668 & 0.1029004 & 0.08149525 & 0.04424535 & 0.01807733 & $1.66\cdot 10^{-7}$ \\%
Voltage-controlled RFCs ($i=5$) & 0.1105668 & 0.1029004 & 0.08149525 & 0.04424535 & 0.01807733 & $1.51\cdot 10^{-7}$ \\%
}
\newcommand{\wgCircuitRows}{%
Current-controlled RFCs & $3.25\cdot 10^{-8}$ & $1.19\cdot 10^{-7}$ & $2.05\cdot 10^{-6}$ \\%
Voltage-controlled RFCs & $1.79\cdot 10^{-8}$ & $1.19\cdot 10^{-7}$ & $8.85\cdot 10^{-7}$ \\%
}

\setlength{\tabcolsep}{3pt}
\begin{tabular*}{\linewidth}{@{\extracolsep{\fill}}l|ccccc|c@{}}
\hline
Output of the RFCs & $k=5$ & $k=10$ & $k=20$ & $k=50$ & $k=100$ & $D^{(i)}(100)$\\ \hline
\wgBurstRows
\hline
\end{tabular*}
\end{minipage}\par
\vspace{12pt}
\noindent\begin{minipage}[t]{0.485714\textwidth}
\setlength{\parindent}{1em}
\noindent
In the simulations of \eqref{eq: devstate} and the two circuits
in \cref{fig: wg-net}, $u=-\operatorname{sgn}(y)$ with
$\operatorname{sgn}(0)=0$. The negative component values are
assigned directly in \texttt{ngspice}. Let $T_m$ denote the mean
interval between successive upward zero crossings of the output
of the $m$th RFC after $0.6t_{\mathrm{end}}$, where $t_{\mathrm{end}}$
is the final time in \cref{tab: wg-spec}. The last downward zero
crossing $t_0$ satisfying
\[
 0.55t_{\mathrm{end}}<t_0<t_{\mathrm{end}}-1.05T_m
\]
is taken as the origin of time. The zero crossings and the
$4096$ equidistant samples on $[t_0,t_0+T_m)$ are obtained
by linear interpolation. The samples are stored in single precision
and their piecewise linear interpolant is extended periodically
with period $T_m$. For \cref{alg: algo2}, the first downward
zero crossing is taken as the origin of time.
\end{minipage}\hfill
\begin{minipage}[t]{0.485714\textwidth}
\setlength{\parindent}{1em}
\noindent
Let $y_{a,k}^{(i)}$ denote the sum of the amplified and delayed
outputs for case $i$ of \cref{tab: wg-errors}.
For $\|y\|_{N_s}^2=N_s^{-1}\sum_{n=0}^{N_s-1}|y(t_n)|^2$,
the errors in \cref{tab: wg-errors} are given by
\begin{align*}
 E_i(k)&=\|y_{\mathrm{ref}}-y_{a,k}^{(i)}\|_{N_s}, &&i=1,\ldots,5,\\
 D^{(i)}(k)&=\|y_{a,k}^{(i)}-y_{a,k}^{(1)}\|_{N_s}, &&i=2,\ldots,5.
\end{align*}
For $k=5$, the voltage in \cref{fig: burst}(b) remains below
$0.3\,\mathrm V$. For $k=20,50,100$, it crosses $0.3\,\mathrm V$
from below three times in $[0.90,1.56)\,\mathrm s$.
For $k=100$, the largest sample value in $[1.30,1.56)\,\mathrm s$ is
$0.9155\,\mathrm V$ as compared to $0.9282\,\mathrm V$ for
the reference signal. The RMS error in approximating the
reference voltage is $E_4(100)\approx0.01808\,\mathrm V$,
whereas $D^{(4)}(100)\approx1.66\cdot10^{-7}\,\mathrm V$.
\end{minipage}\par
\endgroup

\clearpage
\fi
\end{document}